\documentclass[twocolumn,superscriptaddress,amssymb,nobibnotes,aps,prb,10pt]{revtex4-2}

\usepackage{graphicx}
\usepackage{amsmath}
\usepackage{bm}
\usepackage{textcase}
\usepackage{hyperref}
\hypersetup{
  colorlinks = true,
  linkcolor = blue,
  citecolor = blue
}

\def \ai{\textit{ab initio}~}
\renewcommand{\thesubsection}{\Alph{subsection}}
\makeatletter
\renewcommand{\p@subsection}{\thesection\,}
\renewcommand{\p@subsubsection}{\thesection\,\thesubsection\,}

\makeatother

\newcommand{\kp}{\bm{k}\cdot\bm{p}}
\newcommand{\rp}{ {\bm r} }
\newcommand{\kv}{ {\bm k} }
\begin{document}

\title{Symmetry-based \texorpdfstring{$\protect\bm{k}\cdot\protect\bm{p}$}{k.p} theory of Rashba spin splitting and its field tunability in monolayer BiTeI}
\author{Josep Mas i Garcia}
\email[Corresponding author: ]{josep.mas@uv.es}
\affiliation{Institute of Materials Science (ICMUV), University of Valencia, Catedr\'{a}tico Beltr\'{a}n 2, E-46980 Valencia, Spain}
\author{Jorge Cervantes-Villanueva}
\affiliation{Institute of Materials Science (ICMUV), University of Valencia, Catedr\'{a}tico Beltr\'{a}n 2, E-46980 Valencia, Spain}
\affiliation{Department of Materials Science and Metallurgy, University of Cambridge, 27 Charles Babbage Road, Cambridge CB3 0FS, United Kingdom}
\author{Alejandro Molina-S\'{a}nchez}
\affiliation{Institute of Materials Science (ICMUV), University of Valencia, Catedr\'{a}tico Beltr\'{a}n 2, E-46980 Valencia, Spain}
\author{Alberto Garc\'ia-Crist\'obal}
\affiliation{Institute of Materials Science (ICMUV), University of Valencia, Catedr\'{a}tico Beltr\'{a}n 2, E-46980 Valencia, Spain}
\date{\today}
\begin{abstract}

BiTeI is a polar semiconductor exhibiting giant Rashba spin splitting, whose electrical tunability makes it a promising platform for spintronics. However, effective Hamiltonians that accurately reproduce the electronic dispersion may still fail to capture the physical spin, compromising the reliability of spin transport predictions. Here, we develop symmetry-based $\kp$ models for the conduction and valence bands of monolayer BiTeI using the Method of Invariants, with parameters extracted from ab initio band structures and spin textures. Including terms up to fourth order in momentum, the models reproduce the electronic dispersion with root-mean-square deviations of 1.4 and 3.5 meV for the conduction and valence bands, respectively, including the central region of the Mexican-hat dispersion of the highest valence band. Crucially, we show that reproducing the physical spin textures requires a renormalized spin operator rather than the conventional identification of spin with the Pauli matrices. This requirement emerges from symmetry considerations and extends beyond BiTeI to any Kramers pair with $L_z+s_z=\pm\frac{1}{2}$ described by an orbital doublet with $L_z=\pm1$. We further derive all symmetry-allowed couplings to a uniform electric field: the out-of-plane couplings, fitted ab initio, quantify the electrical control of the Rashba coupling and of the energy separation between the two upper valence pairs, and symmetry determines how an in-plane field induces an in-plane anisotropy. An out-of-plane electric field reduces the conduction-band Rashba coupling at a rate of 0.125 eV Å per V/Å and the separation between the two upper valence pairs by 42 meV at 0.51 V/Å. Our results highlight the importance of a symmetry-consistent representation of physical observables in effective Hamiltonians and establish a framework for describing electrically tunable spin--orbit phenomena in polar semiconductors.

\end{abstract}
\maketitle

\section{Introduction}

BiTeI is a non-centrosymmetric polar semiconductor with large Rashba spin splitting and robust spin polarization arising from the interplay between strong spin--orbit coupling (SOC) and inversion-symmetry breaking \cite{Rashba1960,Rashba_1984,Ishizaka2011,Sakano2012}. In bulk, the large Rashba splitting has been traced to a symmetry-allowed coupling between the highest valence and lowest conduction bands, enabled by a negative crystal-field splitting of the valence manifold \cite{Bahramy2011}, and its magnitude has been examined beyond density-functional theory (DFT), including many-body corrections~\cite{PhysRevB.87.205103}. Spin-resolved photoemission has disentangled the Rashba spin polarization of the bulk and surface states~\cite{Landolt2012} and shown that the spin texture is tied to the orbital character of the states, to the point of reversing between states of different orbital composition~\cite{Bawden2015,Maass2016}. \textit{Ab initio} calculations further predict that these characteristics persist in the two-dimensional limit, where monolayer (ML) BiTeI retains sizable Rashba splitting near the band edges and remains highly tunable by electric fields and strain \cite{Hvazdouski_2018,Zhang2019,Xiao_2020,san_2020}. Monolayers have been isolated by gold-assisted mechanical exfoliation~\cite{Fulop2018} and by liquid-phase exfoliation~\cite{Bianca2022}. Its large and tunable Rashba splitting makes ML-BiTeI an attractive platform for spintronic and nanoelectronic applications. The bulk picture does not carry over unchanged, however: in the monolayer the band edges lie near $\Gamma$, and the highest valence pair at $\Gamma$ has a different double-group symmetry from the lowest conduction pair (Sec.~\ref{sec:9band}).

Multiband $\kp$ theory is one of the standard frameworks for the low-energy electronic structure of semiconductors~\cite{Luttinger1955,KANE1957249}, and developments in parameter renormalization~\cite{loehr}, basis selection, and \ai parameter extraction~\cite{zunger} have extended it to increasingly realistic multiband descriptions of materials~\cite{Oliver2020,Faria2016}. The Method of Invariants~\cite{Dresselhaus1955,BirPikus1974,Sukit2002} writes the Hamiltonian as the most general expansion compatible with the point-group symmetry, so that every symmetry-allowed term, including SOC and the couplings to external fields and strain, is identified systematically, while \ai calculations fix only the values of the coefficients. Workflows that automate the generation of effective Hamiltonians from \ai calculations, based on momentum-matrix extraction and lattice implementations, have appeared recently~\cite{dft2kp,Beugeling_2025}, and several codes generate symmetry-allowed $\kp$ Hamiltonians algorithmically~\cite{Varjas2018qsymm,Gresch2018,Jiang2021kp,Zhang2023MagneticKP}.

For BiTeI, $\kp$ Hamiltonians have been limited to linear-order Rashba Hamiltonians for the bulk valence and conduction bands~\cite{Bahramy2011}, whose limits have been probed by high-field magneto-optics~\cite{Bordacs2019}, to few-band models of bulk optical transitions~\cite{Lee2022}, to a symmetry-based anisotropic Rashba model of the uniaxially strained monolayer~\cite{Zhang2019}, to $\kp$ models of thin films built from BiTeI trilayers~\cite{Nechaev2017}, and to a higher-order \ai effective model restricted to the monolayer conduction band~\cite{nechaev2026}; for the Janus Bi$XY$ monolayers, which include BiTeCl, BiTeBr, and BiTeI, effective Rashba Hamiltonians with higher-order terms have been used to describe their spin Hall response~\cite{JanusBiXY2023}. No multiband symmetry-based description of the ML-BiTeI valence band is available yet; such a description must capture the Mexican-hat dispersion of its highest band, whose maxima lie away from $\Gamma$, and the local maximum and quasi-degeneracy of this band at $\Gamma$, which appear already at low order in $\bm k$ but whose shape requires terms up to fourth order.

Here we use our own implementation of the Method of Invariants, which takes as input the point group and the irreducible representations of the selected basis states and generates all symmetry-allowed momentum- and spin-dependent terms of a multiband $\kp$ Hamiltonian for non-magnetic semiconductors. We apply it to ML-BiTeI and construct an 18-band $\kp$ Hamiltonian at $\Gamma$ that includes SOC, all $k$-linear couplings, and the diagonal $k^2$ terms. Guided by its spin--orbit mixing at $\Gamma$, we construct reduced models for the conduction and valence manifolds, up to fourth order in $\bm k$, whose parameters are fitted to the DFT band structure and spin textures.

We find that the conduction band is described by a two-band Rashba model that reproduces the DFT bands with a root-mean-square (RMS) deviation of 1.4~meV; its threefold out-of-plane spin texture arises, in comparable parts, from a cubic warping term and from a $k^2$ correction of the spin operator. For the valence band, the symmetry of the DFT states at $\Gamma$ fixes the minimal basis to a single $E$ doublet: the resulting four-band model reproduces the valence bands with an RMS deviation of 3.5~meV, including the central region of the Mexican-hat dispersion of the highest band, and the different splitting of its two Kramers pairs, linear in $k$ for $\Gamma_4$ and cubic for $\Gamma_5+\Gamma_6$, explains the six-lobe out-of-plane spin texture of the top band near $\Gamma$. As in \ai $\kp$ models of spin--orbit-split two-dimensional states~\cite{Nechaev2019,Nechaev2020}, the spin of a reduced-model state must be computed with a renormalized operator. For the conduction band it rescales the texture, and a comparable reduction is found in an independent \ai $\kp$ model of the same pair~\cite{nechaev2026}; for the valence band it is essential: with the bare $\boldsymbol\sigma/2$ the $\Gamma_4$ pair has no in-plane spin at $\Gamma$, whereas the renormalized operator recovers the DFT texture. This is a consequence of symmetry, not of the fit, and applies to any pair with $L_z+s_z=\pm\frac12$ built from an $L_z=\pm1$ doublet. 

Finally, the invariant construction yields all symmetry-allowed couplings to a uniform electric field. An out-of-plane field, parametrized from DFT, preserves the $C_{3v}$ symmetry and reduces the conduction-band Rashba coupling and the separation between the two upper valence pairs at $\Gamma$. An in-plane field breaks the threefold rotation. Its couplings cannot be obtained from DFT at the fields considered here, so we derive their symmetry-allowed form and illustrate its effect with assumed coupling values: the field makes the $\Gamma$--$M$ and $\Gamma$--$K$ directions inequivalent and adds a dipolar component to the spin texture.

\begin{figure*}[t]
    \includegraphics[width=\textwidth]{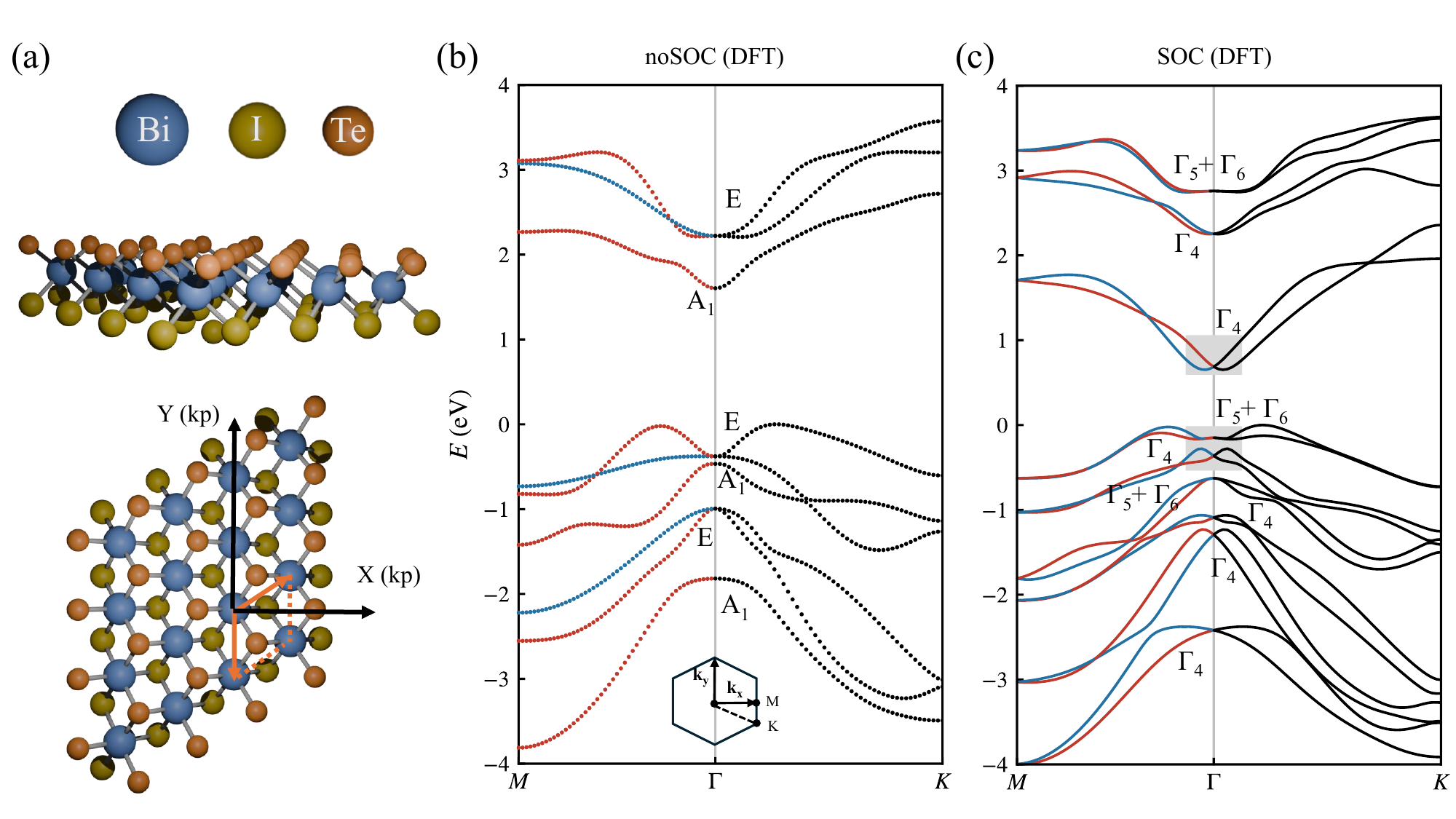}
    \caption{(a) Perspective and top views of ML-BiTeI, with the Cartesian axes of the $\kp$ models (black) and the primitive lattice vectors (orange). (b), (c) DFT bands along $M$--$\Gamma$--$K$ without and with SOC, each on its own relaxed structure and referred to its own valence-band maximum; the inset in (b) shows the Brillouin zone with the $k_x$ and $k_y$ axes. Along $\Gamma$--$M$ (little group $C_s$) the color gives the irreducible representation, $A'$ (red) and $A''$ (blue) in (b) and $\bar\Gamma_3$ (red) and $\bar\Gamma_4$ (blue) of the double group in (c); along $\Gamma$--$K$ (little group $C_1$) all bands are black. Labels at $\Gamma$ give the irreducible representations of $C_{3v}$, of the single group in (b) and of the double group in (c). The 18 bands shown are separated from the rest by 4.2~eV below and 1.1~eV (1.3~eV without SOC) above. Gray boxes in (c): data used to fit the conduction and valence models, $|\bm k|\le0.12$~\AA$^{-1}$ and the two conduction and four valence bands.}
    \label{fig:1}
\end{figure*}

\section{Structure and \ai calculations}  
\label{sec:struct}

\subsection{Crystal Structure}
The BiTeI monolayer consists of three atomic sublayers of Te, Bi, and I atoms, each forming a triangular lattice, as shown in Fig.~\ref{fig:1}(a). This stacking gives rise to a polar out-of-plane axis while preserving the threefold rotational symmetry in-plane. Within the 3D crystallographic description commonly used for slab calculations, ML-BiTeI belongs to the symmorphic space group $P3m1$ (No.~156, Schoenflies symbol $C_{3v}^{1}$), with point group $C_{3v}$~\cite{Hvazdouski_2018,Zhang2019,Xiao_2020,san_2020}. For an isolated sheet the appropriate description is the layer group $p3m1$ (No.~69)~\cite{ITC_VolE}, whose point group is also $C_{3v}$; since the models are built at $\Gamma$, both descriptions give the same symmetry analysis.

A summary of the symmetry operations and irreducible representations of $C_{3v}$  used in this work is provided in Appendix~\ref{app:A}. The first Brillouin zone (BZ) and its high-symmetry points are shown in Fig.~\ref{fig:1}(b). 
We use a Cartesian frame with $z$ along the $C_3$ axis (pointing from the I to the Te layer), $x$ in a mirror plane ($\sigma_v\colon y\to-y$), i.e., along $\Gamma$--$M$ in reciprocal space, and $y$ along a lattice vector, as shown in Fig.~\ref{fig:1}(a). In reciprocal space $k_x$ runs along $\Gamma$--$M$ and $k_y$ along one of the $\Gamma$--$K$ directions; the $\Gamma$--$K$ segment of the band path lies at $-30^\circ$ from $k_x$, $\bm k_K=\tfrac{2\pi}{a}\big(\tfrac{1}{\sqrt3},-\tfrac13\big)$. The two directions are related by $C_3$ at zero field, but not under an in-plane field (Sec.~\ref{sec:fields}).

\subsection{\textit{Ab initio} Calculations}
The electronic structure of ML-BiTeI was calculated within DFT with the plane-wave pseudopotential method, as implemented in Quantum ESPRESSO~\cite{giannozzi2009quantum,giannozzi2017advanced,giannozzi2020quantum}. Exchange and correlation were described within the Perdew--Burke--Ernzerhof generalized-gradient approximation (PBE-GGA)~\cite{perdew1996generalized}, with fully relativistic norm-conserving pseudopotentials from the PseudoDojo library~\cite{van2018pseudodojo} and SOC included self-consistently within the noncollinear spinor formalism. A plane-wave kinetic-energy cutoff of 100~Ry and a 72$\times$72$\times$1 Monkhorst--Pack $\bm k$-point mesh~\cite{monkhorst1976special} were used, with a self-consistency threshold of $10^{-10}$~Ry. Periodic replicas of the monolayer were separated by a vacuum region of 15~\AA, and convergence with respect to the vacuum thickness was verified.

The in-plane lattice parameter was fixed to the experimental bulk value, $a=4.339$~\AA~\cite{Ishizaka2011,Shevelkov1995}, and the atomic coordinates were relaxed with the cell fixed, separately with and without SOC, until the change in total energy between ionic steps was below $10^{-5}$~Ry and every Cartesian force component below $10^{-5}$~Ry/bohr. The two structures differ only in the heights of the atomic layers, by less than 2\% (0.03~\AA); the calculations without SOC are used only to identify the orbital multiplets, and all fits use the calculations with SOC. The zero-field calculations do not include a dipole correction. The out-of-plane dipole of the polar layer then creates an artificial field of about 0.03~V/\AA{} in the periodic cell, which shifts the levels at $\Gamma$ by at most 2~meV and changes the Rashba couplings by less than 0.5\% (Appendix~\ref{app:fields}). The zero-field models therefore describe the layer in this small field; the resulting change of their parameters is below the accuracy of the fits, and the field is taken into account when fitting the field couplings.

The band energies and spin expectation values used in the fits were computed non-self-consistently on the $M$--$\Gamma$--$K$ path and on a dense two-dimensional grid around $\Gamma$ (Appendix~\ref{app:F}), and extracted with the QEPy module of YamboPy~\cite{yambopy}. The fitted parameters are therefore at the PBE level. In bulk BiTeI, $GW$ corrections open the gap and reduce the Rashba energy and momentum offset by about 25--35\%, while changing $\alpha_R$ by only 5--13\%~\cite{PhysRevB.87.205103}; such corrections would change the coefficients of the models, but not their symmetry-allowed form, so the models can be refitted to quasiparticle bands.

\section{Multiband \texorpdfstring{$\kp$}{k.p} Theory and the Method of Invariants}
\label{sec:inv}

Our objective is to construct a multiband effective Hamiltonian describing the electronic structure of monolayer BiTeI near the $\Gamma$ point. To this end, we combine the $\kp$ representation of the microscopic crystal Hamiltonian with the Method of Invariants, which provides a systematic construction of the terms allowed by crystal symmetry. In this section, we establish the theoretical framework and specify the representation and notation conventions employed throughout the analysis. Its application to the electronic states of monolayer BiTeI is presented in the subsequent sections.

\subsection{The \texorpdfstring{$\kp$}{k.p}  representation of the crystal Hamiltonian}
\label{sec:kp}

We introduce the microscopic $\kp$ construction using a one-electron
Schr\"odinger--Pauli Hamiltonian operator~\cite{Winkler2003,KANE1957249}:

\begin{equation} \label{H_Dchrodinger-Pauli}
    \hat{H} =\dfrac{ {\hat{\bm{p}}}^2}{2m_0}+V_0( \hat{{\rp}}) +\frac{1}{2m_0^2 c^2}\, \left[\bm{\nabla}V_0(\hat{\bm{r}})\times  {\hat{\bm{p}}}\right]\cdot\bm{s}  \: ,
\end{equation}
where $m_0$ is the free-electron mass, $V_0(\bm r)$ the effective crystal potential, $\bm{s}=\frac{\hbar}{2}\bm{\sigma}$ the spin, and the last term is the SOC. Scalar-relativistic and nonlocal contributions to the one-electron Hamiltonian are not written explicitly; the symmetry-based construction developed below does not depend on them.

According to Bloch's theorem, the spinor eigenfunctions of the Hamiltonian in Eq.~\eqref{H_Dchrodinger-Pauli} have the Bloch form:

\begin{equation}\label{BlochPsi}
    \Psi_{b\kv}(\bm{r})=\mathcal{N}\,e^{i\bm{k}\cdot\bm{r}}\, U_{b\kv}(\bm{r})\, ,
\end{equation}
where $\kv$ is a wave vector in the first BZ, $b$ is the band index, and $\mathcal{N}$ is an appropriate normalization factor. The spinor functions $U_{b\kv}$ (here called Bloch amplitudes) have the periodicity of the lattice. The corresponding eigenvalues $E_b(\kv)$ define the electronic band structure. 

When Eq.~\eqref{BlochPsi} is substituted into
the eigenvalue equation associated with Eq.~\eqref{H_Dchrodinger-Pauli}, a $\bm{k}$-parametric eigenvalue problem for the band energies and Bloch amplitudes is obtained:

\begin{equation}\label{EQ:UEQ} 
\hat{H}(\bm{k},\bm{s})\,U_{b\kv} =E_b(\kv)\,U_{b\kv}  \quad ,
\end{equation}
where $\hat{H}(\bm{k},\bm{s})$, here called the Bloch Hamiltonian, is now an operator acting on the space of lattice-periodic spinor functions. We retain the explicit spin argument $\bm{s}$ to distinguish spin-independent and spin-dependent contributions in the subsequent invariant expansion. Note, however, that the vector $\bm{k}$ is a numerical parameter, whereas the components of $\bm{s}$ are matrices acting in the two-dimensional spin space.

In the following, we develop the $\kp$ method for the band structure around $\bm{k}_0=\bm{0}$ (the $\Gamma$ point of the BZ), as this is the relevant case for BiTeI. The procedure for a general reference wave vector $\bm{k}_0 \neq \bm{0}$ would follow the same steps, with the point group replaced by the little group of $\bm k_0$. For our case, the operator $ \hat{H}(\bm{k},\bm{s})$ is then conveniently written as:
\begin{equation}\label{eq:hamkps}
\begin{split}
\hat{H}&(\bm{k},\bm{s})=\underbrace{\dfrac{\hat{\bm{p}}^2}{2m_0}+V_0(\hat{\rp})}_{\equiv\hat{H}^{(0)}_{\Gamma}}+\underbrace{\frac{1}{2m_0^2c^2}\left[\bm{\nabla}V_0(\hat{\bm r})\times\hat{\bm p}\right]\cdot\bm{s}}_{\equiv\hat{V}^{(\mathrm{SO})}_{\Gamma}}\\
&+\dfrac{\hbar}{m_0}\,\bm{k}\cdot\hat{\bm p}+\frac{1}{2m_0^2c^2}\left[\bm{\nabla}V_0(\hat{\bm r})\times\hbar\bm{k}\right]\cdot\bm{s}+\dfrac{\hbar^2\bm{k}^2}{2m_0}\: .
\end{split}
\end{equation}

The Bloch amplitudes $U_{b\kv}$ can be expanded  in terms of an appropriate orthonormal basis of lattice-periodic spinor functions.
In our case, a convenient choice is the basis of the eigenstates of the Hamiltonian $ \hat{H}^{(0)}_\Gamma$, $\left\{\:U^{(\alpha)}_i \Lambda_\sigma \: \right\}_{\alpha,i,\sigma}$. In this notation, $\Lambda_{\sigma=+}\equiv \left(\,\begin{smallmatrix} 1 \\ 0\end{smallmatrix}\,\right)\equiv \left| \uparrow \right\rangle$ and $\Lambda_{\sigma=-}\equiv\left(\,\begin{smallmatrix} 0 \\ 1\end{smallmatrix}\,\right) \equiv \left| \downarrow \right\rangle $ indicate basic spinors corresponding to eigenvalues $+\frac{\hbar}{2}$ and $-\frac{\hbar}{2}$, respectively, of $s_z$, and $\{U^{(\alpha)}_i \}_{\alpha,i}$ are the eigenfunctions of the orbital part of $ \hat{H}^{(0)}_{\Gamma}$. The relevant spatial symmetry group of $\hat{H}^{(0)}_{\Gamma}$ is the little group of the wave vector $\bm{k}_0=\bm{0}$, which coincides with the crystal space group $\mathcal{G}$~\cite{Dresselhaus2008,gtpack2}. Therefore:

\begin{equation}\label{TransfH0}
    \hat{T}_{g}\, \hat{H}^{(0)}_{\Gamma} \,\hat{T}_{g}^{-1}=\hat{H}^{(0)}_{\Gamma} \quad   \forall \,g\in \mathcal{G} \: ,
\end{equation}
where $\hat{T}_{g}$ is the operator associated with the spatial symmetry operation $T_g$. Consequently, each eigenspace of $\hat{H}^{(0)}_{\Gamma}$ is invariant under $\mathcal{G}$. Since the Bravais translations act trivially at $\Gamma$, the corresponding group representation factors through the crystallographic point group $\mathcal{G}/\mathcal{T}=\mathcal{P}$. The representation carried by a given energy eigenspace need not be irreducible; in general, it can be decomposed into a direct sum of irreducible representations (irreps) of $\mathcal P$. Here we will label by $\alpha$ the individual irreducible $\mathcal P$-invariant subspaces obtained by decomposing the energy eigenspaces of $\hat H_\Gamma^{(0)}$. Each of these subspaces, denoted by $\mathcal{H}^{(\alpha)}$ and having dimension $d_\alpha$, is an orbital multiplet spanned by a set of energy eigenfunctions $\left\{U^{(\alpha)}_i\right\}_{i=1,\dots d_\alpha}$ satisfying:
\begin{equation*}
    \hat{H}^{(0)}_\Gamma\,U^{(\alpha)}_i =E_\alpha\,U^{(\alpha)}_i \: ,
\end{equation*}
and  transforming  under the group  $\mathcal{P}$ according to~\cite{Dresselhaus2008,BirPikus1974}:
\[
\hat{T}_{g}\,U^{(\alpha)}_j=U^{(\alpha)}_i\left[D^{(\alpha)}_g\right]_{ij} \quad   \forall\, g \in \mathcal{P} \: ,
\]
where $\left[D^{(\alpha)}_g\right]$ is the unitary matrix realization of an irrep $D^{(\alpha)}$ with dimension $\mathrm{dim}D^{(\alpha)}=d_\alpha$. Unless otherwise stated, repeated indices are summed following the Einstein convention. There may be situations where different irrep multiplets, for which $\alpha_1\neq\alpha_2$, correspond to the same value of the $\Gamma$-point energy, $E_{\alpha_1}=E_{\alpha_2}$. Such degeneracies may be accidental or imposed by additional symmetry constraints. Time reversal (complex conjugation) maps an orbital multiplet transforming according to $D^{(\alpha)}$ onto a multiplet transforming according to the conjugate representation $D^{(\alpha) *}$. We denote the latter multiplet by $\alpha^*$. 

Since the orbital Hamiltonian $\hat{H}_{\Gamma}^{(0)}$ is time-reversal invariant, when $D^{(\alpha) *}$ is inequivalent to $D^{(\alpha)}$, both multiplets are different but occur at the same energy (i.e., $E_{\alpha^*}=E_\alpha$) and must be retained together in any subspace intended to preserve time-reversal symmetry~\cite{Dresselhaus2008,Herring1937}. It can also occur that different multiplets, for which $\alpha_1\neq\alpha_2$, transform according to the same irrep, $D^{(\alpha_1)}\sim D^{(\alpha_2)}$, irrespective of whether their energies differ; such multiplets can be coupled already at $k^0$ in the effective Hamiltonian, as happens for the several $A_1$ and $E$ multiplets of BiTeI (Sec.~\ref{sec:9band}). The expansion of the spinor Bloch amplitudes $U_{b\kv}$ in the chosen basis is written as:
\begin{equation}\label{EQ:Bloch_k0_decoupled}
    U_{b\kv} =\sum_{\alpha,i,\sigma} c^{(b\kv)}_{\alpha,i,\sigma} \:\left( U^{(\alpha)}_i \Lambda_\sigma\right)= \sum_{\alpha,i}\, U^{(\alpha)}_i  \underbrace{\left[
    \begin{array}{l}
        c^{(b\kv)}_{\alpha,i,+}\\[0.5ex] c^{(b\kv)}_{\alpha,i,-}
    \end{array}
\right]}_{=:\tilde{c}^{(b\kv)}_{\alpha,i}}\: .
\end{equation}
The differential eigenvalue problem \eqref{EQ:UEQ} is then transformed into an (infinite) matrix eigenvalue problem:

\begin{equation}\label{EQ:Schr_Like_b}
    \sum_{\beta,j} {H}_{\alpha,i;\beta,j}(\bm{k},\bm{s})\:\tilde{c}^{({b\kv})}_{\beta,j}= E_b(\kv)\:\tilde{c}^{({b\kv})}_{\alpha,i} \, ,
\end{equation}
where ${H}_{\alpha,i;\beta,j}(\bm{k},\bm{s})$ are 2$\times$2 spin-space matrices, formed from the matrix elements of Hamiltonian (\ref{eq:hamkps}) between the basis functions. The solution of \eqref{EQ:Schr_Like_b} would in principle provide the energies $E_b(\kv)$ giving the full band structure and the coefficients $\tilde{c}^{(b\kv)}_{\alpha,i}\in\mathbb{C}^2$ necessary to reconstruct the Bloch amplitudes $U_{b\kv}$. The choice of basis $ \left\{\:U^{(\alpha)}_i \Lambda_\sigma \: \right\}_{\alpha,i,\sigma} $ we have made can be called the spin-factorized $\kp$ representation of the original  eigenvalue problem. Note that $\left\{\:U^{(\alpha)}_i \Lambda_\sigma \: \right\}_{\alpha,i,\sigma}$ are the eigenstates at $\Gamma$ without including SOC. 

An alternative formulation, which can be termed the spin-coupled $\kp$ method, starts from the eigenstates of the complete $\Gamma$-point Hamiltonian,
\(\hat{H}^{(0)}_{\Gamma}+ \hat{V}^{(\mathrm{SO})}_{\Gamma},\) including the $\bm{k}$-independent SOC. Such spinor functions $\left\{U^{\left(\mathrm{SO,\nu}\right)}_i\right\}_i$ do not in general factorize into orbital and spin parts, and should then be classified according to the double-valued irreps of the double group of $\mathcal{P}$~\cite{Dresselhaus2008,Koster1963}. In this work, we adopt the spin-factorized formulation, which starts from the spin-degenerate levels $E_\alpha$ classified according to their orbital symmetry, and the various effects from the SOC are incorporated afterward within this basis to account for the resulting spin-dependent splittings and hybridizations. Importantly, the factorized basis does not entail neglecting the SOC or treating it as a weak perturbation: it is retained in the Hamiltonian matrix and can be handled non-perturbatively within the chosen model space.

The eigenvalue problem \eqref{EQ:Schr_Like_b} has infinite dimension. Its specification would therefore require an infinite number of parameters. Truncated large-basis $\kp$ Hamiltonians have been proposed for several materials to model the energy spectrum $E_b(\bm{k})$ across all or a wide part of  the BZ~\cite{CardonaPollak1966,Richard2004,zunger,Faria2016,InSe}. However, many applications require an accurate description only within a restricted energy and wave vector window (in the present case around the $\Gamma$-point). The Löwdin formulation of quasi-degenerate perturbation theory provides a controlled mathematical procedure to construct an effective downfolded finite-dimensional Hamiltonian for this purpose~\cite{Lowdin1951,Winkler2003,loehr}.

Let us assume that we are interested in the energies near a finite set of levels $\left\{ E_\alpha\right\}_{\alpha\in A}$. As noted above, we assume throughout the work that the retained set $A$ is closed under time reversal, so that $\alpha \in A$ implies $\alpha^* \in A$. The retained space  has dimension $D_A=2\sum_{\alpha\in A}d_\alpha$. The remaining set of eigenvalues  is  denoted by $\left\{E_\gamma\right\}_{\gamma\in B}$. The partition of the bands into subsets $A$ and $B$ is a modeling choice, which depends on the material under study and the goals one has in mind. 

The Löwdin procedure results in an effective Hamiltonian in the retained space which can be formally written as:
\begin{equation}\label{eq:HX_REDUCED}
    \hat{H}^{\mathrm{eff}}(\bm{k},\bm{s})= \sum_{\alpha\in A,i}\sum_{\beta\in A,j}\, \bar{H}_{\alpha,i;\beta,j}(\bm{k},\bm{s})\,\hat{X}^{(\alpha,i;\beta,j)} \, ,
\end{equation}
in terms of the transition operators
\[
\hat{X}^{(\alpha,i;\beta,j)} =\left|  U^{(\alpha)}_i \right >\left< U^{(\beta)}_j\right |
\: ,
\]
and the 2$\times$2 spin-space matrices resulting from the application of the Löwdin downfolding procedure to the infinite-dimensional Hamiltonian matrix in \eqref{EQ:Schr_Like_b},
\begin{equation}
    \bar{H}_{\alpha,i;\beta,j}(\bm{k},\bm{s})= E_\alpha\,\delta_{\alpha,\beta}\,\delta_{i,j}\,\mathbb{I} +\bar{H}'_{\alpha,i;\beta,j}(\bm{k},\bm{s})\, ,
\end{equation}
with
\begin{equation}
\label{PolynomialDeltak}
    \begin{aligned}
    &\bar{H}'_{\alpha,i;\beta,j}( \bm{k},\bm{s})\!=\!\bar{c}^{(\alpha,i;\beta,j)} \mathbb{I}\\
    &+\bar{c}^{(\alpha,i;\beta,j)}_r  k^r\mathbb{I} +\bar{c}^{(\alpha,i;\beta,j)}_{rs}  k^r   k^s\mathbb{I} \\
    &+\bar{\omega}^{(\alpha,i;\beta,j)}_{m} s^m +\bar{\delta}^{(\alpha,i;\beta,j)}_{r m}   k^r s^m\\
    &+\bar{c}^{(\alpha,i;\beta,j)}_{rst}  k^r   k^s  k^t\mathbb{I}+\cdots\:\\
    &+\bar{\delta}^{(\alpha,i;\beta,j)}_{r s m}  k^r k^s s^m +\bar{\delta}^{(\alpha,i;\beta,j)}_{r s t m} k^r  k^s k^t s^m+\cdots\,,
    \end{aligned}
\end{equation}
where $\mathbb{I}$ is the $2\times2$ identity matrix. This downfolding procedure renormalizes the parameters of the original Hamiltonian and generates additional terms of higher order in $\bm{k}$~\cite{Luttinger1955,Winkler2003,loehr}. Explicit expressions for the parameters ($\bar{c}$, $\bar\omega$, $\bar\delta$) appearing in Eq.~\eqref{PolynomialDeltak} in terms of matrix elements of the various terms in the original Hamiltonian between basis functions $\left\{U^{(\alpha)}_i\right\}_{\alpha,i}$ are a priori obtainable from the Löwdin quasi-degenerate perturbation theory. These expressions, which rapidly become involved, may, in principle, be evaluated to calculate or estimate the values of the parameters, once (exact or qualitative) knowledge of the $\Gamma$-point Bloch wave functions is available \cite{zunger,Winkler2003}. 

However, there exists an alternative route to obtain $\hat{H}^{\mathrm{eff}}(\bm{k},\bm{s})$ that bypasses the direct calculation or fit of the unrestricted and potentially redundant Cartesian parametrization in \eqref{PolynomialDeltak}. Instead, it determines a complete set of linearly independent Hamiltonian terms allowed by the symmetries of the retained space, to a chosen order in $\bm{k}$. Their coefficients, which now constitute a minimal set of parameters, are then obtained from microscopic matrix elements, fitted to first-principles dispersions, or constrained by experiment. This route, originally developed by Luttinger~\cite{Luttinger1956}, later formalized by Bir and Pikus~\cite{BirPikus1974}, and further developed by Winkler~\cite{Winkler2003}, is usually called the Method of Invariants. In the following subsection, we sketch the formulation of the Method of Invariants as implemented in this work.

\subsection{Method of Invariants}
We first note that Eq.~\eqref{PolynomialDeltak} allows us to rewrite the Hamiltonian~\eqref{eq:HX_REDUCED} as
\begin{equation}\label{Halphabeta}
    \hat{H}^{\mathrm{eff}}(\bm{k},\bm{s})= \sum_{\alpha\in A}E_\alpha\,\hat{1}^{(\alpha)}\,\mathbb{I} +\sum_{\bm{\mathcal{K}}}\sum_{\alpha,\beta \in A} \hat{H}^{(\alpha;\beta)}_{\bm{\mathcal{K}}} \: ,
\end{equation}
with $\hat{1}^{(\alpha)}=\sum_{i} \hat{X}^{(\alpha,i;\alpha,i)}$, and
\begin{equation}
\label{HmathcalKr1r2}
    \hat{H}^{(\alpha;\beta)}_{\bm{\mathcal{K}}} :=\sum_{i,j}\, \left( \bar{C}^{(\alpha,i;\beta,j)}_{\bm{\mathcal{K}}\,;\,r_1 r_2\dots}\;{\mathcal{K}}^{r_1r_2\dots}\right)  \hat{X}^{(\alpha,i;\beta,j)} \, ,
\end{equation}
where $\bm{\mathcal{K}}$ generically denotes the tensors (with Cartesian components ${\mathcal{K}}^{r_1r_2\dots})$ obtainable from tensor products of the polar vector $\bm{k}\,\mathbb {I}$ and the axial vector $\bm{s}$, and $\bar{C}^{(\alpha,i;\beta,j)}_{\bm{\mathcal{K}}\,;\,r_1 r_2\dots}$ are the corresponding parameters (see Table~\ref{TENSORS}).\footnote{External perturbations enter in the same way, as additional tensors with definite spatial character and time-reversal parity: a uniform electric field $\mathbf E$ is a polar vector, even under time reversal (Sec.~\ref{sec:fields}), while a magnetic field $\mathbf B$ is an axial vector, odd under time reversal.}

The tensors $\bm{\mathcal{K}}$ have well-defined transformation properties under the orthogonal transformations $O\in O(3)$:
\begin{equation}
    \left( O \bm{\mathcal K}\right)^{t_1t_2\dots}= \mathrm{det}\left(O\right)^{\gamma_{\bm{\mathcal K}}} \left[O\right]^{t_1}_{\mkern7mu r_1}\left[O\right]^{t_2}_{\mkern7mu r_2}\dots {\mathcal{K}}^{r_1r_2\dots}\, .
\end{equation}
Here $\gamma_{\bm{\mathcal K}}=0$ or $=1$ depending on whether $\bm{\mathcal{K}}$ is a proper tensor or a pseudotensor, respectively (see Table~\ref{TENSORS}). In addition, each tensor $\bm{\mathcal{K}}$ can be assigned a well-defined time-reversal parity $\eta_{\bm{\mathcal K}}=(-1)^{n_k}(-1)^{n_s}$, where $n_k$ and $n_s$ are the orders of $\bm{k}$ and $\bm{s}$ within the tensor $\bm{\mathcal{K}}$ (see Table~\ref{TENSORS}).

\begin{table}[t]
\caption{Tensors appearing in the Hamiltonian \eqref{Halphabeta}, constructed from the wave vector $\bm{k}$ and the spin vector $\bm{s}$. The spatial character is coded by $\gamma_{\bm{\mathcal{K}}}$ and the time-reversal parity by $\eta_{\bm{\mathcal{K}}}$. The last column lists the associated coefficients in the notation used in \eqref{PolynomialDeltak}.}
\label{TENSORS}
\renewcommand{\arraystretch}{1.3}
\begin{ruledtabular}
\begin{tabular}{lccc}
$\mathcal{K}^{r_1 r_2 \cdots}$ & character ($\gamma_{\bm{\mathcal{K}}}$) & $\eta_{\bm{\mathcal{K}}}$ & $\bar{C}^{(\alpha,i;\beta,j)}_{\bm{\mathcal{K}};\,r_1 r_2\dots}$\\[2pt] 
\hline
\rule{0pt}{12pt}$\mathbb{I}$ & proper scalar (0) & $+1$ & $E_\alpha\delta_{\alpha\beta}\delta_{ij}$, $\bar{c}^{(\alpha,i;\beta,j)}$\\
$k^r\,\mathbb{I}$ & proper vector (0) & $-1$ & $\bar{c}^{(\alpha,i;\beta,j)}_r$\\
$k^r k^s\,\mathbb{I}$ & proper tensor (0) & $+1$ & $\bar{c}^{(\alpha,i;\beta,j)}_{rs}$\\
$s^m$ & pseudovector (1) & $-1$ & $\bar{\omega}^{(\alpha,i;\beta,j)}_{m}$\\
$k^r s^m$ & pseudotensor (1) & $+1$ & $\bar{\delta}^{(\alpha,i;\beta,j)}_{rm}$\\
$\dots$ & $\dots$ & $\dots$ & $\dots$\\
\end{tabular}
\end{ruledtabular}
\end{table}

The final goal of the Method of Invariants is to find the most general form of the Hamiltonian operator $\hat{H}^{\mathrm{eff}}(\bm{k},\bm{s})$ in Eq.~\eqref{Halphabeta} that satisfies the following transformation property under the point group $\mathcal{P}$:
\begin{equation}\label{TransfHks}
    \hat{T}_{g}  \, \hat{H}^{\mathrm{eff}}(\bm{k},\bm{s})\, \hat{T}_{g} ^{-1}=\hat{H}^{\mathrm{eff}}\left(\:O_{g }\bm{k}\:,\: \mathrm{det}\left(O_{g }\right)\,O_{g }\bm{s} \:\right)   \: ,
\end{equation}
where $O_{g}$ is the spatial orthogonal transformation associated with $g\in\,\mathcal{P}$. Here $\hat T_g$ acts on the orbital factor only, and the spin enters as the external axial vector $\bm s$. The time-reversal operator $\hat K$ used below acts on both the orbital and the spin parts, which is why $\bm s$ is not reversed in Eq.~\eqref{TRHks}. This covariance rule derives directly from the invariance of the original microscopic Hamiltonian  \eqref{H_Dchrodinger-Pauli} under the crystal space group $\mathcal{G}$. Our presentation of the Method of Invariants proceeds in two steps:

{\em First Step}. The Hamiltonian  $\hat{H}^{\mathrm{eff}}(\bm{k},\bm{s})$ in Eq.~\eqref{Halphabeta} naturally decomposes into terms associated with the different tensors $\bm{\mathcal{K}}$. Each of these terms in turn decomposes into blocks $\hat{H}^{(\alpha; \beta)}_{\bm{\mathcal{K}}}$, which are operators between the multiplets $\mathcal{H}^{(\beta)}$ and $\mathcal{H}^{(\alpha)}$. Let us consider one such term, for a fixed pair of multiplets $(\alpha,\beta)$. Our first step is to express the set of operators $\left\{\hat{X}^{(\alpha,i;\beta,j)}\right\}_{i,j}$ appearing in Eq.~\eqref{HmathcalKr1r2} in terms of  operators that transform irreducibly under $\mathcal{P}$. This is systematically achieved by first decomposing the representation $D^{(\alpha)}\otimes D^{(\beta)*}$ as a direct sum of irreps $D^{(\kappa)}$:
\[
    D^{(\alpha)} \otimes D^{(\beta)*}\sim \underset{\kappa}{\bigoplus} \: D^{(\kappa)} \quad .
\]
Here $\kappa$ is explicitly defined as a label for individual occurrences of irreps, meaning that in some instances $\kappa_1\neq\kappa_2$ can correspond to equivalent irreps,  $D^{(\kappa_1)}\sim D^{(\kappa_2)}$. The Clebsch--Gordan coefficients associated with the above reduction are denoted by~\cite{Koster1963,Dresselhaus2008}:
\[
    \left\langle\alpha i, \beta^* j \mid \kappa  \nu\right\rangle \equiv \left(
    \begin{array}{cc}
        D^{(\alpha)}  & D^{(\beta)*} \\
        i & j
        \end{array}
    \right|\left.
    \begin{array}{c}
        D^{(\kappa)} \\
        \nu
    \end{array}
    \right)\equiv\left[S\right]_{(\alpha,i;\beta,j)\,(\kappa\nu)}   \: ,
\]
where $\nu$ runs from 1 to $d_\kappa= \mathrm{dim}D^{(\kappa)}$. Now, the following set of operators can be introduced:
\begin{equation*}
\begin{split}
\hat{X}^{(\kappa\nu)}&=\hat{X}^{(\alpha,i;\beta,j)}\,\left[S\right]_{(\alpha,i;\beta,j)\,(\kappa\nu)}\\
&=\left[S\right]_{(\alpha,i;\beta,j)\,(\kappa\nu)}\,\left|U^{(\alpha)}_i\right>\left<U^{(\beta)}_j\right|\:.
\end{split}
\end{equation*}
Each set of these new operators for fixed $\kappa$, $\left\{ \hat{X}^{(\kappa \nu)} \right\}_\nu$, transforms under $\mathcal{P}$ as the irrep $D^{(\kappa)}$, i.e.:
\begin{equation}\label{TransXkappanu}
    \hat{T}_{g }\:\hat{X}^{(\kappa \nu)}\:\hat{T}_{g }^{-1}=\hat{X}^{(\kappa \nu')}\: \left[D^{(\kappa)}_g\right]_{\nu'\nu} \quad \forall\, g\in\mathcal{P}\quad .
\end{equation}
The inverse relation:
\[
    \hat{X}^{(\alpha,i;\beta,j)}=\left[S\right]_{(\alpha,i;\beta,j)\,(\kappa\nu)}^*\:\hat{X}^{(\kappa \nu)} \quad 
\]
allows us to write \eqref{HmathcalKr1r2} as:
\begin{equation}\label{X}
    \hat{H}^{(\alpha;\beta)}_{\bm{\mathcal{K}}}=\sum_{\kappa}\sum_\nu\, {H}_{\bm{\mathcal{K}}}^{(\kappa \nu)}  \, \hat{X}^{(\kappa \nu)} \, ,
\end{equation}
where we have introduced the notation:

\begin{equation}\label{Hirreptensor}
    {H}_{\bm{\mathcal{K}}}^{(\kappa \nu)}:= \left( \bar{C}^{(\alpha,i;\beta,j)}_{\bm{\mathcal{K}}\,;\,r_1 r_2\dots}\:\left[S\right]_{(\alpha,i;\beta,j)\,(\kappa\nu)}^*\right) \;{\mathcal{K}}^{r_1r_2\dots} \: . 
\end{equation}

{\em Second Step}.  
The transformation property \eqref{TransfHks}, when applied to \eqref{Halphabeta}, leads to the corresponding transformation law for each term $\hat{H}^{(\alpha;\beta)}_{\bm{\mathcal{K}}}$:
\begin{equation}\label{TransfHK}
    \hat{T}_{ g} \,\hat{H}^{(\alpha;\beta)}_{\bm{\mathcal{K}}} \,\hat{T}_{ g}^{-1}= \hat{H}^{(\alpha;\beta)}_{O_g\bm{\mathcal K}} \quad \forall\, g\in\mathcal{P}\quad .
\end{equation}
Substituting Eq.~\eqref{X} into Eq.~\eqref{TransfHK} and using Eq.~\eqref{TransXkappanu}, we find the condition
\[
{H}_{O_g\bm{\mathcal{K}}}^{(\kappa
\mu)}=\sum_\nu \left[D^{(\kappa)}_g\right]_{\mu\nu}\,{H}_{\bm{\mathcal{K}}}^{(\kappa
\nu)} 
\quad 
\forall\,g\in\mathcal{P} \: .
\]
This is achieved in the most general way by constructing ${H}_{\bm{\mathcal{K}}}^{(\kappa \nu)}$ as a linear combination of all the linearly independent irreducible tensors transforming as $D^{(\kappa)}$ that can be formed from the tensor ${\bm{\mathcal{K}}}$:
\begin{equation}\label{LC}
    {H}_{\bm{\mathcal{K}}}^{(\kappa \nu)}=\sum_{L} a_{\bm{\mathcal{K}};L}^{(\kappa )}\,{t_{\bm{\mathcal{K}};L}^{(\kappa \nu)}} \: .
\end{equation}
Here,
\[
    t_{\bm{\mathcal{K}};L}^{(\kappa \nu)}=x^{(\kappa \nu)}_{ L\,;\,r_1 r_2\dots}\;{\mathcal{K}}^{r_1r_2\dots} \quad \nu=1,\dots,d_\kappa \quad ,
\]
are the components of the irreducible tensor $\bm{t}_{\bm{\mathcal{K}};L}^{(\kappa)}$. The numerical coefficients $\left\{x^{(\kappa\nu)}_{L\,;\,r_1 r_2\dots}\right\}_{\nu=1,\dots,d_\kappa}$ are  obtained by imposing:
\begin{equation}\label{irredtensor}
    {t}_{O_g\bm{\mathcal{K}};L}^{(\kappa \mu)}=\sum_\nu \left[D^{(\kappa)}_g\right]_{\mu\nu}\,{t}_{\bm{\mathcal{K}};L}^{(\kappa \nu)}  \quad  \forall\,g\in\mathcal{P} \: .
\end{equation}

At this point,  
the blocks introduced in Eq.~\eqref{X} can be written as
\begin{equation}
\label{HinvarianstPREV}
    \hat{H}^{(\alpha;\beta)}_{\bm{\mathcal{K}}}=  \sum_{\kappa}\sum_{L}a_{\bm{\mathcal{K}};L}^{(\alpha\beta\to\kappa)}\,\hat{I}_{\bm{\mathcal{K}};L}^{(\alpha\beta\to\kappa)} \: ,
\end{equation}
where we have introduced the so-called symmetry-allowed invariants (invariant operators):
\begin{equation}
    \hat{I}_{\bm{\mathcal{K}};L}^{(\alpha\beta\to\kappa)} =\sum_\nu\, {t}_{\bm{\mathcal{K}};L}^{(\kappa \nu)}  \, \hat{X}^{(\kappa \nu)} \: .
\end{equation}
The transformation properties of $\left\{\hat{X}^{(\kappa\nu)}\right\}_{\nu}$ in Eq.~\eqref{TransXkappanu} and  $\left\{t_{\bm{\mathcal{K}};L}^{(\kappa\nu)}\right\}_{\nu}$ in Eq.~\eqref{irredtensor} guarantee that Eq.~\eqref{TransfHK} holds. Indeed,
\[
\begin{aligned}
    \hat{T}_g \,\hat{I}_{\bm{\mathcal{K}};L}^{(\alpha\beta\to\kappa)}\, \hat{T}_g^{-1} & =\sum_{\nu} {t}_{\bm{\mathcal{K}};L}^{(\kappa \nu)}\hat{X}^{(\kappa \mu)}\: \left[D^{(\kappa)}_g\right]_{\mu\nu} \\
    & =  {t}_{O_g\bm{\mathcal{K}};L}^{(\kappa \mu)}   \hat{X}^{(\kappa \mu)}   =\hat{I}_{O_g\bm{\mathcal{K}};L}^{(\alpha\beta\to\kappa)} \quad .
\end{aligned}
\]
This explicitly proves the required covariance relation. Note that in Eq.~\eqref{HinvarianstPREV} we have introduced the notation $(\alpha\beta\to\kappa)$ to indicate that both the coefficients and the invariants depend not only on $\kappa$ but  also  on the ordered pair of multiplets $(\alpha, \beta)$.

The coefficients $a_{\bm{\mathcal{K}};L}^{(\alpha\beta\to\kappa)}$ in  Eq.~\eqref{HinvarianstPREV} can in principle be related to specific Hamiltonian matrix elements, but these relations quickly become involved. In practice, the coefficients of the invariants are treated as phenomenological parameters of the Hamiltonian model that have to be fitted. For the reduced models of Sec.~\ref{sec:reduced} we generate the invariants numerically by projecting every product of a monomial in $\bm k$ and a Hermitian matrix onto the identity representation of $\mathcal P$ and time reversal, which spans the same space as the construction above; we have checked this against an explicit Clebsch--Gordan construction for all the bases used here, up to fourth order in $\bm k$. The 18-band Hamiltonian of Sec.~\ref{sec:9band} was generated with GTPack~\cite{gtpack1,gtpack2}.

\subsection{Hermiticity and time-reversal symmetry}

Spatial symmetry determines the symmetry-allowed invariants entering Eq.~\eqref{HinvarianstPREV}, but the associated parameters are not necessarily independent. Hermiticity and time-reversal symmetry impose the final restrictions. We first consider Hermiticity. Since
\begin{equation}
    \left[\hat X^{(\alpha,i;\beta,j)}\right]^\dagger = \hat X^{(\beta,j;\alpha,i)},
\end{equation}
and the tensor components $\mathcal{K}^{r_1r_2\ldots}$ considered here are Hermitian, Hermiticity of the Hamiltonian dictates that the blocks in Eq.~\eqref{HinvarianstPREV} must satisfy
\begin{equation}
\label{Hermalphabeta}
    \left[\hat H_{\bm{\mathcal{K}}}^{(\alpha;\beta)}\right]^\dagger = \hat H_{\bm{\mathcal{K}}}^{(\beta;\alpha)} .
\end{equation}

Note that Hermitian conjugation maps an invariant belonging to the $(\alpha, \beta)$ block onto a linear combination of invariants belonging to the $(\beta, \alpha)$ block. We may therefore define numerical matrices $\left[\mathrm{V}_{\bm{\mathcal{K}}}^{(\alpha\beta\to\kappa)}\right]$  through
\begin{equation}\label{IHermiticity]}
    \left[\hat{I}_{\bm{\mathcal{K}};L}^{(\alpha\beta\to\kappa)} \right]^{\dagger} =\sum_{L^{\prime}}\left[\mathrm{V}_{\bm{\mathcal{K}}}^{(\alpha\beta\to\kappa)}\right]_{L^{\prime} L} \hat{I}_{\bm{\mathcal{K}};L'}^{(\beta\alpha\to\kappa^*)} \: .
\end{equation}
Substitution of Eq.~\eqref{IHermiticity]} into Eq.~\eqref{Hermalphabeta} therefore gives the Hermiticity constraint on the parameters:
\begin{equation}\label{asHermit}
    a_{\bm{\mathcal{K}};L'}^{(\beta\alpha\to\kappa^*)}= \sum_L\left[\mathrm{V}_{\bm{\mathcal{K}}}^{(\alpha\beta\to\kappa)}\right]_{L^{\prime} L}\left[a_{\bm{\mathcal{K}};L}^{(\alpha\beta\to\kappa)}\right]^* \: .
\end{equation}
The original Hamiltonian \eqref{H_Dchrodinger-Pauli} exhibits 
time-reversal invariance, i.e., $\hat{K}\,\hat{H}\,\hat{K}^{-1}=\hat{H}$, where $\hat{K}=-i\sigma_y\,\mathcal{C}$ is the antiunitary time-reversal operator for a spin-$1/2$ particle. Here, $\mathcal C$ denotes the complex-conjugation operator, whose action on a spinor $\Psi=\sum_\sigma \Psi_\sigma \Lambda_\sigma$ is $\mathcal C\Psi=\sum_\sigma  \Psi_\sigma^* \Lambda_\sigma$~\cite{Dresselhaus2008,Winkler2003}. Because $\Gamma$ is a time-reversal-invariant momentum, the eigenstates at $\Gamma$ show Kramers degeneracy~\cite{Kramers1930,Herring1937}.

The time-reversal invariance condition on $\hat{H}$ imposes the following transformation rule on the effective Bloch Hamiltonian:
\begin{equation}
\label{TRHks}
    \hat{K}\, \hat{H}^{\rm eff}(\bm{k},\bm{s})\, \hat{K}^{-1}=\hat{H}^{\rm eff}(-\bm{k}, {\bm{s}})  \:  .
\end{equation}
The corresponding condition at the block level is
\begin{equation}
\label{TRblock}
    \hat{K}\, \hat{H}_{\bm{\mathcal{K}}}^{(\alpha ; \beta)} \,\hat{K}^{-1}= (-1)^{n_k} \hat{H}_{\bm{\mathcal{K}}}^{(\alpha^* ; \beta^*)}\: ,
\end{equation}
where $n_k$ is the degree of $\bm{k}$ in $\bm{\mathcal{K}}$. Note that the time-reversed invariants of the block $(\alpha, \beta)$ can be expressed in the invariant basis of the time-reversed block $\left(\alpha^*, \beta^*\right)$. If we introduce the corresponding numerical matrices $\left[\mathrm{W}_{\bm{\mathcal{K}}}^{(\alpha\beta\to\kappa)}\right]$ by
\begin{equation*}
    \hat{K}\, \hat{I}_{\bm{\mathcal{K}};L}^{(\alpha\beta\to\kappa)}\,\hat{K}\,^{-1}=(-1)^{n_s}\sum_{L^{\prime}}\left[\mathrm{W}_{\bm{\mathcal{K}}}^{(\alpha\beta\to\kappa)}\right]_{L^{\prime} L} \hat{I}_{\bm{\mathcal{K}};L'}^{(\alpha^*\beta^*\to\kappa^*)} \: ,
\end{equation*}
where $n_s$ is the degree of $\bm{s}$ in $\bm{\mathcal{K}}$, imposing Eq.~\eqref{TRblock} leads to the time-reversal constraint for the parameters:
\begin{equation}
\label{asTR}
    a_{\bm{\mathcal{K}};L'}^{(\alpha^*\beta^*\to\kappa^*)}= \eta_{\bm{\mathcal{K}}}\sum_{L }\left[\mathrm{W}_{\bm{\mathcal{K}}}^{(\alpha\beta\to\kappa)}\right]_{L^{\prime} L} \left[a_{\bm{\mathcal{K}};L}^{(\alpha\beta\to\kappa)}\right]^*  \: ,
\end{equation}
where $\eta_{\bm{\mathcal K}}=(-1)^{n_k}(-1)^{n_s}$ is the time-reversal parity of the tensor $\bm{\mathcal{K}}$. For $C_{3v}$ all single-group irreps are real, so that $\alpha^*=\alpha$ and the time-reversal constraint \eqref{asTR} relates each block to itself, fixing the phase of each coefficient.

Equations \eqref{asHermit} and \eqref{asTR}, together with the point-group restrictions already incorporated into the invariant construction, define the admissible real parameter space of the effective Hamiltonian within the chosen basis and truncation order. The explicit form of the invariant operators and the numerical values of their coefficients depend on the chosen symmetry-adapted orbital basis, including its phase conventions, as well as on the Clebsch--Gordan and irreducible-tensor bases employed in their construction. The matrices $\mathrm{V}_{\bm{\mathcal K}}^{(\alpha\beta\to\kappa)}$ and $\mathrm{W}_{\bm{\mathcal K}}^{(\alpha\beta\to\kappa)}$, which describe the action of Hermitian conjugation and time reversal on the invariant operators, inherit this convention dependence. Under consistent changes of basis, the invariant operators, their coefficients, and the matrices $\mathrm{V}_{\bm{\mathcal K}}$ and $\mathrm{W}_{\bm{\mathcal K}}$ undergo compensating transformations that leave the effective Hamiltonian and its physical predictions unchanged. Consequently, the signs, phases, and reality properties of individual Hamiltonian parameters must always be understood relative to explicitly specified basis conventions. The physical content of the constraints \eqref{asHermit} and \eqref{asTR}, i.e., the set of admissible Hamiltonians, is, however, independent of these choices.

A convenient practical procedure is to first construct the complete set of spatially allowed invariants and then impose Eqs.~\eqref{asHermit} and \eqref{asTR} on the parameters of the Hamiltonian. After redundant invariants have been removed and 
the Hermiticity and time-reversal constraints solved, 
the resulting expansion Eq.~\eqref{HinvarianstPREV} provides a linearly independent parametrization of the symmetry-allowed Hermitian Hamiltonians within the selected retained space and truncation order. Additional basis-gauge transformations may relate different parametrizations of the same physical model.

\subsection{Effective problem in the reduced model space}
\label{sec:spin}

The Method of Invariants determines the symmetry-allowed operator structure but not the numerical values of its coefficients. These may in principle be extracted from microscopic matrix elements but are more commonly determined by fitting appropriate first-principles observables, with experimental data providing independent constraints and validation \cite{Rinke2008,Faria2016,Oliver2020,dft2kp}. The resulting parametrized Hamiltonian is
\begin{equation}
\begin{split}
\hat{H}^{\mathrm{eff}}(\bm{k},\bm{s})&=\sum_{\alpha\in A}E_\alpha\,\hat{1}^{(\alpha)}\,\mathbb{I}\\
&+\sum_{\bm{\mathcal{K}}}\sum_{\alpha,\beta\in A}\sum_{\kappa}\sum_{L}a_{\bm{\mathcal{K}};L}^{(\alpha\beta\to\kappa)}\,\hat{I}_{\bm{\mathcal{K}};L}^{(\alpha\beta\to\kappa)}\:,
\end{split}
\end{equation}
and the finite $D_A\times D_A$ matrix eigenvalue problem
\begin{equation}
\label{EQ:Schr_Like_b_REDUCED}
    \sum_{\beta\in A,j} \left< U^{(\alpha)}_i\right | \hat{H}^{\mathrm{eff}}(\bm{k},\bm{s}) \left|  U^{(\beta)}_j \right > \:\tilde{c}^{({b\kv})}_{\beta,j}= E_b(\kv)\:\tilde{c}^{({b\kv})}_{\alpha,i} \, ,
\end{equation}
can be solved to obtain an approximation to band energies and Bloch amplitudes in the neighborhood of $\Gamma$.

An effective Hamiltonian incorporates the influence of states outside the retained space into its parameters. Consequently, even when its eigenvalues accurately reproduce the band dispersions, its eigenvectors need not be good approximations to the complete microscopic Bloch spinors, particularly when SOC induces substantial admixtures of states outside the retained space.
Therefore,
the bare projected spin operator
\begin{equation}
\bm{s}_A=\hat{P}_A\,\bm{s}\,\hat{P}_A \: ,
\label{eq:spin_direct_sum_A}
\end{equation}
with
\begin{equation}
\hat P_A=\left(\sum_{\alpha\in A,i} 
\hat{X}^{(\alpha,i;\alpha,i)}\right)\,\mathbb{I} \: ,
\end{equation}
is not guaranteed to reproduce the exact physical spin expectation values. A consistent effective description must also account for the transformation of the spin operator. If a unitary transformation $\mathcal{U}_L(\bm{k})$ 
block-diagonalizes the microscopic Hamiltonian, the corresponding effective spin operator would be~\cite{Winkler2003,Bravyi2011}
\begin{equation}
\bm{s}_A^{\mathrm{eff}}(\bm{k})
=\hat{P}_A \, \mathcal{U}_L(\bm{k})^\dagger\,{\bm{s}}\,\mathcal{U}_L(\bm{k}) \,\hat{P}_A \: .
\label{eq:spin_lowdin}
\end{equation}
In the present work, however, the effective Hamiltonians are constructed directly using the Method of Invariants, without an explicit Löwdin transformation. We therefore parametrize the effective spin operator independently as
\begin{equation}
{\bm{s}}_A^{\mathrm{eff}}(\bm{k})
={\bm{s}}_A + \sum_\lambda b_\lambda{\bm{\mathcal S}}_\lambda(\bm{k}),
\label{eq:spin_invariant_expansion}
\end{equation}
where the corrections form a complete set of independent Hermitian matrix invariants that transform as an axial vector under the crystal point group and are odd under time reversal. Their coefficients $b_\lambda$
are not determined by the energy-band dispersion alone;
they are constrained by {\em ab initio} spin matrix elements 
and fitted spin textures.

The explicit forms for ${\bm{s}}_A^{\mathrm{eff}}(\bm{k})$ for the reduced conduction- and valence-band models, together with the determination of their parameters, are given in Appendices \ref{app:B} and \ref{app:C}, respectively.
They will be used below to calculate the  expectation values:
\begin{equation}
    \langle s_m\rangle_{b\mathbf k}
    =
    \left(c^{(b\mathbf k)}\right)^\dagger
    s_{A,m}^{\mathrm{eff}}(\mathbf k)
    c^{(b\mathbf k)} ,
    \label{eq:spin_expectation_effective}
\end{equation}
where $c^{(b\bm k)}$ is the eigenvector of Eq.~\eqref{EQ:Schr_Like_b_REDUCED}, formed by the spinors $\tilde c^{(b\bm k)}_{\alpha,i}$. These expectation values provide the spin textures predicted by the respective effective Hamiltonian models. Their quantitative accuracy will  then be assessed by comparison with first-principles spin expectation values. The following sections identify the relevant orbital multiplets of monolayer BiTeI, construct the corresponding invariant matrices, and determine their coefficients and domain of validity from first-principles calculations.

\begin{figure}[t]
\centering
\includegraphics[width=\columnwidth]{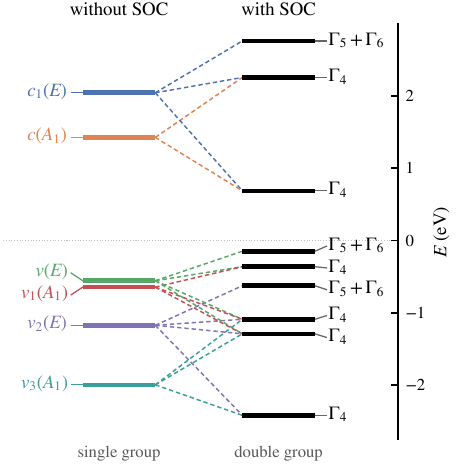}
\caption{
DFT energy levels at $\Gamma$ for monolayer BiTeI
without (left) and with (right) SOC, labeled by the irreducible representations of the single and double groups of $C_{3v}$, respectively.
The dashed lines connect each SOC Kramers pair to the no-SOC orbital multiplets that contribute more than 10\% of its weight, as obtained from the wave-function projections reported in Table~\ref{tab:gamma_overlaps}.
The levels with and without SOC share the absolute energy scale of the DFT calculations, shifted so that the valence-band maximum with SOC is at zero.}
\label{fig:gamma_levels}
\end{figure}

\section{Reference Hamiltonian for \NoCaseChange{BiTeI}}
\label{sec:9band}

\begin{table*}[t]
\caption{Orbital composition of the SOC DFT Kramers pairs at $\Gamma$ in monolayer BiTeI. The second column gives the DFT energies relative to the SOC valence-band maximum, which lies away from $\Gamma$, 0.150~eV above the highest valence level at $\Gamma$. The following six columns give the percentage weights of the projections of the SOC spinors onto the corresponding no-SOC orbital multiplets, summed over the orbital and spin components and averaged over the two states of each Kramers pair. Weights exceeding $10\%$ are highlighted in bold. The last column gives the total weight contained in the six-multiplet manifold.}
\label{tab:gamma_overlaps}
\begin{ruledtabular}
\begin{tabular}{crrrrrrrr}
Double-group irrep
& Energy (eV)
& $c_1(E)$
& $c(A_1)$
& $v(E)$
& $v_1(A_1)$
& $v_2(E)$
& $v_3(A_1)$
& Total \\
\hline
$\Gamma_5+\Gamma_6$
& $+2.758$
& \textbf{98.72}
& 0.00
& 0.36
& 0.00
& 0.54
& 0.00
& \textbf{99.62} \\

$\Gamma_4$
& $+2.253$
& \textbf{42.98}
& \textbf{55.62}
& 0.19
& 0.01
& 0.12
& 0.11
& \textbf{99.03} \\

$\Gamma_4$
& $+0.686$
& \textbf{53.52}
& \textbf{40.36}
& 3.41
& 0.22
& 1.37
& 0.05
& \textbf{98.93} \\

$\Gamma_5+\Gamma_6$
& $-0.150$
& 0.43
& 0.00
& \textbf{99.01}
& 0.00
& 0.47
& 0.00
& \textbf{99.92} \\

$\Gamma_4$
& $-0.364$
& 0.73
& 1.46
& \textbf{30.97}
& \textbf{66.54}
& 0.00
& 0.03
& \textbf{99.73} \\

$\Gamma_5+\Gamma_6$
& $-0.627$
& 0.49
& 0.00
& 0.54
& 0.00
& \textbf{98.88}
& 0.00
& \textbf{99.91} \\

$\Gamma_4$
& $-1.091$
& 0.05
& 0.00
& \textbf{27.02}
& \textbf{13.26}
& \textbf{42.53}
& \textbf{16.84}
& \textbf{99.69} \\

$\Gamma_4$
& $-1.292$
& 0.47
& 1.80
& \textbf{37.84}
& \textbf{19.34}
& \textbf{22.29}
& \textbf{17.81}
& \textbf{99.54} \\

$\Gamma_4$
& $-2.419$
& 0.49
& 0.31
& 0.18
& 0.41
& \textbf{33.33}
& \textbf{64.95}
& \textbf{99.67} \\
\end{tabular}
\end{ruledtabular}
\end{table*}

The formalism developed in Sec.~\ref{sec:inv} provides a systematic procedure for constructing symmetry-allowed effective Hamiltonians.
Its application to monolayer BiTeI requires identifying an appropriate set of orbital states and determining the dimensionality needed to describe the electronic structure near the band edges. We proceed in two stages. We first build an 18-band reference Hamiltonian on the orbital multiplets that carry the main spin--orbit hybridizations at $\Gamma$, and determine only its $\bm k$-independent part from the DFT levels and spinors at $\Gamma$; it is not used as a model at finite $\bm k$. Its symmetry and orbital content then guide the choice of the reduced bases of Sec.~\ref{sec:reduced}, whose coefficients we fit. In the case of the ML-BiTeI crystal, the relevant groups 
are $\mathcal{G}=C_{3v}^{1}$ and $\mathcal{P}=C_{3v}$. 
The character table and irreps of $C_{3v}$ and the other group-theory data 
needed to build the Hamiltonians of ML-BiTeI are summarized in Appendix~\ref{app:A}.

\subsection{Selection of the reference orbital manifold}

Figure~\ref{fig:gamma_levels} compares the energy levels at $\Gamma$ obtained from DFT calculations without and with SOC, classified according to the irreducible representations of the single and double groups of $\mathcal{P}=C_{3v}$, respectively. The orbital composition of the SOC eigenstates is quantified in  Table~\ref{tab:gamma_overlaps} by projecting the corresponding spinor wave functions onto the spin-degenerate orbital multiplets obtained without SOC.

The analysis reveals a substantial SOC-induced mixing  between different orbital multiplets.  In particular, the lowest conduction Kramers pair has comparable  contributions from the $c_1(E)$ and $c(A_1)$ multiplets, whereas the second-highest valence pair has significant contributions from both $v(E)$ and $v_1(A_1)$.  The deeper valence states exhibit a more complex hybridization, involving appreciable contributions from $v_2(E)$ and $v_3(A_1)$. In contrast, the three $\Gamma_5+\Gamma_6$ pairs  retain almost purely the character of their parent $E$ multiplets. These observations provide a microscopic justification for selecting the following manifold as the basis of our reference multiband Hamiltonian:
\begin{equation}\label{ordered_base}
    \mathcal{B}=\bigl\{ c_1(E), c(A_1), v(E), v_1(A_1), v_2(E), v_3(A_1)\bigr\} ,
\end{equation}
where the labels in parentheses specify the associated irreps of $C_{3v}$. 
Thus, $c_1$, $v$, and $v_2$ are two-dimensional $E$ multiplets, 
whereas $c$, $v_1$, and $v_3$ are one-dimensional $A_1$ multiplets. 
The symbols $c$ and $v$ designate the no-SOC conduction and valence multiplets immediately adjacent to the gap at $\Gamma$, respectively. 
The six orbital multiplets chosen account for more than $98.9\%$ 
of the weight of each of the nine SOC Kramers pairs considered
(Table~\ref{tab:gamma_overlaps}).

\subsection{The multiband reference Hamiltonian}

Including the two spin states associated with each orbital basis function, the retained Hilbert space has dimension $2\sum_{\alpha\in\mathcal B}d_\alpha= 2(2+1+2+1+2+1)=18$.  We shall refer to the resulting $18\times18$ Hamiltonian as the reference or parent  multiband (six-multiplet) Hamiltonian.

\begin{widetext}

In the ordering of Eq.~\eqref{ordered_base}, the Hamiltonian matrix 
in Eq.~\eqref{EQ:Schr_Like_b_REDUCED} adopts the block structure
\begin{equation}
\label{eq:H5_block_MAIN_TEXT}
H=
\begin{pmatrix}
H^{(E)}_{c_1} & H^{(EA_1)}_{c_1 c} & H^{(EE)}_{c_1 v} & H^{(EA_1)}_{c_1 v_1} & H^{(EE)}_{c_1 v_2} & H^{(EA_1)}_{c_1 v_3}\\
- & H^{(A_1)}_{c} & H^{(A_1E)}_{c v} & H^{(A_1A_1)}_{c v_1} & H^{(A_1E)}_{c v_2} & H^{(A_1A_1)}_{c v_3}\\
- & - & H^{(E)}_{v} & H^{(EA_1)}_{v v_1} & H^{(EE)}_{v v_2} & H^{(EA_1)}_{v v_3}\\
- & - & - & H^{(A_1)}_{v_1} & H^{(A_1E)}_{v_1 v_2} & H^{(A_1A_1)}_{v_1 v_3}\\
- & - & - & - & H^{(E)}_{v_2} & H^{(EA_1)}_{v_2 v_3}\\
- & - & - & - & - & H^{(A_1)}_{v_3}
\end{pmatrix} \: .
\end{equation}
Here we have slightly adapted the notation $H^{\left(\alpha\beta\right)}$ of Sec.~\ref{sec:inv} to the labels of the basis \eqref{ordered_base}. The blocks in the lower triangular part of the Hamiltonian matrix in Eq.~\eqref{eq:H5_block_MAIN_TEXT} are determined by Hermiticity.
\end{widetext}

The explicit forms of the various Hamiltonian matrix blocks are obtained by using the Method of Invariants described in Sec.~\ref{sec:inv}. The adopted invariant expansion includes all $k^0$ and $k$-linear invariants and the spin-independent $k^2$ invariants of the diagonal blocks,  whose expressions are collected in the Supplemental Material~\cite{SM}\nocite{Lowdin1950,Mathematica}. Thus, the resulting Hamiltonian should be regarded as a restricted phenomenological multiband expansion rather than a complete second-order effective Hamiltonian obtained by an explicit Löwdin transformation. The selected truncation contains 96 independent real coefficients, of which 30 are momentum independent and 66 multiply momentum-dependent invariants. The 30 momentum-independent coefficients are determined from the SOC DFT  $\Gamma$ eigenvalues and the complex overlaps of the corresponding spinor eigenstates with the selected spin-factorized no-SOC basis. The procedure and the resulting coefficients are given in the Supplemental Material. The remaining momentum-dependent coefficients are not determined in the present work. Their extraction would require a substantially more extensive analysis of the multiband dispersions.

Accordingly, the 18-band Hamiltonian is not used here as a quantitative model of the full electronic spectrum at finite momentum. Instead, it serves as a symmetry-consistent reference framework for organizing the selected orbital multiplets and identifying the states relevant to the reduced descriptions of the bands near $\Gamma$ that we undertake in the following section.

\section{Reduced Conduction and Valence Band Hamiltonians}
\label{sec:reduced}

\begin{figure*}[t]
    \centering
    \includegraphics[width=\textwidth]{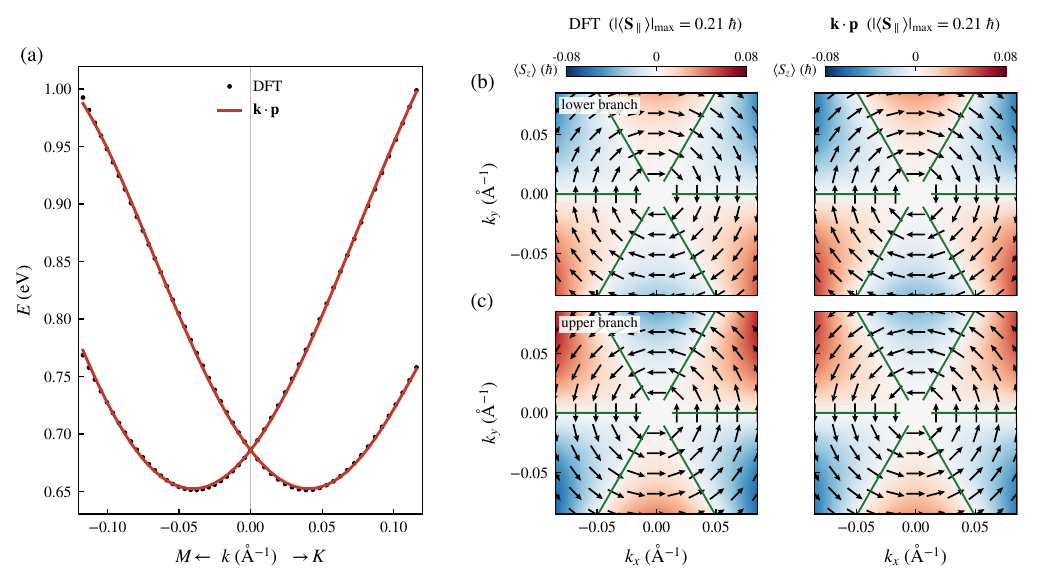}
    \caption{Two-band conduction model at order $k^4$. (a) DFT (dots) and $\kp$ (lines) bands along $M$--$\Gamma$--$K$, over the fitting window $|\bm k|\le0.12$~\AA$^{-1}$. (b), (c) Spin textures of the lower and upper Rashba branches, DFT (left) and model with the renormalized spin operator $\tilde{\mathbf S}$ (right): color map of $\langle S_z\rangle$ with black arrows showing the in-plane spin, with length proportional to $|\langle\mathbf S_\parallel\rangle|$. Both columns share the color and arrow scale; the largest in-plane spin of each column is given above it. DFT textures are interpolated from a dense $\bm k$ grid (spacing $0.006$~\AA$^{-1}$), and the model is evaluated at the same points. Texture panels cover $|k_x|,|k_y|\le0.085$~\AA$^{-1}$, inside the fitting window. The green line marks $\langle S_z\rangle = 0$, on the $\Gamma$--$M$ mirror lines; it is not drawn for $|\bm k|<0.012$~\AA$^{-1}$, close to the degeneracy at $\Gamma$.}
    \label{fig:3}
\end{figure*}

\subsection{Selection of reduced effective spaces}

The lowest conduction and highest valence bands near $\Gamma$ can be described within substantially smaller spaces than the full 18-dimensional reference manifold. The choice of such spaces is guided by the double-group representations of the relevant Kramers pairs, their orbital composition, and the number of independent parameters required for a quantitative description.

The lowest conduction Kramers pair transforms as $\Gamma_4$. 
The product of the orbital representation $A_1$ with spin $1/2$ (which transforms as $\Gamma_4$ in the double group) is $A_1\otimes \Gamma_4=\Gamma_4$. 
Therefore, a two-dimensional effective Hamiltonian based on $c(A_1)$, which transforms like $z$ ($p_z$-like), is sufficient to describe the symmetry-allowed splitting and dispersion of this pair. This is the minimal choice in terms of the number of retained states.
The substantial $c_1 (E)$ contribution to the DFT conduction spinors suggests a more explicit alternative: a six-dimensional model retaining both $c_1 (E)$ and $c(A_1)$, which would represent their SOC-induced hybridization directly. However, it would also introduce additional conduction states and increase the number of independent invariants up to fourth order from 6 to 48. Since our objective is restricted to the lowest conduction pair, we adopt the two-dimensional description and incorporate the effects of the excluded states phenomenologically through its effective Hamiltonian parameters.

For the valence bands, the two highest Kramers pairs transform as $\Gamma_5+\Gamma_6$ and $\Gamma_4$. Both representations are contained in the product of a single $E$ orbital doublet with spin $1/2$,
\begin{equation*}
E\otimes\Gamma_4=\Gamma_4\oplus\Gamma_5\oplus\Gamma_6.
\end{equation*}
Consequently, a four-dimensional model based on $v(E)$ provides the smallest spin-factorized space containing both pairs. An alternative six-dimensional model retaining $v(E)$ and $v_1(A_1)$ would explicitly incorporate the substantial SOC mixing observed for the $\Gamma_4$ pair, but would also include an additional, deeper valence pair and again increase the number of independent invariants up to fourth order from 22 to 48.
We therefore adopt the four-dimensional $v(E)$ model as the minimal description of the two highest valence pairs.

The excluded multiplets are not neglected entirely. An explicit L\"owdin downfolding would express their influence on the retained states as renormalized coefficients and additional higher-order terms (Sec.~\ref{sec:inv}). Instead of downfolding the reference Hamiltonian, we include this influence phenomenologically: each reduced model retains all symmetry-allowed invariants up to fourth order in $\bm k$, with fitted coefficients, and its spin is computed with the renormalized operator of Sec.~\ref{sec:spin}, which accounts for the spin carried by the excluded states. Up to second order in $\bm k$, the reduced Hamiltonians have the form of the $c(A_1)$ and $v(E)$ diagonal blocks of the reference Hamiltonian, but their coefficients are not those of the blocks, since they include the couplings to the excluded multiplets. The spin--orbit splitting of $v(E)$ illustrates this: its diagonal SOC coefficient in the reference Hamiltonian, 0.367~eV, would alone separate the $\Gamma_5+\Gamma_6$ and $\Gamma_4$ pairs by 0.73~eV, but the SOC coupling to $v_1(A_1)$ pushes the $\Gamma_4$ pair up by 0.51~eV, and the four-band model has $\Delta=0.107$~eV (Appendix~\ref{app:C}).

The coefficients are fitted to the DFT energies along $M$--$\Gamma$--$K$ and to the DFT spin texture on a two-dimensional grid, both with $|\bm k|\le0.12$~\AA$^{-1}$, with the $k^0$ terms fixed by the DFT levels at $\Gamma$ (Appendix~\ref{app:F}). The resulting Hamiltonians are given in Appendices~\ref{app:B} and \ref{app:C} and compared with DFT in Secs.~\ref{sec:cond} and \ref{sec:val}. The coupling to an external homogeneous electric field is introduced by means of the Method of Invariants within the same framework in Sec.~\ref{sec:fields}.

\subsection{Conduction band: two-band Rashba model}
\label{sec:cond}

To describe the lowest conduction band, we use a two-band model with terms up to fourth order in $\bm{k}$. The lowest conduction pair, a $\Gamma_4$ pair, is described by six invariants, given in Appendix~\ref{app:B}; the leading ones are the linear Rashba term $\alpha_R(k_x\sigma_y-k_y\sigma_x)$ and the isotropic term $\hbar^2k^2/2m^*$. The cubic trigonal-warping term $\beta_3\,k_y(3k_x^2-k_y^2)\,\sigma_z$ tilts the spin out of the plane with a threefold pattern. This term, together with the $k^2$ correction of the spin operator (Appendix~\ref{app:B}), is essential to reproduce the details of the spin texture of these bands; it represents, at third order, the coupling to other bands, which generates the characteristic threefold warping~\cite{Fu2009,Vajna2012,samokhin2022effective,Chen2023}. Out-of-plane spin components have been observed directly in bulk BiTeI by spin-resolved angle-resolved photoemission spectroscopy (ARPES)~\cite{Liang2026}.

The model describes the conduction band accurately [Fig.~\ref{fig:3}(a)]: the fit reproduces the DFT bands with an RMS deviation of 1.4~meV, with $\alpha_R=1.61$~eV\,\AA{} and $C_2=\hbar^2/2m^*=17.8$~eV\,\AA$^2$ ($m^*\simeq0.21\,m_0$). In DFT the minimum of the lower branch lies at a momentum offset $k_0\approx0.038$~\AA$^{-1}$, with a Rashba energy $E_R\approx35$~meV below the crossing at $\Gamma$; with the valence-band maximum along $\Gamma$--$K$, the PBE+SOC gap is indirect, 0.65~eV. Previous PBE+SOC calculations, at relaxed lattice parameters 1--2\% larger than the experimental one used here, give slightly larger values, $E_R=38$--40~meV and $k_0\approx0.042$~\AA$^{-1}$, with the same ratio $2E_R/k_0=1.82$--1.86~eV\,\AA~\cite{Ma2014,Zhang2019,Xiao_2020}. Table~\ref{tab:rashba_cond} compares the Rashba parameters of the model with those extracted from the DFT bands along $\Gamma$--$M$ and $\Gamma$--$K$. The model reproduces their isotropy, and their values to within 4\% for the slope at $k\to0$ and within about 9\% for $2E_R/k_0$. The ratio $2E_R/k_0$ equals $\alpha_R$ only for a purely linear Rashba splitting of a parabolic band; the higher-order terms make it an effective value, which is why it exceeds the slope at $k\to0$ in both DFT and the model. 

The spin requires the renormalized operator of Sec.~\ref{sec:spin}, which we write in units of $\hbar$ as $\tilde{\mathbf S}\equiv\bm{s}^{\mathrm{eff}}_A/\hbar$; in these units the bare operator $\bm{s}_A$, Eq.~\eqref{eq:spin_direct_sum_A}, is $\boldsymbol\sigma/2$. We denote by $\langle\mathbf S\rangle$ the spin expectation value, obtained from Eq.~\eqref{eq:spin_expectation_effective} in the models and from $\hbar\boldsymbol\sigma/2$ in the DFT spinors. The bare operator gives the spin of pure $p_z\otimes$spin states, whereas the DFT conduction states contain other orbitals mixed in by SOC: at $\Gamma$ the largest spin a state of the pair can carry is $0.21\,\hbar$ in plane and $0.09\,\hbar$ along $z$, against $0.5\,\hbar$ for $\boldsymbol\sigma/2$. These values follow from the orbital content of the pair (Table~\ref{tab:gamma_overlaps}): only its $A_1$ part (41\%) carries in-plane spin, and its $E$ part (58\%), with spin opposite to its orbital moment, reduces $\langle S_z\rangle$ to $\tfrac12(0.41-0.58)\approx-0.09\,\hbar$. For a single $\Gamma_4$ pair the $k^0$ part of $\tilde{\mathbf S}$ only rescales the in-plane and out-of-plane components (Appendix~\ref{app:B}); its first $k$-dependent correction to $\tilde S_z$, of order $k^2$, is needed for the magnitude of $\langle S_z\rangle$, which in DFT grows beyond the $k^0$ bound $|g_z|/2$. With $\tilde{\mathbf S}$ the model reproduces the winding of the DFT texture, its threefold $\langle S_z\rangle$ pattern, and its magnitude [Fig.~\ref{fig:3}(b,c)]: the in-plane spin reaches $0.21\,\hbar$ in both, and the RMS spin deviation is $0.012\,\hbar$. A similar in-plane reduction is found in the seventh-order \ai $\kp$ model of the same pair~\cite{nechaev2026}, whose spin factors are $0.47$ in plane and $0.06$ out of plane (ours: $g_\parallel=0.41$, $|g_z|=0.18$, Appendix~\ref{app:B}), and whose linear coupling, 1.71~eV\,\AA, agrees to within about 3\% with the slope of our DFT splitting at $k\to0$ (1.66~eV\,\AA).

\begin{table}[h]
\caption{Rashba parameters of the lowest conduction pair along $\Gamma$--$M$ and $\Gamma$--$K$. The linear splitting $\Delta E/2k$ for $k\to0$ is fitted for $|\bm k|\le0.02$~\AA$^{-1}$. The $\kp$ values are those of the two-band model at order $k^4$.}
\label{tab:rashba_cond}
\begin{ruledtabular}
\begin{tabular}{lcccc}
 & \multicolumn{2}{c}{DFT} & \multicolumn{2}{c}{$\kp$} \\
 & $\Gamma$--$M$ & $\Gamma$--$K$ & $\Gamma$--$M$ & $\Gamma$--$K$ \\
\hline
$\frac{2E_R}{k_0}$ \!(eV\,\AA)             & 1.83  & 1.79  & 1.66  & 1.66  \\
$\frac{\Delta E}{2k}$, $k\to0$ \!(eV\,\AA)          & 1.66  & 1.65  & 1.60  & 1.60  \\
\end{tabular}
\end{ruledtabular}
\end{table}

The zero line of $\langle S_z\rangle$, drawn in Figs.~\ref{fig:3} and \ref{fig:4}, is fixed by symmetry. A vertical mirror maps every $\bm k$ on its line onto itself and reverses $S_z$, an axial component lying in the mirror plane, so $\langle S_z\rangle$ vanishes along the three $\Gamma$--$M$ directions and changes sign between neighboring sectors. This gives six lobes with extrema along $\Gamma$--$K$, as in the $\beta_3$ term. In DFT and in the model these are the only zero lines inside the window; along them the spin lies in the plane.

\subsection{Valence band: four-band model}
\label{sec:val}

\begin{figure*}[t]
    \centering
    \includegraphics[width=\textwidth]{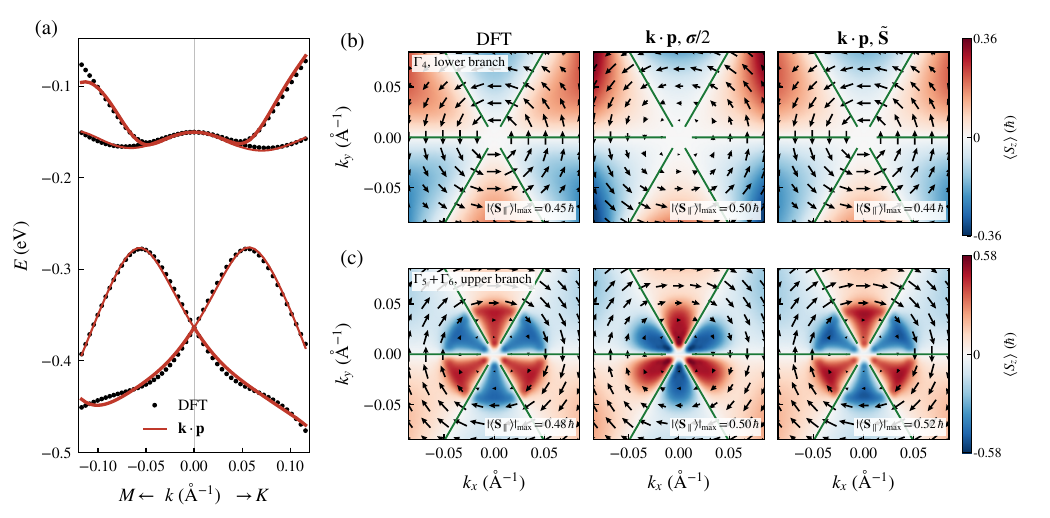}
    \caption{Four-band valence model at order $k^4$. (a) DFT (dots) and $\kp$ (lines) bands along $M$--$\Gamma$--$K$, over the fitting window $|\bm k|\le0.12$~\AA$^{-1}$. (b), (c) Spin textures of the lowest and highest valence bands: DFT (left), model refitted with the bare spin operator $\boldsymbol\sigma/2$ (center) and with the renormalized operator $\tilde{\mathbf S}$ (right). Color map of $\langle S_z\rangle$ with black arrows showing the in-plane spin, with length proportional to $|\langle\mathbf S_\parallel\rangle|$, on one scale per row; the largest in-plane spin is given at the bottom of each panel. DFT textures are interpolated from a dense $\bm k$ grid (spacing $0.006$~\AA$^{-1}$), and the model is evaluated at the same points. Texture panels cover $|k_x|,|k_y|\le0.085$~\AA$^{-1}$, inside the fitting window. The green line marks $\langle S_z\rangle = 0$, on the $\Gamma$--$M$ mirror lines; it is not drawn for $|\bm k|<0.012$~\AA$^{-1}$, close to the degeneracy at $\Gamma$.}    
    \label{fig:4}
\end{figure*}

The four-band valence model (Sec.~\ref{sec:reduced}) is written in the basis $(X,Y)\otimes(\uparrow,\downarrow)$, where $|X\rangle$ and $|Y\rangle$ are the two partner functions of the $E$ doublet, transforming as $x$ and $y$. We write its operators as $\tau_i\otimes\sigma_j$, with $\tau_i$ Pauli matrices on $\{|X\rangle,|Y\rangle\}$ and $\sigma_j$ on spin; within the doublet $L_z=\tau_y$, and $|L_z{=}\pm1\rangle=\mp(|X\rangle\pm i|Y\rangle)/\sqrt2$. The model has 22 invariants up to fourth order in $\bm{k}$ (Appendix~\ref{app:C}). In DFT the highest band has a Mexican-hat dispersion: it rises from $\Gamma$ to maxima at $|\bm k|\approx0.2$~\AA$^{-1}$, the absolute valence-band maximum lying along $\Gamma$--$K$, 0.15~eV above its value at $\Gamma$ [Fig.~\ref{fig:1}(c)]. Inside this depression it has a small local maximum at $\Gamma$, surrounded by a shallow minimum at $|\bm k|\approx0.05$~\AA$^{-1}$, and its two branches are quasi-degenerate near $\Gamma$. The fit reproduces this central region and follows the rise toward the maxima up to the edge of the fitting window, together with the Rashba-split $\Gamma_4$ pair below it [Fig.~\ref{fig:4}(a)]; the maxima themselves lie outside the window. Fitting the same model up to the end of the computed path, $|\bm k|\approx0.19$~\AA$^{-1}$, close to the maxima, gives an RMS deviation of 7.9~meV (up to 11~meV for the lowest band), but at the cost of accuracy near $\Gamma$: within $|\bm k|\le0.12$~\AA$^{-1}$ the RMS deviations double, to 7.0~meV and $0.062\,\hbar$, and the linear splitting of the $\Gamma_4$ pair at $k\to0$ drops to 1.34~eV\,\AA{} (DFT: 1.87~eV\,\AA; 1.64~eV\,\AA{} for the fit within the window). This trade-off is why we restrict the fit to $|\bm k|\le0.12$~\AA$^{-1}$; the wide-window parameters are given in the Supplemental Material for applications that need the bands over a wider range of $\bm k$. The $\Gamma_4$ pair splits linearly in $k$, whereas the $\Gamma_5+\Gamma_6$ pair splits only as $k^3$, which gives the top band its six-lobe $\langle S_z\rangle$ pattern near $\Gamma$ [Fig.~\ref{fig:4}(c)]. The third-order terms are essential for this spin structure, and the fourth-order terms for its finer details; the lines where $\langle S_z\rangle$ changes sign are fixed by symmetry to the $\Gamma$--$M$ mirror lines, as in the conduction band.

Unlike in the conduction band, the bare spin operator fails qualitatively here. In this basis the $\Gamma_4$ pair is made of $|L_z{=}{+}1,\downarrow\rangle$ and $|L_z{=}{-}1,\uparrow\rangle$, between which every in-plane matrix element of $\boldsymbol\sigma$ vanishes: with $\boldsymbol\sigma/2$ the pair has no in-plane spin at $\Gamma$, whatever $H$ is, and near $\Gamma$ its texture has almost no in-plane component [Fig.~\ref{fig:4}(b), center]. In DFT, by contrast, the pair has a full Rashba texture. Its states are about 68\% $A_1$ and 32\% $E$ (Table~\ref{tab:gamma_overlaps}), which gives an in-plane spin of $\tfrac12\cdot0.68=0.34\,\hbar$ and $\langle S_z\rangle=\tfrac12(0.68-0.32)=0.18\,\hbar$ at $\Gamma$, in agreement with the DFT spinors ($b_4=0.341$ and $s_4=0.183$, Table~\ref{tab:spin_coef}). The $A_1$ component is folded out of the basis: its effect on the energies survives in $H$, but its contribution to the spin is lost. This is the reduced-model counterpart of the spin--orbital entanglement that reduces the spin polarization in topological insulators~\cite{ZhangLiuZhang2013} and of the orbital-dependent spin polarization observed in bulk BiTeI~\cite{Bawden2015,Maass2016}.

We therefore compute the spin with the renormalized operator $\tilde{\mathbf S}$ of Sec.~\ref{sec:spin}, in the most general form allowed by $C_{3v}$ and time reversal, Eq.~\eqref{eq:spin_invariant_expansion}, up to first order in $\bm k$ (Appendix~\ref{app:C}). At order $k^0$ it contains six terms; the four gauge-invariant ones (the spin within each pair and the in-plane coupling between them) are taken from the DFT spinors at $\Gamma$. Of the two remaining phases, $\varphi$ is fitted, and $\theta$ can be changed by a phase transformation that leaves every energy and spin unchanged (Appendix~\ref{app:C}). The six symmetry-allowed $k$-linear corrections of $\tilde{\mathbf S}$, which describe the change of the $A_1$ ($p_z$-like) admixture with $\bm{k}$, are fitted together with $H$ (see Appendix~\ref{app:C}). They are needed: with the $k^0$ part alone and $H$ refitted, the RMS spin deviation rises from $0.029$ to $0.057\,\hbar$, with an RMS energy deviation of 4.4~meV; this is still well below the $0.13\,\hbar$ of $\boldsymbol\sigma/2$, so the $k^0$ part fixed by the DFT spinors already accounts for most of the improvement. Near the edge of the fitting window these corrections are comparable to the $k^0$ part, so $\tilde{\mathbf S}$, like the higher-order coefficients of $H$, is an effective description within this window. Because it is truncated at first order in $\bm k$, $\tilde{\mathbf S}$ does not preserve the bound $|\langle\mathbf S\rangle|\le\hbar/2$ of the exact projected operator, Eq.~\eqref{eq:spin_lowdin}; near the edge of the texture panels the model spin of the top band reaches $0.52\,\hbar$ (DFT: $0.49\,\hbar$). Imposing the bound in the fit changes the RMS deviations only to 3.3~meV and $0.033\,\hbar$. 

With $\tilde{\mathbf S}$, the in-plane spin of the lower branch reaches $0.44\,\hbar$ (DFT: $0.45\,\hbar$) and its threefold $\langle S_z\rangle$ pattern is recovered with the right signs [Fig.~\ref{fig:4}(b), right]. The RMS spin deviation over the four bands drops from $0.13\,\hbar$ to $0.03\,\hbar$, and the bands are reproduced with an RMS deviation of 3.5~meV (8.7~meV for the fit with $\boldsymbol\sigma/2$). The energies are fitted only along $M$--$\Gamma$--$K$; on the dense two-dimensional grid used for the spin, the same model reproduces the DFT energies with an RMS deviation of 3.7~meV. The fit to bands and spin textures leaves some of the couplings between the two pairs weakly determined, since they shift the energies only at second order; quantities that depend on the phases of the states, such as the Berry curvature, are therefore not constrained by the present fit and including them in the fit would determine these couplings.

Table~\ref{tab:rashba_val} compares the main band parameters of the model with those extracted from the DFT bands along $\Gamma$--$M$ and $\Gamma$--$K$. The central region of the highest band is well reproduced: the minimum around $\Gamma$ lies at the right momentum and is about 2.5~meV deeper than in DFT, and the separation of the two pairs at $\Gamma$ is fixed by the DFT levels. The Rashba splitting of the $\Gamma_4$ pair is underestimated by about 12\%, independently of the weight of the spin in the fit (1.68~eV\,\AA{} for a fit to the energies alone, 1.64--1.65~eV\,\AA{} for spin weights $0.03\le w_S\le0.3$ in Eq.~\eqref{eq:chi2}, and 1.63~eV\,\AA{} in a six-band model that includes $v_1(A_1)$ explicitly), and the cubic splitting of the $\Gamma_5+\Gamma_6$ pair, which is only a few meV in the range $|\bm k|\le0.03$~\AA$^{-1}$ where it is extracted, by 4\% along $\Gamma$--$M$ and 20\% along $\Gamma$--$K$.

\begin{table}
\caption{Band parameters of the four-band valence model along
$\Gamma$--$M$ and $\Gamma$--$K$: separation $2\Delta$ of the $\Gamma_4$ and
$\Gamma_5+\Gamma_6$ pairs at $\Gamma$; for the $\Gamma_4$ pair, the linear
splitting $\Delta E/2k$ for $k\to0$ (fitted for $|\bm{k}|\le0.02$~\AA$^{-1}$); for the $\Gamma_5+\Gamma_6$ pair, the cubic splitting
$\Delta E/k^3$ (fitted for $|\bm{k}|\le0.03$~\AA$^{-1}$); for the highest band, the depth $E(\Gamma)-E_{\min}$ and position of the minimum around $\Gamma$.}
\label{tab:rashba_val}
\begin{ruledtabular}
\begin{tabular}{lcccc}
 & \multicolumn{2}{c}{DFT} & \multicolumn{2}{c}{$\kp$} \\
 & $\Gamma$--$M$ & $\Gamma$--$K$ & $\Gamma$--$M$ & $\Gamma$--$K$ \\
\hline
$2\Delta$ (meV, fixed)                                  & 214   & 214   & 214   & 214   \\
$\Gamma_4$:\! $\frac{\Delta E}{2k}$, $k\to0$ \!(eV\,\AA)             & 1.87  & 1.85  & 1.64  & 1.64  \\
$\Gamma_5+\Gamma_6$:\! $\frac{\Delta E}{k^3}$\! (eV\,\AA$^3$)        & 47    & 54    & 45    & 43    \\ Top band: $E(\Gamma)-E_{\min}$ (meV)                    & 11.4  & 10.2  & 13.9  & 12.6  \\ \quad $|\bm k|$ of the minimum (\AA$^{-1}$)         & 0.050 & 0.048 & 0.050 & 0.048       
\end{tabular}
\end{ruledtabular}
\end{table}

\subsection{Response to a uniform electric field}
\label{sec:fields}

One of the advantages of the $\kp$ approach is that external fields enter naturally, whereas some of them, such as a uniform in-plane field, are difficult to include in \ai calculations (see below). The uniform electric field enters the effective Hamiltonians through the same invariant construction. The out-of-plane component $E_z$ transforms as $A_1$, so it preserves the $C_{3v}$ symmetry and multiplies invariants of the same form as those of the zero-field Hamiltonian. The in-plane components $(E_x,E_y)$ transform as $E$ and break the threefold rotation, lowering the symmetry to $C_s$ for a field along a mirror plane ($E_x$) and to $C_1$ otherwise. In both cases the field is even under time reversal, which forbids a direct coupling $\mathbf E\cdot\boldsymbol\sigma$: the field couples to the spin only through $\bm k$ or through the orbital degree of freedom. The field terms of each model are given in Appendix~\ref{app:fields}.

The coefficients of the $E_z$ terms, kept up to second order in $\bm k$, depend on the field as $c_n=c_n'+c_n''E_z$ and are fitted to the change of the DFT bands computed with a sawtooth potential and a dipole correction~\cite{Bengtsson1999,Neugebauer1992}, for $E_z$ between 0.26 and 1.03~V/\AA, mostly larger than those reached in devices (see below), so that the field dependence is resolved well above the numerical accuracy. The zero-field reference, computed without a dipole correction, contains a small artificial field, which is taken into account in the fit (see details and coefficients in Appendix~\ref{app:fields}). A positive $E_z$ points along $+z$, from the I toward the Te layer, and shifts the electronic charge toward the I layer. $E_z$ is the external field acting on the neutral layer; in a gated device it corresponds to the displacement field, $E_z=D/\varepsilon_0$, at fixed carrier density. A uniform in-plane field cannot be described with a sawtooth potential, and Berry-phase finite-field methods~\cite{Souza2002,Umari2002} are restricted by the onset of Zener tunneling to fields far below those considered here, so the in-plane couplings are given illustrative values, chosen to make the symmetry lowering visible (Appendix~\ref{app:fields}). The in-plane results are therefore a symmetry analysis: which bands and spin components respond, and with which angular pattern, is fixed by $C_{3v}$ and time reversal, whereas the magnitude of the response scales with the unknown couplings; for the valence bands its detailed form also depends on the couplings between the two pairs, which the zero-field data determine only weakly (Sec.~\ref{sec:val}), and is therefore qualitative. Moreover, $|\mathbf E|=0.51$~V/\AA{} lies far above the in-plane field a semiconducting layer can sustain. The models also contain only the field-induced terms of the Hamiltonian at each $\bm k$. The potential $-e\mathbf E\cdot\mathbf r$ of an in-plane field, which accelerates the carriers, and the current-induced spin polarization it produces in a doped layer (Edelstein effect)~\cite{Edelstein1990}, expected to dominate the spin response in that case, are not included. For $E_z$ this potential is bounded by the thickness of the layer and is part of the DFT calculations.

\begin{figure*}[t]
    \centering
    \includegraphics[width=0.95\linewidth]{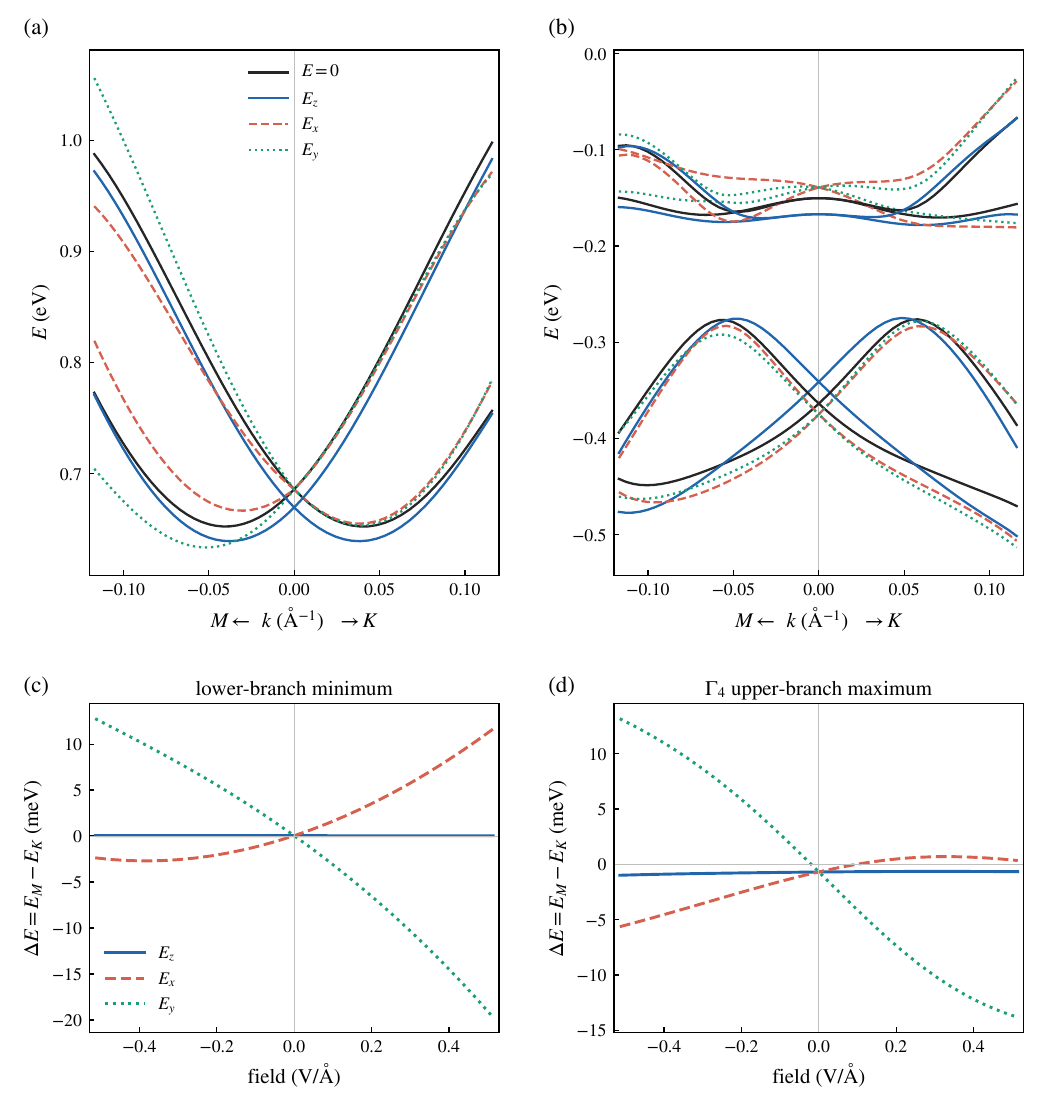}
    \caption{(a), (b) Bands of the conduction and valence models at $|\mathbf E|=0.51$~V/\AA{} along $z$, $x$, and $y$, compared with $\mathbf E=0$. (c), (d) Energy difference $\Delta E=E_M-E_K$ between the extrema toward $M$ and toward $K$ (minimum of the lower conduction branch, maximum of the upper branch of the $\Gamma_4$ valence pair) as a function of the field. $E_z$ couplings fitted to DFT. In-plane couplings illustrative and magnified for visibility: for $E_x$ and $E_y$ only the symmetry of the deformation is meaningful, not its size, and for the valence bands not its detailed form (see text). $K$ is the point of the band path, at $-30^\circ$ from $k_x$.}
    \label{fig:fields_bands}
\end{figure*}

Figure~\ref{fig:fields_bands}(a,b) compares the bands at $|\mathbf E|=0.51$~V/\AA{} for the three field directions. The out-of-plane field shifts the levels at $\Gamma$ by $-17$~meV in the conduction band, by $+25$~meV for the $\Gamma_4$ pair, and by about $-17$~meV for the $\Gamma_5+\Gamma_6$ pair, so that their separation, $2\Delta=214$~meV at zero field, decreases by 42~meV. It also modifies the curvature, while preserving the $C_{3v}$ symmetry of the bands. The in-plane fields break this symmetry and deform the bands differently along $\Gamma$--$M$ and $\Gamma$--$K$. Since an electric field preserves time-reversal symmetry, $E_n(\bm k)=E_n(-\bm k)$ for any field direction, so this anisotropy shows up as a difference between the band extrema along $\Gamma$--$M$ and $\Gamma$--$K$, which we quantify by $\Delta E=E_M-E_K$ [Fig.~\ref{fig:fields_bands}(c,d)]. Since $E_z$ preserves $C_{3v}$, it leaves $\Delta E$ at its zero-field value, which symmetry does not fix to zero, because $\Gamma$--$M$ and $\Gamma$--$K$ are inequivalent directions; it is negligible in the conduction band and $-0.7$~meV in the valence band ($-0.1$~meV in DFT). The in-plane fields make it nonzero. For the conduction band, the two in-plane couplings of Appendix~\ref{app:fields} act separately at linear order in the field. The coupling $\lambda_1$ makes the Rashba coupling anisotropic and sets the band anisotropy, $\Delta E\simeq-\alpha_R\lambda_1(E_x-\sqrt3E_y)/(4C_2)$, so that fields of equal magnitude along $y$ and $x$ give anisotropies in the ratio $-\sqrt3$, whatever the value of $\lambda_1$. This ratio holds at linear order in the field; at the illustrative field strengths of Fig.~\ref{fig:fields_bands}, terms of second order in the field make $\Delta E$ under $E_x$ visibly nonlinear. The coupling $\lambda_2$, which multiplies $(\mathbf E\times\bm k)_z\,\sigma_z$, does not contribute to $\Delta E$ at linear order; instead, it tilts the spin out of the plane, $\langle\sigma_z\rangle\simeq\mp\lambda_2(\mathbf E\times\hat{\bm k})_z/\alpha_R$ on the lower and upper branches, independently of $|\bm k|$ to leading order. A computed or measured band anisotropy would therefore fix $\lambda_1$, and the out-of-plane spin tilt $\lambda_2$. In the valence band, with nine in-plane couplings, no such separation holds. Since $E_y$ breaks the mirror plane, $\Delta E$ under $E_y$ refers to the $K$ point of the path; at the mirror-image point, at $+30^\circ$ from $k_x$, the same field gives the value obtained here for $-E_y$.

\begin{figure*}[t]
    \centering
    \includegraphics[width=0.95\linewidth]{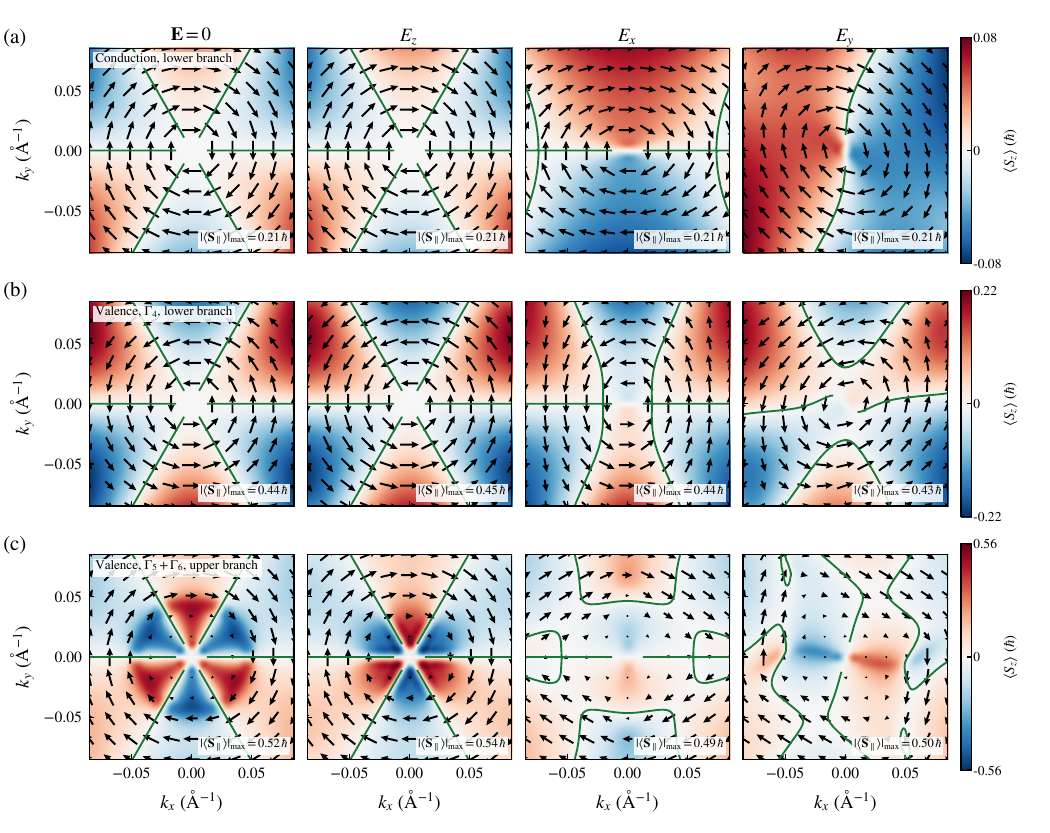}
    \caption{Spin textures under a uniform electric field $|\mathbf E|=0.51$~V/\AA{} along $z$, $x$, and $y$, compared with $\mathbf E=0$: (a) lower branch of the conduction band, (b) lower branch of the $\Gamma_4$ valence pair, (c) highest valence band ($\Gamma_5+\Gamma_6$ pair). Color map of $\langle S_z\rangle$ with black arrows showing the in-plane spin, with length proportional to $|\langle\mathbf S_\parallel\rangle|$, on one scale per row; the largest in-plane spin is given at the bottom of each panel. Field couplings as in Fig.~\ref{fig:fields_bands}: for $E_x$ and $E_y$ the symmetry of the patterns is fixed by $C_{3v}$ and time reversal, their amplitude is not. All textures use the renormalized operator $\tilde{\mathbf S}$ at its zero-field form. For the valence bands, the in-plane-field textures are qualitative (see text). The green line marks $\langle S_z\rangle = 0$ (see text); it is not drawn for $|\bm k|<0.012$~\AA$^{-1}$, close to the degeneracy at $\Gamma$.}
    \label{fig:fields_textures}
\end{figure*}

The symmetry lowering is also reflected in the spin textures shown in Fig.~\ref{fig:fields_textures}. Under $E_z$, which keeps the $C_{3v}$ symmetry, the textures keep their threefold pattern and change only in magnitude. An in-plane field adds a dipolar component to $\langle S_z\rangle$, with its two lobes on the axis perpendicular to the field, whose weight relative to the threefold warping depends on the unknown coupling $\lambda_2$. In the case of $E_x$, which lies in a mirror plane, the texture still satisfies $\langle S_z\rangle(k_x,-k_y)=-\langle S_z\rangle(k_x,k_y)$, while for $E_y$ only the time-reversal relation $\langle\mathbf S(-\bm k)\rangle=-\langle\mathbf S(\bm k)\rangle$ remains. In the valence bands, with the illustrative couplings, the field-induced terms change the textures strongly [Fig.~\ref{fig:fields_textures}(b,c)]; in the highest band, the six-lobe pattern, which comes from the small cubic splitting of the $\Gamma_5+\Gamma_6$ pair, is largely suppressed. As noted above, their detailed form is only qualitative, whereas the symmetry relations do not depend on the couplings.

The line $\langle S_z\rangle=0$ makes this symmetry lowering visible. Under $E_z$ it stays on the three $\Gamma$--$M$ mirror lines. Under $E_x$ the surviving mirror keeps $k_y=0$ as a zero line, while the other two are deformed or leave the window; under $E_y$ no zero line is fixed by symmetry. If the dipolar component dominates, as for the illustrative couplings of the conduction band, the zero line runs along the field. Time reversal only requires the set of zero lines to be symmetric under $\bm k\to-\bm k$, with at least one of them passing through $\Gamma$.

These predictions can be tested in gated devices. Dual-gated two-dimensional devices reach displacement fields $D/\varepsilon_0$ of up to about 3~V/nm~\cite{Zhang2009}, i.e., $E_z\approx0.1$--$0.3$~V/\AA, the lower end of the range studied here, where the separation of the valence pairs and the Rashba couplings are set by the linear coefficients $p'$ of the field-induced shifts $\delta p=p'E_z+p''E_z^2$ of the model parameters (Table~\ref{tab:Ez_coef}). In this range the largest effect is the reduction of the separation between the $\Gamma_4$ and $\Gamma_5+\Gamma_6$ valence pairs at $\Gamma$, by 8 and 24~meV at 0.1 and 0.3~V/\AA, which could be resolved by ARPES on gated devices~\cite{Nguyen2019}. The change of the conduction-band Rashba coupling is smaller, $-0.8$ and $-2.3\%$ of $\alpha_R$; together with the increase of $C_2$, it reduces the momentum offset $k_0$ of the band minimum by about 1.5 and 4\% and the Rashba energy by about 0.8 and 2.3~meV. It could be detected as a gate-dependent beating of Shubnikov--de~Haas oscillations, as in semiconductor heterostructures~\cite{Nitta1997} (in bulk BiTeI, these oscillations already resolve both Rashba branches~\cite{Murakawa2013}), provided the carrier density is kept fixed with two gates: a single gate also dopes the layer, by $n=\varepsilon_0E/e\approx5.5\times10^{12}$~cm$^{-2}$ per V/nm. In all cases the orientation of the layer matters: to leading order the changes are linear in $E_z$ and reverse their sign when the field is reversed with respect to the I--Te axis. For an in-plane field, which drives a current in a doped layer (see above), the anisotropic distortion of the bands and textures is more directly accessible through uniaxial strain: the $E$ components of the strain, $(\varepsilon_{xx}-\varepsilon_{yy},-2\varepsilon_{xy})$, transform like $(E_x,E_y)$ and couple through the same invariants (Appendix~\ref{app:fields}).

\section{Conclusions}
\label{sec:conclusions}
We have constructed $\kp$ Hamiltonians for monolayer BiTeI using the Method of Invariants, with every term allowed by $C_{3v}$ and time reversal generated systematically and all parameters fitted to \ai band structures and spin textures. The conduction band is described by a two-band model built on the lowest $\Gamma_4$ Kramers pair, which transforms as an $A_1$ orbital with spin, and the valence band by a four-band model built on the $E$ doublet with spin, which contains both the $\Gamma_4$ and the $\Gamma_5+\Gamma_6$ pairs. Up to fourth order in $\bm k$, both models reproduce the DFT bands within the fitting window, with RMS deviations of 1.4 and 3.5~meV, and the Rashba slopes to within 4\% (conduction band) and 12\% ($\Gamma_4$ valence pair), including the central region of the Mexican-hat-shaped highest valence band.

A central result concerns the spin texture of the valence band. In a reduced model the bare operator $\boldsymbol\sigma/2$ does not represent the physical spin, because the states removed from the basis carry part of the spin--orbit mixing. For the conduction band, the renormalized operator mainly rescales the spin, with a $k^2$ correction needed for the magnitude of $\langle S_z\rangle$: at $\Gamma$ a state of the pair carries at most $0.21\,\hbar$ in plane and $0.09\,\hbar$ along $z$, instead of $\hbar/2$, a reduction also found in \ai $\kp$ theory~\cite{Nechaev2019,nechaev2026}. For the valence band the effect is qualitative: $\boldsymbol\sigma/2$ gives no in-plane spin in the $\Gamma_4$ pair at $\Gamma$. The renormalized operator $\tilde{\mathbf S}$, obtained from the DFT spinors at $\Gamma$ and supplemented with $\bm k$-linear corrections, recovers both the in-plane and the out-of-plane components of the DFT texture. A spin texture computed from a reduced $\kp$ model should therefore use the renormalized operator, even when the bands themselves are well reproduced. The failure of $\boldsymbol\sigma/2$ in the valence band is not specific to BiTeI. In a Kramers pair $|L_z{=}{+}1,\downarrow\rangle$, $|L_z{=}{-}1,\uparrow\rangle$ built from an $E$ doublet, $\sigma_\pm$ changes the spin but not $L_z$, so every in-plane matrix element vanishes; the in-plane spin of such a pair comes entirely from the $L_z=0$ ($A_1$) states folded out of the basis, much as the in-plane spin of light holes in III--V semiconductors comes from their $p_z$ component~\cite{Winkler2003}. The same correction is therefore needed in any reduced model in which such a pair is described by an $L_z=\pm1$ doublet with spin: an $E$ doublet in $C_{3v}$ or $C_{4v}$, or an $E_1$ doublet in $C_{6v}$.

We have also derived the invariant form of the coupling to a uniform electric field. An out-of-plane field $E_z$ preserves $C_{3v}$ and only renormalizes the zero-field parameters; fitting these terms, with a linear and a quadratic dependence on the field, to DFT calculations with a sawtooth potential up to 1.03~V/\AA{} reproduces the field-induced changes with RMS errors of at most 0.8~meV in the conduction band and 3.4~meV in the valence band. An in-plane field transforms as $E$ and breaks the threefold symmetry. Because time reversal forbids a direct $\mathbf E\cdot\boldsymbol\sigma$ coupling, the field reaches the spin only through $\bm k$ or through the orbital moment. By breaking the threefold rotation, it distorts the band extrema, making those along $\Gamma$--$M$ and $\Gamma$--$K$ inequivalent, and it adds a dipolar component to the spin texture; these features follow from symmetry, while their size depends on in-plane couplings that remain to be determined. In the conduction band, the band anisotropy and the out-of-plane spin tilt are set by two separate couplings, so one computed or measured value of each would fix the two couplings.

The same procedure applies to other polar two-dimensional materials~\cite{arora2024mapping}, such as Janus transition-metal dichalcogenides~\cite{Lu2017Janus} and the other bismuth tellurohalides, and to other perturbations. Because uniaxial strain also transforms as $E$ in $C_{3v}$, the in-plane field invariants derived here also describe strain, at linear order. The in-plane electric coupling strengths used here are illustrative; their linear coefficients could be obtained from \ai calculations in small finite fields with a Berry-phase treatment of the polarization~\cite{Souza2002,Umari2002}, or, for the strain couplings that share their symmetry, from calculations under uniaxial strain. Experimentally, the Mexican-hat valence-band dispersion and the renormalized spin texture could be tested with high-resolution and spin-resolved ARPES, as for bulk BiTeI~\cite{Ishizaka2011}. The response to $E_z$ is within reach of dual-gated devices at the lower end of the field range studied here: its clearest signature is the reduction of the separation between the two upper valence pairs at $\Gamma$, while the change of $\alpha_R$, of a few percent, requires magnetotransport at fixed carrier density.

In summary, the crystal symmetry and a small set of \ai data are enough to build compact $\kp$ models of monolayer BiTeI that reproduce its bands and spin textures near $\Gamma$, provided that the spin is computed with a renormalized operator. Because the same construction yields the couplings to external perturbations, these models are a starting point for describing how gating, strain, and, once their couplings are determined, in-plane fields tune the Rashba splitting and the spin texture of the layer.

\section*{Data availability}
The fitted parameters are given in the tables of this article and of the Supplemental Material. The DFT band energies, spin expectation values, and spinors at $\Gamma$ used in this work are available from the authors upon reasonable request. The code used to generate the invariants and perform the fits is under development and is available from the corresponding author upon reasonable request.

\acknowledgments
This work is supported by the Horizon Europe research and innovation programme
of the European Union under the Marie Skłodowska--Curie Grant Agreement
No.~101118915 (TIMES). This work is also part of the I+D+i project PID2023-\allowbreak 146181OB-\allowbreak I00 (UTOPIA), funded by
MCIN/AEI/10.13039/\allowbreak 501100011033, and the projects
PROMETEO/\allowbreak 2024/\allowbreak 4 (EXODOS) and
SEJIGENT/\allowbreak 2021/\allowbreak 034 (2D-MAGNONICS),
funded by the Generalitat Valenciana. This study is additionally part of the Advanced Materials programme (project SPINO2D), supported by MCIN with funding from the European Union NextGenerationEU (PRTR--C17.I1) and the Generalitat Valenciana. 

\appendix
\section{Point group \texorpdfstring{$C_{3v}$}{C3v}}
\label{app:A}

All single-valued irreps of $C_{3v}$ are real. A real orbital basis can therefore be chosen, $\alpha^*=\alpha$ for every multiplet, and no conjugate multiplets need to be added to the retained space (Sec.~\ref{sec:inv}).

Table~\ref{tab:c3v_character} gives the character table of $C_{3v}$. With SOC, the states are classified by the double-group irreps: a spin $\frac12$ transforms as $\Gamma_4$, so an $A_1$ orbital with spin gives a $\Gamma_4$ Kramers pair ($A_1\otimes\Gamma_4=\Gamma_4$), and an $E$ doublet with spin gives a $\Gamma_4$ and a $\Gamma_5+\Gamma_6$ pair ($E\otimes\Gamma_4=\Gamma_4\oplus\Gamma_5\oplus\Gamma_6$)~\cite{Koster1963}. $\Gamma_5$ and $\Gamma_6$ are one-dimensional and complex conjugate to each other, so time reversal makes them degenerate, and we label the resulting Kramers pair $\Gamma_5+\Gamma_6$.

\begin{table}[h]
\caption{Character table of $C_{3v}$, with basis functions in the frame of Sec.~\ref{sec:struct} ($x$ along $\Gamma$--$M$, mirror $\sigma_v\colon y\to-y$).}
\label{tab:c3v_character}
\begin{ruledtabular}
\begin{tabular}{lccc l}
 & $E$ & $2C_3$ & $3\sigma_v$ & Basis functions\\
\hline
$A_1$ & 1 & $1$ & $1$ & $z$, $x^2+y^2$\\
$A_2$ & 1 & $1$ & $-1$ & $y(3x^2-y^2)$, $s_z$\\
$E$ & 2 & $-1$ & $0$ & $(x,y)$, $(s_y,-s_x)$\\
\end{tabular}
\end{ruledtabular}
\end{table}

Table~\ref{tab:irrep-table} gives the general form of the Hamiltonian blocks. A block between an $\alpha$ and a $\beta$ multiplet is a sum of matrices that transform as the irreps contained in $\alpha\otimes\beta$, each multiplied by a polynomial in $\bm k$ and $\bm s$ of the same irrep and with the same time-reversal parity (Sec.~\ref{sec:inv}). Every model in this work is built from $A_1$ and $E$ multiplets, so these four blocks are all that is needed. For the $E\otimes E$ block, the matrices are those used in the main text: $\tau_0$, $\tau_y=L_z$, and the pair $(\tau_z,-\tau_x)$, which transforms like $(x,y)$.

\begin{table}[h]
\caption{Matrices of the Hamiltonian blocks between $A_1$ and $E$ multiplets, labeled by the irrep they transform as. $E$ multiplets are written in the basis $(|X\rangle,|Y\rangle)$, and the pairs of $E$ matrices transform like $(x,y)$. Normalization constants are absorbed into the coefficients.}
\label{tab:irrep-table}
\renewcommand{\arraystretch}{1}
\setlength{\tabcolsep}{4pt}
\begin{ruledtabular}
\begin{tabular}{c|c|r@{\ }l}
 & $A_1$ & \multicolumn{2}{c}{$E$}\\
\hline
\rule{0pt}{16pt}$A_1$ & $A_1\colon\ (1)$ & $E\colon$ & $\begin{pmatrix}1&0\end{pmatrix},\ \begin{pmatrix}0&1\end{pmatrix}$\\[8pt]
\hline
\rule{0pt}{22pt} & & $A_1\colon$ & $\begin{pmatrix}1&0\\0&1\end{pmatrix}$\\[10pt]
$E$ & $E\colon\ \begin{pmatrix}1\\0\end{pmatrix},\ \begin{pmatrix}0\\1\end{pmatrix}$ & $A_2\colon$ & $\begin{pmatrix}0&-i\\i&0\end{pmatrix}$\\[10pt]
 & & $E\colon$ & $\begin{pmatrix}1&0\\0&-1\end{pmatrix},\ \begin{pmatrix}0&-1\\-1&0\end{pmatrix}$\\[8pt]
\end{tabular}
\end{ruledtabular}
\end{table}

\section{Conduction-band model}
\label{app:B}

The conduction model is written in the basis $p_z\otimes\{\uparrow,\downarrow\}$, a $\Gamma_4$ pair. Since the orbital is $A_1$, every invariant is a polynomial in $\bm k$ multiplied by $\sigma_0$ or by a Pauli matrix, and the spin and wave-vector parts must combine into an $A_1$ quantity that is even under time reversal (Appendix~\ref{app:A}). Up to fourth order in $\bm k$ there are six such terms:
\begin{equation}
\begin{aligned}
H_c(\bm k)={}&(E_0+C_2\,k^2+C_4\,k^4)\sigma_0\\
&+\left(\alpha_R+\alpha_3\,k^2\right)(k_x\sigma_y-k_y\sigma_x)\\
&+\beta_3\,k_y(3k_x^2-k_y^2)\,\sigma_z ,
\end{aligned}
\label{eq:Hc}
\end{equation}
with $k^2=k_x^2+k_y^2$. The terms in $\sigma_0$ give the isotropic dispersion, with $C_2=\hbar^2/2m^*$; $\alpha_R$ and $\alpha_3$ give the Rashba splitting; and $\beta_3$, the only anisotropic term, tilts the spin out of the plane with the threefold pattern of Fig.~\ref{fig:3}, which the $k^2$ term of the spin operator, Eq.~\eqref{eq:Sz_k2}, completes. Table~\ref{tab:cond_coef} lists the fitted coefficients. Up to second order, Eq.~\eqref{eq:Hc} has the form of the $c(A_1)$ block of the reference Hamiltonian (Supplemental Material), with $E_0$, $C_2$, and $\alpha_R$ in place of $E^{(A_1)}_c$, $\bar c^{(A_1)}_c$, and $-\hbar\bar\delta^{(A_1)}_c/2$; their values differ, for the reason given in Sec.~\ref{sec:reduced}.

\begin{table}[h]
\caption{Coefficients of the conduction model, Eq.~\eqref{eq:Hc}, fitted as described in Appendix~\ref{app:F}; $E_0$ is fixed by the DFT level at $\Gamma$. Energies are measured from the DFT valence-band maximum; $k$ in \AA$^{-1}$.}
\label{tab:cond_coef}
\begin{ruledtabular}
\begin{tabular}{lcr}
Term & Coefficient & Value\\
\hline
$1$ & $E_0$ (eV) & $0.686$\\
$k^2$ & $C_2$ (eV\,\AA$^2$) & $17.82$\\
$k^4$ & $C_4$ (eV\,\AA$^4$) & $-266$\\
$k_x\sigma_y-k_y\sigma_x$ & $\alpha_R$ (eV\,\AA) & $1.614$\\
$k^2(k_x\sigma_y-k_y\sigma_x)$ & $\alpha_3$ (eV\,\AA$^3$) & $-50.9$\\
$k_y(3k_x^2-k_y^2)\,\sigma_z$ & $\beta_3$ (eV\,\AA$^3$) & $-34.7$\\
\end{tabular}
\end{ruledtabular}
\end{table}

Now we examine the renormalized operator introduced in Sec.~\ref{sec:spin}. 
For a single $\Gamma_4$ pair, the only $k^0$ form of the renormalized spin operator is $\tilde{\mathbf S}=\frac12\,(g_\parallel\sigma_x,\,g_\parallel\sigma_y,\,g_z\sigma_z)$. The matrix elements of $\boldsymbol\sigma/2$ between the two DFT spinors of the pair at $\Gamma$ give $|g_\parallel|=0.41$ and $|g_z|=0.18$, consistent with its orbital content (Table~\ref{tab:gamma_overlaps}); the sign of $\det g=g_\parallel^2g_z$, which does not depend on the basis of the pair, is negative, so, choosing $g_\parallel>0$, $g_z=-0.18$. This operator rescales the in-plane and out-of-plane components of the spin texture but does not change its pattern. At order $k$, time reversal allows only the identity in a single Kramers pair, which cannot form the $A_2$ component $\tilde S_z$; the first correction to $\tilde S_z$ is of order $k^2$. Of the two $A_2$ forms at this order, $k^2\sigma_z$ only makes $g_z$ $k$-dependent, while
\begin{equation}
\delta\tilde S_z=\frac{d}{2}\left[(k_x^2-k_y^2)\,\sigma_x-2k_xk_y\,\sigma_y\right]
\label{eq:Sz_k2}
\end{equation}
gives, in a Rashba state, $\langle\delta\tilde S_z\rangle\propto k^2\sin3\phi_{\bm k}$, with $\phi_{\bm k}$ the angle of $\bm k$ from the $k_x$ axis and opposite signs on the two branches. Without it, $\langle\tilde S_z\rangle$ of the model is only 40--65\% of the DFT value throughout the fitting window, and at its edge, $|\bm k|\approx0.12$~\AA$^{-1}$, the DFT value already exceeds the $k^0$ bound $|g_z|/2=0.09\,\hbar$. We retain Eq.~\eqref{eq:Sz_k2} and fit $d=-4.9$~\AA$^2$ together with $H_c$; the term $k^2\sigma_z$ is left out, since together with Eq.~\eqref{eq:Sz_k2} it leaves $\beta_3$ undetermined. The bands and the spin texture do not depend on the sign of $g_z$, since changing the signs of $g_z$, $\beta_3$, and $d$ together leaves both unchanged; the sign matters for quantities that depend on the phases of the states, such as the Berry curvature.

\section{Valence-band model}
\label{app:C}

The valence model is built on one $E$ doublet with spin. The invariants are generated in the basis $\{|X\rangle,|Y\rangle\}\otimes\{\uparrow,\downarrow\}$ as products $\tau_i\otimes\sigma_j$ (Appendix~\ref{app:A}), but the Hamiltonian is most compact in the basis of the $z$ component of the total angular momentum, $M=L_z+s_z$, with $|{\pm1}\rangle=\mp(|X\rangle\pm i|Y\rangle)/\sqrt2$:
\begin{equation}
\Bigl\{\,\underbrace{|{+1}{\uparrow}\rangle,\ |{-1}{\downarrow}\rangle}_{M=\pm3/2,\ \Gamma_5+\Gamma_6},\ \underbrace{|{+1}{\downarrow}\rangle,\ |{-1}{\uparrow}\rangle}_{M=\pm1/2,\ \Gamma_4}\Bigr\}.
\end{equation}
In this basis, and with $k_\pm=k_x\pm ik_y$, the 22 invariants up to fourth order in $\bm k$ give
\begin{equation}
H_v=\begin{pmatrix} H_{56} & V\\ V^\dagger & H_4\end{pmatrix},
\label{eq:Hv}
\end{equation}
with the diagonal blocks
\begin{equation}
\begin{aligned}
H_{56}&=\begin{pmatrix}\varepsilon_{56}+w_{56}\,W & D\\ D^* & \varepsilon_{56}-w_{56}\,W\end{pmatrix},\\
H_{4}&=\begin{pmatrix}\varepsilon_{4}+w_{4}\,W & R\\ R^* & \varepsilon_{4}-w_{4}\,W\end{pmatrix},
\end{aligned}
\end{equation}
where $W=k_y(3k_x^2-k_y^2)$ and
\begin{equation}
\begin{aligned}
\varepsilon_a&=E_a+A_a\,k^2+B_a\,k^4\qquad(a=56,\,4),\\
D&=i\left(d_1k_+^3+d_2k_-^3\right),\\
R&=-i\,k_-\left(\alpha_4+\alpha_4'\,k^2\right).
\end{aligned}
\end{equation}
The block that couples the two pairs is
\begin{equation}
V=\begin{pmatrix} F(\bm k) & G(\bm k)\\ G(\bar{\bm k}) & -F(\bar{\bm k})\end{pmatrix},
\end{equation}
where $\bar{\bm k}=(k_x,-k_y)$, which exchanges $k_+$ and $k_-$, and
\begin{equation}
\begin{aligned}
F&=-i f_1k_-+f_2k_+^2\\&-i f_3k_+k_-^2+f_4k_-^4+f_5k_+^3k_-,\\
G&=-i g_1k_++g_2k_-^2\\&-i g_3k_+^2k_-+g_4k_+k_-^3+g_5k_+^4 .
\end{aligned}
\end{equation}
Table~\ref{tab:val_coef} lists the fitted values. They are given with the digits needed to reproduce the figures. One combination of them is not fixed by the data: multiplying the $\Gamma_5$ and $\Gamma_6$ states by opposite phases $e^{\pm i\chi}$ commutes with $C_{3v}$ and with time reversal, so it maps $H_v$ and $\tilde{\mathbf S}$ onto operators of the same form, with $\theta$ shifted by $2\chi$ and $w_{56}$, $d_{1,2}$, $f_n$, $g_n$, $\varphi$, and the $k$-linear spin parameters recombined, without changing any energy or spin. The values in Table~\ref{tab:val_coef} correspond to the value of $\theta$ in Table~\ref{tab:spin_coef}; $E_a$, $A_a$, $B_a$, $w_4$, $\alpha_4$, and $\alpha_4'$ do not depend on this choice. With $\theta$ fixed, all coefficients are determined, but not equally well: if $\chi^2$ is allowed to rise by 1\% while the other coefficients readjust, $\alpha_4$, $g_2$, $A_{56}$, $A_4$, $\alpha_4'$, $f_1$, and $g_4$ change by at most 7\%, the remaining coefficients by 8--30\%, and $g_3$ by about 55\%. Up to second order, Eq.~\eqref{eq:Hv} has the form of the $v(E)$ block of the reference Hamiltonian (Supplemental Material): $(E_{56}+E_4)/2$, $\Delta$, and $(A_{56}+A_4)/2$ correspond to $E^{(E)}_v$, $d^{(E)}_v$, and $\bar c^{(E)}_{v,1}$, and $\alpha_4$, $f_1$, and $g_1$ to combinations of the three $k$-linear coefficients $\bar\delta^{(E)}_{v,n}$. The difference $A_{56}-A_4$ and part of $f_2$ and $g_2$ come from spin-dependent $k^2$ invariants, which the reference Hamiltonian does not include. At $\Gamma$ only $E_{56}$ and $E_4$ survive, so the two Kramers pairs are pure $|M\rangle$ states. Their splitting comes from the spin--orbit invariant $\Delta\,\tau_y\sigma_z=\Delta\,L_z\sigma_z$, whose value is contained in $E_{56}$ and $E_4$: $E_{56}-E_4=2\Delta$ with $\Delta=107$~meV; its sign puts $\Gamma_5+\Gamma_6$ on top, as in DFT. The structure of Eq.~\eqref{eq:Hv} shows the different splitting of the two pairs: within the $\Gamma_4$ pair, whose states differ by $\Delta M=1$, the coupling $R$ is linear in $k$ (Rashba-like), whereas within the $\Gamma_5+\Gamma_6$ pair, whose states differ by $\Delta M=3$, the lowest-order couplings $D$ and $w_{56}W$ are cubic. The two pairs are coupled at first order through $f_1$ and $g_1$.

\begin{table}[h]
\caption{Coefficients of the four-band valence model, Eq.~\eqref{eq:Hv}, fitted as described in Appendix~\ref{app:F}; $E_{56}$ and $E_4$ are fixed by the DFT levels at $\Gamma$. The phases of the $\Gamma_5$ and $\Gamma_6$ states are fixed by $\theta$ (Table~\ref{tab:spin_coef}; see text). Energies in eV, measured from the DFT valence-band maximum; $k$ in \AA$^{-1}$, so that a coefficient of a term of order $k^n$ is in eV\,\AA$^n$.}
\label{tab:val_coef}
\begin{ruledtabular}
\begin{tabular}{lrlr}
\multicolumn{2}{c}{$\Gamma_5+\Gamma_6$ pair} & \multicolumn{2}{c}{$\Gamma_4$ pair}\\
\hline
$E_{56}$ & $-0.150$ & $E_4$ & $-0.364$\\
$A_{56}$ & $-11.39$ & $A_4$ & $11.24$\\
$B_{56}$ & $246.2$ & $B_4$ & $-377.5$\\
$w_{56}$ & $54.44$ & $w_4$ & $70.65$\\
$d_1$ & $-21.04$ & $\alpha_4$ & $1.663$\\
$d_2$ & $13.66$ & $\alpha_4'$ & $-82.16$\\
\hline
\multicolumn{4}{c}{Coupling between the pairs}\\
\hline
$f_1$ & $-0.292$ & $g_1$ & $0.361$\\
$f_2$ & $3.849$ & $g_2$ & $-17.05$\\
$f_3$ & $20.12$ & $g_3$ & $-8.69$\\
$f_4$ & $65.98$ & $g_4$ & $580.8$\\
$f_5$ & $-187.3$ & $g_5$ & $-62.09$\\
\end{tabular}
\end{ruledtabular}
\end{table}

We now turn to the renormalized spin operator introduced in
Sec.~\ref{sec:spin}. 
In the reduced space of the valence-band model, 
$\tilde S_z$ transforms as $A_2$ and $(\tilde S_y,-\tilde S_x)$ as $E$, both odd under time reversal.

At $\bm k=0$, in the $M$ basis used for $H_v$, $\tilde S_z$ conserves $M$ (mod 3)  and $\tilde S_+=\tilde S_x+i\tilde S_y$ raises it by one. Up to first order in $\bm k$,
\begin{equation}
\tilde S_z=\begin{pmatrix}
s_{56}\cos\theta & s_{56}\sin\theta & i z_1k_- & -i z_2k_+\\
s_{56}\sin\theta & -s_{56}\cos\theta & i z_2k_- & i z_1k_+\\
\cdot & \cdot & s_4 & 0\\
\cdot & \cdot & 0 & -s_4
\end{pmatrix},
\label{eq:Sz}
\end{equation}
where the dots are fixed by Hermiticity, and
\begin{equation}
\tilde S_+=\begin{pmatrix}
i s_1k_+ & 0 & c\cos\varphi & -i u_1k_-\\
0 & i s_1k_+ & -c\sin\varphi & i u_2k_-\\
-i u_2k_- & -i u_1k_- & -i s_2k_+ & -2b_4\\
c\sin\varphi & c\cos\varphi & 0 & -i s_2k_+
\end{pmatrix}.
\label{eq:Splus}
\end{equation}

The $k^0$ part has six parameters. Four of them do not depend on the phases of the basis states and are read directly from the DFT spinors at $\Gamma$: the out-of-plane spin of each pair, $s_{56}$ and $s_4$, the in-plane spin within the $\Gamma_4$ pair, $b_4$, and the in-plane coupling between the pairs, $c$. The angle $\varphi$ is fitted. The angle $\theta$ is not fixed by the data: it sets the relative phase of the $\Gamma_5$ and $\Gamma_6$ states (see above), and we keep the value reached by the fit. The six $k$-linear parameters $z_{1,2}$, $s_{1,2}$, $u_{1,2}$ describe how the admixture of the folded-out states changes with $\bm k$, and are fitted together with $H_v$ to the DFT spin texture. Table~\ref{tab:spin_coef} lists all values together with those of the bare operator $\boldsymbol\sigma/2$.

The $\Gamma_5+\Gamma_6$ pair keeps its bare spin, $s_{56}=\frac12$, whereas $s_4$ and $b_4$ differ from the bare values as expected from the orbital content of the $\Gamma_4$ pair (Sec.~\ref{sec:val}).

\begin{table}[h]
\caption{Parameters of the renormalized spin operator, Eqs.~\eqref{eq:Sz} and \eqref{eq:Splus} (dimensionless; $k$-linear terms in \AA), compared with the bare operator $\boldsymbol\sigma/2$.}
\label{tab:spin_coef}
\begin{ruledtabular}
\begin{tabular}{llrr}
 & & $\tilde{\mathbf S}$ & $\boldsymbol\sigma/2$\\
\hline
From DFT at $\Gamma$ & $s_{56}$ & $0.500$ & $0.5$\\
 & $s_4$ & $0.183$ & $-0.5$\\
 & $b_4$ & $0.341$ & $0$\\
 & $c$ & $0.548$ & $1$\\
Fitted, $k^0$ & $\theta$ & $1.287$ & $0$\\
 & $\varphi$ & $2.721$ & $0$\\
Fitted, $k^1$ & $z_1$, $z_2$ & $1.786$, $3.855$ & $0$\\
 & $s_1$, $s_2$ & $-4.528$, $-4.157$ & $0$\\
 & $u_1$, $u_2$ & $-1.480$, $-0.069$ & $0$\\
\end{tabular}
\end{ruledtabular}
\end{table}

\section{Electric-field couplings}
\label{app:fields}

For the conduction model, whose basis is the $\Gamma_4$ pair $p_z\otimes\{\uparrow,\downarrow\}$:
\begin{equation*}
\begin{aligned}
H^{(\mathbf E)}_c ={}& E_z\left[c_0+c_1\,(k_x\sigma_y-k_y\sigma_x)+c_2\,k^2\right]\\
&+\lambda_1\left[E_x(k_x\sigma_y+k_y\sigma_x)+E_y(k_x\sigma_x-k_y\sigma_y)\right]\\
&+\lambda_2\,(E_xk_y-E_yk_x)\,\sigma_z ,
\end{aligned}
\end{equation*}
and for the valence model, whose basis is the $E$ doublet with spin, with $\tau_i$ and $\sigma_j$ the Pauli matrices on the orbital doublet $\{|X\rangle,|Y\rangle\}$ and on spin (Sec.~\ref{sec:val}),
\begin{equation*}
\begin{aligned}
H^{(\mathbf E)}_v ={}& E_z\sum_{n} c_n\,\mathcal T_n(\bm k)
 + \lambda_1\,(E_x\sigma_x+E_y\sigma_y)\,\tau_y\\
 &+ \lambda_2\,(E_x\tau_z-E_y\tau_x)\\
&+\lambda_3\left[E_x(k_x\sigma_y+k_y\sigma_x)+E_y(k_x\sigma_x-k_y\sigma_y)\right]\\
 &+(E_xk_y-E_yk_x)\,(\lambda_4\,\sigma_z+\lambda_5\,\tau_y)\\
&+\lambda_6\left[E_x(k_x\tau_z-k_y\tau_x)\sigma_y-E_y(k_x\tau_z-k_y\tau_x)\sigma_x\right]\\
&+\lambda_7\left[E_x\tau_x+E_y\tau_z\right](k_x\sigma_x+k_y\sigma_y)\\
&+\lambda_8\left[E_x(k_x\tau_x-k_y\tau_z)-E_y(k_x\tau_z+k_y\tau_x)\right]\sigma_z\\
&+\lambda_9\,(E_xk_y-E_yk_x)(\tau_z\sigma_x-\tau_x\sigma_y),
\end{aligned}
\end{equation*}
where $\mathcal T_n$ are the nine invariants of the zero-field valence Hamiltonian, Eq.~\eqref{eq:Hv}, up to second order in $\bm k$, and $k^2=k_x^2+k_y^2$.

\subsection{Out-of-plane field}

The out-of-plane field is computed in DFT with a sawtooth potential along $z$, for $E_z=0.26$, $0.51$, $0.77$, and $1.03$~V/\AA, on the same $\bm k$ path as the zero-field bands. A dipole correction~\cite{Bengtsson1999,Neugebauer1992} is applied in the field calculations but not in the zero-field reference, which therefore contains the artificial field created by the dipole of the layer in the periodic cell. Extrapolating the dipole of the field calculations to zero field gives $0.09\,e\,a_0$ per cell, i.e., an artificial field $E_{\mathrm{art}}\approx0.03$~V/\AA, roughly 10\% of the smallest applied field. The zero-field models, fitted to this calculation, therefore describe the layer at $E_z=E_{\mathrm{art}}$ rather than at $E_z=0$; the difference, $|\delta p|\approx E_{\mathrm{art}}|p'|$, is at most 2~meV for the levels at $\Gamma$ and 0.006~eV\,\AA{} for the Rashba couplings, below the accuracy of the zero-field fits, and we do not correct it. In the field fits, however, the reference matters: since the fitted change of the bands vanishes at the reference by construction, an artificial field in the reference would be absorbed by the coefficients. We therefore fit the DFT change to the model change between $E_z$ and $E_{\mathrm{art}}$ (see below). The fit error is insensitive to $E_{\mathrm{art}}$, but the coefficients are not: varying $E_{\mathrm{art}}$ between 0.02 and 0.04~V/\AA{} changes the linear coefficients by 2--6\% for the levels at $\Gamma$, the Rashba couplings, $C_2$, $A_4$, $f_1$, and $f_2$, by less than 1\% for $A_{56}$, and by about 10 and 15\% for $g_1$ and $g_2$, which we take as their uncertainty; the quadratic coefficients are less well determined. All field calculations share the energy reference of the zero-field calculation performed with the same settings, which is aligned with the bands of Sec.~\ref{sec:struct}, so that the field-induced shifts of the levels are kept.

Since $E_z$ and $E_z^2$ transform as $A_1$ and are even under time reversal, the field multiplies the invariants of the zero-field Hamiltonian:
\begin{equation}
H(\bm k,E_z)=H(\bm k,0)+E_z\sum_n\left(c_n'+c_n''E_z\right)\mathcal T_n(\bm k),
\label{eq:HEz_fit}
\end{equation}
which is the $E_z$ part of $H^{(\mathbf E)}_c$ and $H^{(\mathbf E)}_v$ above, with $c_n=c_n'+c_n''E_z$. Here $\mathcal T_n$ are the invariants of Appendices~\ref{app:B} and \ref{app:C} up to second order in $\bm k$: three for the conduction model and nine for the valence model. The coefficients $c_n'$ and $c_n''$ are fitted by least squares to the field-induced change of the DFT bands, $E^{\mathrm{DFT}}(\bm k,E_z)-E^{\mathrm{DFT}}(\bm k,0)$, which the model reproduces as $E(\bm k,E_z)-E(\bm k,E_{\mathrm{art}})$, for the four fields at once, on the $\bm k$ window of the zero-field fits. A linear term alone is not sufficient: the DFT change grows clearly faster than linearly in $E_z$ (Table~\ref{tab:Ez_rms}), and a fit linear in $E_z$ to the 0.51~V/\AA{} calculation misses the change at 1.03~V/\AA{} by 27 and 22~meV in the conduction and valence bands, respectively. The $k^2$ invariants are also needed: with invariants up to first order in $\bm k$ only, the RMS error at 0.51~V/\AA{} is 2.3 and 9.2~meV instead of 0.4 and 1.7~meV. Field-induced changes quoted in the text are measured from $E_z=0$.

\begin{table}[h]
\caption{RMS of the field-induced change of the DFT bands and RMS error of the fitted model, Eq.~\eqref{eq:HEz_fit}, for each field (meV).}
\label{tab:Ez_rms}
\begin{ruledtabular}
\begin{tabular}{lcccc}
$E_z$ (V/\AA) & 0.26 & 0.51 & 0.77 & 1.03\\
\hline
Conduction, DFT change & 4.4 & 14.5 & 31.3 & 55.9\\
Conduction, model error & 0.5 & 0.4 & 0.7 & 0.8\\
Valence, DFT change & 6.2 & 14.3 & 25.3 & 41.2\\
Valence, model error & 1.2 & 1.7 & 2.6 & 3.4\\
\end{tabular}
\end{ruledtabular}
\end{table}

Because $E_z$ only renormalizes the invariants up to $k^2$, its effect is best given as field-dependent shifts of the parameters of Appendices~\ref{app:B} and \ref{app:C}, $\delta p=p'E_z+p''E_z^2$ (Table~\ref{tab:Ez_coef}). The linear Rashba coupling decreases in both the conduction band, $p'=-0.125$~eV\,\AA{} per V/\AA{} for $\alpha_R$, and the valence $\Gamma_4$ pair, $p'=-0.19$~eV\,\AA{} per V/\AA{} for $\alpha_4$.

\begin{table}[h]
\caption{Field-induced shifts of the model parameters, $\delta p=p'E_z+p''E_z^2$, with $E_z$ in V/\AA. Units of $p'$ and $p''$ are those of $p$ (Tables~\ref{tab:cond_coef} and \ref{tab:val_coef}) per V/\AA{} and per (V/\AA)$^2$. Fitted with the zero-field reference at the artificial field $E_{\mathrm{art}}=0.03$~V/\AA{} (see text); varying $E_{\mathrm{art}}$ between 0.02 and 0.04~V/\AA{} changes $p'$ by at most 6\% (about 10 and 15\% for $g_1$ and $g_2$), while $p''$ is only weakly determined.}
\label{tab:Ez_coef}
\begin{ruledtabular}
\begin{tabular}{llrr}
 & $p$ & $p'$ & $p''$\\
\hline
Conduction & $E_0$ & $-0.006$ & $-0.051$\\
 & $\alpha_R$ & $-0.125$ & $0.010$\\
 & $C_2$ & $1.245$ & $-0.170$\\
\hline
Valence & $E_{56}$ & $-0.011$ & $-0.043$\\
 & $E_4$ & $0.070$ & $-0.043$\\
 & $A_{56}$ & $7.162$ & $-1.335$\\
 & $A_4$ & $-13.25$ & $1.598$\\
 & $\alpha_4$ & $-0.193$ & $0.013$\\
 & $f_1$ & $0.183$ & $-0.001$\\
 & $g_1$ & $0.183$ & $0.187$\\
 & $f_2$ & $-0.592$ & $-0.001$\\
 & $g_2$ & $-0.297$ & $1.338$\\
\end{tabular}
\end{ruledtabular}
\end{table}

\subsection{In-plane field}

A uniform in-plane field cannot be described with a sawtooth potential, and Berry-phase finite-field calculations~\cite{Souza2002,Umari2002} are limited to fields $eE\,N_ka\lesssim E_g$, with $N_k$ the number of $\bm k$ points along the field and $a$ the lattice constant, about $2\times10^{-3}$~V/\AA{} for the $72$-point grid used here and at most of order $10^{-2}$~V/\AA{} for coarser grids, far below the fields used here. The in-plane couplings $\lambda_j$ of $H^{(\mathbf E)}_c$ and $H^{(\mathbf E)}_v$ are therefore given illustrative values, chosen to make the symmetry lowering visible rather than to represent an attainable in-plane field. For each order in $\bm k$ we take a fixed random combination of all the allowed terms and scale it so that, at $|\mathbf E|=0.51$~V/\AA, the coefficient of $E_x$ ($k^0$ terms) or of $E_xk_x$ ($k^1$ terms) has a largest eigenvalue of 0.05~eV or 0.4~eV\,\AA, respectively. This normalization does not involve the conduction-band coupling $\lambda_2$, which multiplies $E_xk_y$; it keeps its weight in the random combination and is larger than $\lambda_1$. The resulting coefficients are listed in Table~\ref{tab:Einplane}.

\begin{table}[h]
\caption{Illustrative in-plane couplings $\lambda_j$ of $H^{(\mathbf E)}_c$ and $H^{(\mathbf E)}_v$ (beginning of this appendix), per V/\AA{} (in eV for the $k^0$ terms $\lambda_1$, $\lambda_2$ of the valence model, in eV\,\AA{} for the others).}
\label{tab:Einplane}
\begin{ruledtabular}
\begin{tabular}{lrr}
 & Conduction & Valence\\
\hline
$\lambda_1$ & $-0.78$ & $-0.09$\\
$\lambda_2$ & $2.18$ & $0.03$\\
$\lambda_3$ & & $-0.02$\\
$\lambda_4$ & & $-0.21$\\
$\lambda_5$ & & $0.18$\\
$\lambda_6$ & & $-0.31$\\
$\lambda_7$ & & $-0.46$\\
$\lambda_8$ & & $-0.09$\\
$\lambda_9$ & & $0.11$\\
\end{tabular}
\end{ruledtabular}
\end{table}

\section{Fitting procedure}
\label{app:F}

The coefficients of the conduction and valence models are fitted to two sets of DFT data: the band energies at the 53 points of the path $M$--$\Gamma$--$K$ with $|\bm k|\le0.12$~\AA$^{-1}$, and the spin expectation values $\langle\mathbf S\rangle$ at the 1554 points of a dense two-dimensional grid (spacing $0.006$~\AA$^{-1}$) with $|\bm k|\le0.12$~\AA$^{-1}$, computed non-self-consistently from the SOC ground state as the expectation values of $\boldsymbol\sigma/2$ in the DFT spinors. The $k^0$ coefficients are fixed by the DFT levels at $\Gamma$. The objective is
\begin{equation}
\begin{aligned}
\chi^2={}&\frac{1}{N_E}\sum\left(E^{\bm k\cdot\bm p}-E^{\mathrm{DFT}}\right)^2\\
&+w_S\,\frac{1}{N_S}\sum\left|\langle\mathbf S\rangle^{\bm k\cdot\bm p}-\langle\mathbf S\rangle^{\mathrm{DFT}}\right|^2 ,
\end{aligned}
\label{eq:chi2}
\end{equation}
summed over the bands of each model, with energies in eV, spins in units of $\hbar$, and $w_S=0.1$. Refitting with $w_S$ between 0.03 and 0.3 trades energy against spin accuracy only moderately: the RMS deviations range from 1.32 to 1.55~meV and from 0.0126 to $0.0120\,\hbar$ for the conduction model, and from 3.1 to 4.0~meV and from 0.032 to $0.028\,\hbar$ for the valence model. In the conduction model $C_2$, $C_4$, and $\alpha_R$ change by less than 0.2\%, and only the partition of the threefold $\langle S_z\rangle$ between $\beta_3$ and the $k^2$ spin term $d$ changes, by about 10\%.

The Hamiltonian is linear in its coefficients, but its eigenvalues and eigenvectors are not, so $\chi^2$ is minimized with a nonlinear least-squares method (trust-region reflective, as implemented in SciPy~\cite{Virtanen2020}). The fit proceeds in two stages, energies only and then energies and spin, starting from $H(\Gamma)$ with the DFT levels at $\Gamma$ assigned to the DFT irreps. For the valence model, whose $\chi^2$ has many local minima, the fit is started from 24 points obtained by perturbing the coefficients, followed by two rounds of 12 perturbations of each of the eight best minima (216 starts in total); each start is refitted until $\chi^2$ no longer decreases, and the lowest minimum is kept. Four starts reach it, and the next minimum lies 8\% higher in $\chi^2$. Part of this multiplicity comes from the phase freedom described in Appendix~\ref{app:C}, along which $\chi^2$ is flat: with the phase fixed by setting $g_3=0$, the same protocol reaches the same $\chi^2$ from 13 starts. At the minimum, the Jacobian of the residuals has a single zero singular value, along this direction; with this direction removed, the condition number of the Jacobian is $7.5\times10^2$ in relative units of the coefficients. Setting coefficients to zero one at a time, with $g_3=0$, only $w_{56}$ and $g_5$ can be removed at small cost (RMS deviations 3.6~meV and $0.029\,\hbar$); each further removal raises $\chi^2$ by 5--16\%, mostly through the spin, so we keep the full set. For the conduction model, 45 of 72 starts (24 initial points and two rounds of 12 perturbations of each of the two distinct minima found) reach the lowest minimum; the others end in a second minimum 9\% higher in $\chi^2$.

In both models the gauge-invariant $k^0$ part of $\tilde{\mathbf S}$ is taken from the DFT spinors at $\Gamma$ and kept fixed, and its remaining parameters ($d$ in the conduction model; $\theta$, $\varphi$ and the six $k$-linear terms in the valence model) are fitted together with the Hamiltonian (Appendices~\ref{app:B} and \ref{app:C}). The electric-field couplings are fitted afterward, with the zero-field coefficients fixed (Appendix~\ref{app:fields}).

\bibliography{references}

@article{arora2024mapping,
  title={Mapping {R}ashba-spin-valley coalescence in two-dimensional monolayers via high-throughput first-principles calculations},
  author={Arora, Anu and Sharma, Shivam and De Sarkar, Abir},
  journal={J. Appl. Phys.},
  volume={136},
  number={12},
  year={2024},
  publisher={AIP Publishing},
  pages = {124301}, 
  doi = {10.1063/5.0222745}
}

@article{samokhin2022effective,
  title={On the effective models of spin--orbit coupling in a two-dimensional electron gas},
  author={Samokhin, KV},
  journal={Ann. Phys.},
  volume={437},
  pages={168710},
  year={2022},
  publisher={Elsevier},
  doi = {10.1016/j.aop.2021.168710}
}

@article{Ishizaka2011,
  author = {K. Ishizaka and M. S. Bahramy and H. Murakawa and M. Sakano and T. Shimojima and T. Sonobe and K. Koizumi and S. Shin and H. Miyahara and A. Kimura and K. Miyamoto and T. Okuda and H. Namatame and M. Taniguchi and R. Arita and N. Nagaosa and K. Kobayashi and Y. Murakami and R. Kumai and Y. Kaneko and Y. Tokura},
  title = {Giant Rashba-type spin splitting in bulk BiTeI},
  journal = {Nat. Mater.},
  volume = {10},
  pages = {521--526},
  year = {2011},
  doi = {10.1038/nmat3051}
}

@article{Rashba1960,
  author = {Rashba, E. I.},
  title = {Properties of semiconductors with an extremum loop. I. Cyclotron and combinational resonance in a magnetic field perpendicular to the plane of the loop},
  journal = {Sov. Phys. Solid State},
  volume = {2},
  pages = {1109},
  year = {1960},
  note = {Original Russian version: \textit{Fiz. Tverd. Tela} \textbf{2}, 1224 (1960)}
}

@article{KANE1957249,
title = {Band structure of indium antimonide},
journal = {J. Phys. Chem. Solids},
volume = {1},
number = {4},
pages = {249-261},
year = {1957},
issn = {0022-3697},
doi = {10.1016/0022-3697(57)90013-6},
url = {https://www.sciencedirect.com/science/article/pii/0022369757900136},
author = {Evan O. Kane}
}

@phdthesis{Gresch2018,
  author = {D. Gresch},
  title = {Identifying Topological Semimetals},
  school = {ETH Zurich}, year = {2018},
  doi = {10.3929/ethz-b-000308602}
}

@article{zunger,
  title = {Pseudopotential-based multiband k\ensuremath{\cdot}p method for \ensuremath{\sim}250 000-atom nanostructure systems},
  author = {Wang, Lin-Wang and Zunger, Alex},
  journal = {Phys. Rev. B},
  volume = {54},
  issue = {16},
  pages = {11417--11435},
  numpages = {0},
  year = {1996},
  month = {Oct},
  publisher = {American Physical Society},
  doi = {10.1103/PhysRevB.54.11417},
  url = {https://link.aps.org/doi/10.1103/PhysRevB.54.11417}
}

@article{loehr,
  title = {Parameter consistency in multienergetic k\ensuremath{\cdot}p models},
  author = {Loehr, John P.},
  journal = {Phys. Rev. B},
  volume = {52},
  issue = {4},
  pages = {2374--2380},
  numpages = {0},
  year = {1995},
  month = {Jul},
  publisher = {American Physical Society},
  doi = {10.1103/PhysRevB.52.2374},
  url = {https://link.aps.org/doi/10.1103/PhysRevB.52.2374}
}

@article{Bahramy2011,
   title={Origin of giant bulk Rashba splitting: Application to BiTeI},
   volume={84},
   ISSN={1550-235X},
   url={http://dx.doi.org/10.1103/PhysRevB.84.041202},
   DOI={10.1103/physrevb.84.041202},
   number={4},
   journal={Phys. Rev. B},
   publisher={American Physical Society (APS)},
   author={Bahramy, M. S. and Arita, R. and Nagaosa, N.},
   year={2011},
   pages = {041202(R)}
   }

@Article{dft2kp,
	title={{DFT2kp}: Effective $\mathbf{k}\cdot\mathbf{p}$ models from \textit{ab initio} data},
	author={João Victor V. Cassiano and Augusto de Lelis Araújo and Paulo E. {Faria Junior} and Gerson J. Ferreira},
	journal={SciPost Phys. Codebases},
	volume={25},
	year={2024},
	publisher={SciPost}
}

@article{Beugeling_2025,
   title={kdotpy: k·p theory on a lattice for simulating semiconductor band structures},
   ISSN={2949-804X},
   journal={SciPost Phys. Codebases},
   publisher={Stichting SciPost},
   author={Beugeling, Wouter and Bayer, Florian and Berger, Christian and Böttcher, Jan and Bovkun, Leonid and Fuchs, Christopher and Hofer, Maximilian and Shamim, Saquib and Siebert, Moritz and Wang, Li-Xian and Hankiewicz, Ewelina and Kießling, Tobias and Buhmann, Hartmut and Molenkamp, Laurens},
   year={2025},
   volume = {47},
   month=jan }

@article{InSe,
  title = {Multiband $\mathbf{k}\ifmmode\cdot\else\textperiodcentered\fi{}\mathbf{p}$ theory of monolayer $X\mathrm{Se}$ ($X=\mathrm{In},\phantom{\rule{0.28em}{0ex}}\mathrm{Ga}$)},
  author = {Zhou, Ma and Zhang, Rui and Sun, Jiangpeng and Lou, Wen-Kai and Zhang, Dong and Yang, Wen and Chang, Kai},
  journal = {Phys. Rev. B},
  volume = {96},
  issue = {15},
  pages = {155430},
  numpages = {9},
  year = {2017},
  month = {Oct},
  publisher = {American Physical Society},
  doi = {10.1103/PhysRevB.96.155430},
  url = {https://link.aps.org/doi/10.1103/PhysRevB.96.155430}
}

@article{Luttinger1955,
  author = {J. M. Luttinger and W. Kohn},
  title = {Motion of Electrons and Holes in Perturbed Periodic Fields},
  journal = {Phys. Rev.},
  volume = {97},
  pages = {869--883},
  year = {1955},
  doi = {10.1103/PhysRev.97.869}
}

@article{Rinke2008,
  title = {Consistent set of band parameters for the group-III nitrides AlN, GaN, and InN},
  author = {Rinke, Patrick and Winkelnkemper, M. and Qteish, A. and Bimberg, D. and Neugebauer, J. and Scheffler, M.},
  journal = {Phys. Rev. B},
  volume = {77},
  issue = {7},
  pages = {075202},
  numpages = {15},
  year = {2008},
  month = {Feb},
  publisher = {American Physical Society},
  doi = {10.1103/PhysRevB.77.075202},
  url = {https://link.aps.org/doi/10.1103/PhysRevB.77.075202}
}

@article{Faria2016,
  title = {Realistic multiband $k\ifmmode\cdot\else\textperiodcentered\fi{}p$ approach from ab initio and spin-orbit coupling effects of InAs and InP in wurtzite phase},
  author = {Faria Junior, Paulo E. and Campos, Tiago and Bastos, Carlos M. O. and Gmitra, Martin and Fabian, Jaroslav and Sipahi, Guilherme M.},
  journal = {Phys. Rev. B},
  volume = {93},
  issue = {23},
  pages = {235204},
  numpages = {14},
  year = {2016},
  month = {Jun},
  publisher = {American Physical Society},
  doi = {10.1103/PhysRevB.93.235204},
  url = {https://link.aps.org/doi/10.1103/PhysRevB.93.235204}
}

@misc{nechaev2026,
      title={Plasmon manipulation by exchange magnetic field in two-dimensional spin-orbit coupled electronic systems: A higher-order relativistic $\mathbf{k}\cdot\mathbf{p}$ study}, 
      author={I. A. Nechaev and V. M. Silkin and E. E. Krasovskii},
      year={2026},
      eprint={2603.00665},
      archivePrefix={arXiv},
      primaryClass={cond-mat.other},
      url={https://arxiv.org/abs/2603.00665}, 
}

@article{PhysRevB.87.205103,
  title = {Many-body effects on the Rashba-type spin splitting in bulk bismuth tellurohalides},
  author = {Rusinov, I. P. and Nechaev, I. A. and Eremeev, S. V. and Friedrich, C. and Bl\"ugel, S. and Chulkov, E. V.},
  journal = {Phys. Rev. B},
  volume = {87},
  issue = {20},
  pages = {205103},
  numpages = {5},
  year = {2013},
  month = {May},
  publisher = {American Physical Society},
  doi = {10.1103/PhysRevB.87.205103},
  url = {https://link.aps.org/doi/10.1103/PhysRevB.87.205103}
}

@article{Oliver2020,
  title = {Multiband $\mathrm{k}\ifmmode\cdot\else\textperiodcentered\fi{}\mathrm{p}$ model and fitting scheme for ab initio based electronic structure parameters for wurtzite GaAs},
  author = {Marquardt, Oliver and Caro, Miguel A. and Koprucki, Thomas and Math\'e, Peter and Willatzen, Morten},
  journal = {Phys. Rev. B},
  volume = {101},
  issue = {23},
  pages = {235147},
  numpages = {12},
  year = {2020},
  month = {Jun},
  publisher = {American Physical Society},
  doi = {10.1103/PhysRevB.101.235147},
  url = {https://link.aps.org/doi/10.1103/PhysRevB.101.235147}
}

@article{Sukit2002,
  title = {Band structure of ${\mathrm{CdGeAs}}_{2}$ near the fundamental gap},
  author = {Limpijumnong, Sukit and Lambrecht, Walter R. L.},
  journal = {Phys. Rev. B},
  volume = {65},
  issue = {16},
  pages = {165204},
  numpages = {11},
  year = {2002},
  month = {Apr},
  publisher = {American Physical Society},
  doi = {10.1103/PhysRevB.65.165204},
  url = {https://link.aps.org/doi/10.1103/PhysRevB.65.165204}
}

@article{Dresselhaus1955,
  author = {G. Dresselhaus and A. F. Kip and C. Kittel},
  title = {Cyclotron Resonance of Electrons and Holes in Silicon and Germanium Crystals},
  journal = {Phys. Rev.},
  volume = {98},
  pages = {368--384},
  year = {1955},
  doi = {10.1103/PhysRev.98.368}
}

@book{BirPikus1974,
  author = {G. L. Bir and G. E. Pikus},
  title = {Symmetry and Strain-Induced Effects in Semiconductors},
  publisher = {John Wiley \& Sons},
  year = {1974},
  address = {New York}
}

@book{Winkler2003,
  author = {R. Winkler},
  title = {Spin–Orbit Coupling Effects in Two-Dimensional Electron and Hole Systems},
  publisher = {Springer},
  series = {Springer Tracts in Modern Physics},
  volume = {191},
  year = {2003},
  address = {Berlin}
}

@article{Sakano2012,
  title = {Three-dimensional bulk band dispersion in polar BiTeI with giant Rashba-type spin splitting},
  author = {Sakano, M. and Miyawaki, J. and Chainani, A. and Takata, Y. and Sonobe, T. and Shimojima, T. and Oura, M. and Shin, S. and Bahramy, M. S. and Arita, R. and Nagaosa, N. and Murakawa, H. and Kaneko, Y. and Tokura, Y. and Ishizaka, K.},
  journal = {Phys. Rev. B},
  volume = {86},
  issue = {8},
  pages = {085204},
  numpages = {5},
  year = {2012},
  month = {Aug},
  publisher = {American Physical Society},
  doi = {10.1103/PhysRevB.86.085204},
  url = {https://link.aps.org/doi/10.1103/PhysRevB.86.085204}
}

@article{Virtanen2020,
  author = {P. Virtanen and R. Gommers and T. E. Oliphant and M. Haberland and T. Reddy and D. Cournapeau and E. Burovski and P. Peterson and W. Weckesser and J. Bright and S. J. van der Walt and M. Brett and J. Wilson and K. J. Millman and N. Mayorov and A. R. J. Nelson and E. Jones and R. Kern and E. Larson and C. J. Carey and \.I. Polat and Y. Feng and E. W. Moore and J. VanderPlas and D. Laxalde and J. Perktold and R. Cimrman and I. Henriksen and E. A. Quintero and C. R. Harris and A. M. Archibald and A. H. Ribeiro and F. Pedregosa and P. van Mulbregt},
  title = {SciPy 1.0: Fundamental Algorithms for Scientific Computing in Python},
  journal = {Nat. Methods},
  volume = {17},
  pages = {261--272},
  year = {2020},
  doi = {10.1038/s41592-019-0686-2}
}

@misc{Mathematica,
  author = {{Wolfram Research, Inc.}},
  title = {Mathematica, {V}ersion 13.0},
  year = {2022},
  note = {{Champaign}, IL, USA},
  url = {https://www.wolfram.com/mathematica}
}

@article{Zhang2019,
  author = {Shi-Hao Zhang and Bang-Gui Liu},
  title = {Anisotropic Rashba effect and charge and spin currents in monolayer BiTeI by controlling symmetry},
  journal = {Phys. Rev. B},
  volume = {100},
  number = {16},
  pages = {165429},
  year = {2019},
  doi = {10.1103/PhysRevB.100.165429}
}

@article{giannozzi2009quantum,
doi = {10.1088/0953-8984/21/39/395502},
url = {https://dx.doi.org/10.1088/0953-8984/21/39/395502},
year = {2009},
month = {sep},
publisher = {},
volume = {21},
number = {39},
pages = {395502},
author = {Paolo Giannozzi and Stefano Baroni and Nicola Bonini and Matteo Calandra and Roberto Car and Carlo Cavazzoni and Davide Ceresoli and Guido L Chiarotti and Matteo Cococcioni and Ismaila Dabo and Andrea Dal Corso and Stefano de Gironcoli and Stefano Fabris and Guido Fratesi and Ralph Gebauer and Uwe Gerstmann and Christos Gougoussis and Anton Kokalj and Michele Lazzeri and Layla Martin-Samos and Nicola Marzari and Francesco Mauri and Riccardo Mazzarello and Stefano Paolini and Alfredo Pasquarello and Lorenzo Paulatto and Carlo Sbraccia and Sandro Scandolo and Gabriele Sclauzero and Ari P Seitsonen and Alexander Smogunov and Paolo Umari and Renata M Wentzcovitch},
title = {{QUANTUM ESPRESSO}: a modular and open-source software project for quantum simulations of materials},
journal = {J. Phys.: Condens. Matter}
}

@article{giannozzi2017advanced,
doi = {10.1088/1361-648X/aa8f79},
url = {https://dx.doi.org/10.1088/1361-648X/aa8f79},
year = {2017},
month = {oct},
publisher = {IOP Publishing},
volume = {29},
number = {46},
pages = {465901},
author = {P Giannozzi and O Andreussi and T Brumme and O Bunau and M Buongiorno Nardelli and M Calandra and R Car and C Cavazzoni and D Ceresoli and M Cococcioni and N Colonna and I Carnimeo and A Dal Corso and S de Gironcoli and P Delugas and R A DiStasio and A Ferretti and A Floris and G Fratesi and G Fugallo and R Gebauer and U Gerstmann and F Giustino and T Gorni and J Jia and M Kawamura and H-Y Ko and A Kokalj and E Küçükbenli and M Lazzeri and M Marsili and N Marzari and F Mauri and N L Nguyen and H-V Nguyen and A Otero-de-la-Roza and L Paulatto and S Poncé and D Rocca and R Sabatini and B Santra and M Schlipf and A P Seitsonen and A Smogunov and I Timrov and T Thonhauser and P Umari and N Vast and X Wu and S Baroni},
title = {Advanced capabilities for materials modelling with {QUANTUM ESPRESSO}},
journal = {J. Phys.: Condens. Matter}
}

@article{giannozzi2020quantum,
    author = {Giannozzi, Paolo and Baseggio, Oscar and Bonfà, Pietro and Brunato, Davide and Car, Roberto and Carnimeo, Ivan and Cavazzoni, Carlo and de Gironcoli, Stefano and Delugas, Pietro and Ferrari Ruffino, Fabrizio and Ferretti, Andrea and Marzari, Nicola and Timrov, Iurii and Urru, Andrea and Baroni, Stefano},
    title = "{{QUANTUM ESPRESSO} toward the exascale}",
    journal = {J. Chem. Phys.},
    volume = {152},
    number = {15},
    pages = {154105},
    year = {2020},
    month = {04},
    issn = {0021-9606},
    doi = {10.1063/5.0005082},
    url = {https://doi.org/10.1063/5.0005082}
}

@article{perdew1996generalized,
  title = {{G}eneralized {G}radient {A}pproximation {M}ade {S}imple},
  author = {Perdew, John P. and Burke, Kieron and Ernzerhof, Matthias},
  journal = {Phys. Rev. Lett.},
  volume = {77},
  issue = {18},
  pages = {3865--3868},
  numpages = {0},
  year = {1996},
  month = {Oct},
  publisher = {American Physical Society},
  doi = {10.1103/PhysRevLett.77.3865},
  url = {https://link.aps.org/doi/10.1103/PhysRevLett.77.3865}
}

@article{monkhorst1976special,
  title = {{S}pecial points for {B}rillouin-zone integrations},
  author = {Monkhorst, Hendrik J. and Pack, James D.},
  journal = {Phys. Rev. B},
  volume = {13},
  issue = {12},
  pages = {5188--5192},
  numpages = {0},
  year = {1976},
  month = {Jun},
  publisher = {American Physical Society},
  doi = {10.1103/PhysRevB.13.5188},
  url = {https://link.aps.org/doi/10.1103/PhysRevB.13.5188}
}

@article{Rashba_1984,
doi = {10.1088/0022-3719/17/33/015},
url = {https://doi.org/10.1088/0022-3719/17/33/015},
year = {1984},
month = {nov},
publisher = {},
volume = {17},
number = {33},
pages = {6039},
author = {Yu A Bychkov and E I Rashba},
title = {Oscillatory effects and the magnetic susceptibility of carriers in inversion layers},
journal = {J. Phys. C: Solid State Phys.}
}

@article{van2018pseudodojo,
title = {The {PSEUDODOJO}: {T}raining and grading a 85 element optimized norm-conserving pseudopotential table},
journal = {Comput. Phys. Commun.},
volume = {226},
pages = {39-54},
year = {2018},
issn = {0010-4655},
doi = {https://doi.org/10.1016/j.cpc.2018.01.012},
url = {https://www.sciencedirect.com/science/article/pii/S0010465518300250},
author = {M.J. {van Setten} and M. Giantomassi and E. Bousquet and M.J. Verstraete and D.R. Hamann and X. Gonze and G.-M. Rignanese}
}

@article{gtpack1,
Title = {{GTPack: A Mathematica Group Theory Package for Application in Solid-State Physics and Photonics}},
Author = {Geilhufe, R. Matthias and Hergert, Wolfram},
Journal = {Front. Phys.},
Year = {2018},
Pages = {86},
Volume = {6},
Doi = {10.3389/fphy.2018.00086},
ISSN = {2296-424X},
Url = {https://www.frontiersin.org/article/10.3389/fphy.2018.00086}
}

@BOOK{gtpack2,
title = {{Group Theory in Solid State Physics and Photonics: Problem Solving with Mathematica}},
publisher = {Wiley-VCH},
year = {2018},
author = {Hergert, Wolfram and Geilhufe, R. Matthias}
}

@misc{yambopy, 
      author = {Paleari, Fulvio and Molina-Sánchez, Alejandro and Nalabothula, Muralidhar and Reho, Riccardo and Bonacci, Miki and Castelo, José M. and Cervantes-Villanueva, Jorge and Pionteck, Mike and Silvetti, Martino and Attaccalite, Claudio and Pereira Coutada Miranda, Henrique},
      title = {Yambopy},
      month = mar,
      year = 2025,
      publisher = {Zenodo},
      note = {Version 0.7.0, Zenodo, doi:10.5281/zenodo.15012962},
      url = {https://doi.org/10.5281/zenodo.15012962}, }

@article{Hvazdouski_2018,
doi = {10.1088/1757-899X/347/1/012017},
url = {https://doi.org/10.1088/1757-899X/347/1/012017},
year = {2018},
month = {apr},
publisher = {IOP Publishing},
volume = {347},
number = {1},
pages = {012017},
author = {Hvazdouski, D C and Baranava, M S and Stempitsky, V R},
title = {Spin splitting in band structures of BiTeX (X=Cl, Br, I) monolayers},
journal = {IOP Conf. Ser.: Mater. Sci. Eng.}
}

@article{Bengtsson1999,
  author  = {Bengtsson, Lennart},
  title   = {Dipole correction for surface supercell calculations},
  journal = {Phys. Rev. B},
  volume  = {59},
  pages   = {12301--12304},
  year    = {1999},
  doi     = {10.1103/PhysRevB.59.12301}
}

@article{Nitta1997,
  author  = {Nitta, Junsaku and Akazaki, Tatsushi and Takayanagi, Hideaki and Enoki, Takatomo},
  title   = {Gate Control of Spin-Orbit Interaction in an Inverted {In$_{0.53}$Ga$_{0.47}$As/In$_{0.52}$Al$_{0.48}$As} Heterostructure},
  journal = {Phys. Rev. Lett.},
  volume  = {78},
  pages   = {1335--1338},
  year    = {1997},
  doi     = {10.1103/PhysRevLett.78.1335}
}

@article{Varjas2018qsymm,
  author  = {Varjas, D{\'a}niel and Rosdahl, T{\'o}mas {\"O}. and Akhmerov, Anton R.},
  title   = {Qsymm: algorithmic symmetry finding and symmetric {H}amiltonian generation},
  journal = {New J. Phys.},
  volume  = {20},
  pages   = {093026},
  year    = {2018},
  doi     = {10.1088/1367-2630/aadf67}
}

@article{Jiang2021kp,
  author  = {Jiang, Yi and Fang, Zhong and Fang, Chen},
  title   = {A $k\cdot p$ Effective {H}amiltonian Generator},
  journal = {Chin. Phys. Lett.},
  volume  = {38},
  pages   = {077104},
  year    = {2021},
  doi     = {10.1088/0256-307X/38/7/077104}
}

@article{Zhang2023MagneticKP,
  author  = {Zhang, Zeying and Yu, Zhi-Ming and Liu, Gui-Bin and Li, Zhenye and Yang, Shengyuan A. and Yao, Yugui},
  title   = {{MagneticKP}: A package for quickly constructing $k\cdot p$ models of magnetic and non-magnetic crystals},
  journal = {Comput. Phys. Commun.},
  volume  = {290},
  pages   = {108784},
  year    = {2023},
  doi     = {10.1016/j.cpc.2023.108784}
}

@misc{SM,
  note = {See Supplemental Material at [URL will be inserted by publisher] for the explicit form of the six-multiplet (18-band) reference Hamiltonian and its momentum-independent coefficients, and for the coefficients of the four-band valence model fitted over the whole $M$--$\Gamma$--$K$ path, which includes Refs.~\cite{Lowdin1950,Mathematica}}
}

@article{san_2020,
    author = {Guo, San-Dong and Guo, Xiao-Shu and Liu, Zhao-Yang and Quan, Ying-Ni},
    title = {Large piezoelectric coefficients combined with high electron mobilities in Janus monolayer XTeI (X = Sb and Bi): A first-principles study},
    journal = {J. Appl. Phys.},
    volume = {127},
    number = {6},
    pages = {064302},
    year = {2020},
    month = {02},
    issn = {0021-8979},
    doi = {10.1063/1.5134960},
    url = {https://doi.org/10.1063/1.5134960},
}

@article{Xiao_2020,
doi = {10.1088/1361-6463/ab813a},
url = {https://doi.org/10.1088/1361-6463/ab813a},
year = {2020},
month = {apr},
publisher = {IOP Publishing},
volume = {53},
number = {24},
pages = {245301},
author = {Xiao, Wen-Zhi and Luo, Hai-Jun and Xu, Liang},
title = {Elasticity, piezoelectricity, and mobility in two-dimensional BiTeI from a first-principles study},
journal = {J. Phys. D: Appl. Phys.}
}

@book{Dresselhaus2008,
  author    = {M. S. Dresselhaus and G. Dresselhaus and A. Jorio},
  title     = {Group Theory: Application to the Physics of Condensed Matter},
  publisher = {Springer},
  address   = {Berlin, Heidelberg},
  year      = {2008},
  doi       = {10.1007/978-3-540-32899-5}
}

@article{Herring1937,
  author  = {C. Herring},
  title   = {Effect of Time-Reversal Symmetry on Energy Bands of Crystals},
  journal = {Phys. Rev.},
  volume  = {52},
  pages   = {361--365},
  year    = {1937},
  doi     = {10.1103/PhysRev.52.361}
}

@article{CardonaPollak1966,
  author  = {M. Cardona and F. H. Pollak},
  title   = {Energy-Band Structure of Germanium and Silicon: The $\mathbf{k}\cdot\mathbf{p}$ Method},
  journal = {Phys. Rev.},
  volume  = {142},
  pages   = {530--543},
  year    = {1966},
  doi     = {10.1103/PhysRev.142.530}
}

@article{Richard2004,
  author  = {S. Richard and F. Aniel and G. Fishman},
  title   = {Energy-band structure of Ge, Si, and GaAs: A thirty-band $\mathbf{k}\cdot\mathbf{p}$ method},
  journal = {Phys. Rev. B},
  volume  = {70},
  pages   = {235204},
  year    = {2004},
  doi     = {10.1103/PhysRevB.70.235204}
}

@article{Lowdin1951,
  author  = {P.-O. L{\"o}wdin},
  title   = {A Note on the Quantum-Mechanical Perturbation Theory},
  journal = {J. Chem. Phys.},
  volume  = {19},
  pages   = {1396--1401},
  year    = {1951},
  doi     = {10.1063/1.1748067}
}

@article{Bravyi2011,
  author  = {S. Bravyi and D. P. DiVincenzo and D. Loss},
  title   = {Schrieffer--Wolff transformation for quantum many-body systems},
  journal = {Ann. Phys.},
  volume  = {326},
  pages   = {2793--2826},
  year    = {2011},
  doi     = {10.1016/j.aop.2011.06.004}
}

@book{Koster1963,
  author    = {G. F. Koster and J. O. Dimmock and R. G. Wheeler and H. Statz},
  title     = {Properties of the Thirty-Two Point Groups},
  publisher = {MIT Press},
  address   = {Cambridge, MA},
  year      = {1963}
}

@book{ITC_VolE,
  editor    = {V. Kopsk{\'y} and D. B. Litvin},
  title     = {International Tables for Crystallography, Volume E: Subperiodic Groups},
  edition   = {2nd},
  publisher = {International Union of Crystallography / Wiley},
  address   = {Chester},
  year      = {2010},
  doi       = {10.1107/97809553602060000109}
}

@article{Shevelkov1995,
  author  = {A. V. Shevelkov and E. V. Dikarev and R. V. Shpanchenko and B. A. Popovkin},
  title   = {Crystal Structures of Bismuth Tellurohalides {BiTeX} ({X} = {Cl}, {Br}, {I}) from {X}-Ray Powder Diffraction Data},
  journal = {J. Solid State Chem.},
  volume  = {114},
  pages   = {379--384},
  year    = {1995},
  doi     = {10.1006/jssc.1995.1058}
}

@article{Neugebauer1992,
  author  = {J. Neugebauer and M. Scheffler},
  title   = {Adsorbate-substrate and adsorbate-adsorbate interactions of {Na} and {K} adlayers on {Al}(111)},
  journal = {Phys. Rev. B},
  volume  = {46},
  pages   = {16067--16080},
  year    = {1992},
  doi     = {10.1103/PhysRevB.46.16067}
}

@article{Lu2017Janus,
  author  = {A.-Y. Lu and H. Zhu and J. Xiao and C.-P. Chuu and Y. Han and M.-H. Chiu and C.-C. Cheng and C.-W. Yang and K.-H. Wei and Y. Yang and Y. Wang and D. Sokaras and D. Nordlund and P. Yang and D. A. Muller and M.-Y. Chou and X. Zhang and L.-J. Li},
  title   = {Janus monolayers of transition metal dichalcogenides},
  journal = {Nat. Nanotechnol.},
  volume  = {12},
  pages   = {744--749},
  year    = {2017},
  doi     = {10.1038/nnano.2017.100}
}

@article{Souza2002,
  author  = {I. Souza and J. {\'I}{\~n}iguez and D. Vanderbilt},
  title   = {First-Principles Approach to Insulators in Finite Electric Fields},
  journal = {Phys. Rev. Lett.},
  volume  = {89},
  pages   = {117602},
  year    = {2002},
  doi     = {10.1103/PhysRevLett.89.117602}
}

@article{Umari2002,
  author  = {P. Umari and A. Pasquarello},
  title   = {Ab initio Molecular Dynamics in a Finite Homogeneous Electric Field},
  journal = {Phys. Rev. Lett.},
  volume  = {89},
  pages   = {157602},
  year    = {2002},
  doi     = {10.1103/PhysRevLett.89.157602}
}

@article{Zhang2009,
  author  = {Y. Zhang and T.-T. Tang and C. Girit and Z. Hao and M. C. Martin and A. Zettl and M. F. Crommie and Y. R. Shen and F. Wang},
  title   = {Direct observation of a widely tunable bandgap in bilayer graphene},
  journal = {Nature},
  volume  = {459},
  pages   = {820--823},
  year    = {2009},
  doi     = {10.1038/nature08105}
}

@article{Nguyen2019,
  author  = {P. V. Nguyen and N. C. Teutsch and N. P. Wilson and others},
  title   = {Visualizing electrostatic gating effects in two-dimensional heterostructures},
  journal = {Nature},
  volume  = {572},
  pages   = {220--223},
  year    = {2019},
  doi     = {10.1038/s41586-019-1402-1}
}

@article{Fu2009,
  author  = {L. Fu},
  title   = {Hexagonal Warping Effects in the Surface States of the Topological Insulator {Bi$_2$Te$_3$}},
  journal = {Phys. Rev. Lett.},
  volume  = {103},
  pages   = {266801},
  year    = {2009},
  doi     = {10.1103/PhysRevLett.103.266801}
}

@article{Vajna2012,
  author  = {Sz. Vajna and E. Simon and A. Szilva and K. Palot{\'a}s and B. Ujfalussy and L. Szunyogh},
  title   = {Higher-order contributions to the Rashba-Bychkov effect with application to the {Bi/Ag}(111) surface alloy},
  journal = {Phys. Rev. B},
  volume  = {85},
  pages   = {075404},
  year    = {2012},
  doi     = {10.1103/PhysRevB.85.075404}
}

@article{Kramers1930,
  author  = {H. A. Kramers},
  title   = {Th{\'e}orie g{\'e}n{\'e}rale de la rotation paramagn{\'e}tique dans les cristaux},
  journal = {Proc. K. Ned. Akad. Wet.},
  volume  = {33},
  pages   = {959--972},
  year    = {1930}
}

@article{Edelstein1990,
  author  = {Edelstein, V. M.},
  title   = {Spin polarization of conduction electrons induced by electric current in two-dimensional asymmetric electron systems},
  journal = {Solid State Commun.},
  volume  = {73}, number = {3}, pages = {233--235}, year = {1990},
  doi     = {10.1016/0038-1098(90)90963-C}
}

@article{Nechaev2019,
  title   = {Spin polarization by first-principles relativistic $\mathbf{k}\cdot\mathbf{p}$ theory: Application to the surface alloys {PbAg$_2$} and {BiAg$_2$}},
  author  = {Nechaev, I. A. and Krasovskii, E. E.},
  journal = {Phys. Rev. B},
  volume  = {100},
  number  = {11},
  pages   = {115432},
  year    = {2019},
  doi     = {10.1103/PhysRevB.100.115432}
}

@article{Nechaev2020,
  title   = {\textit{Ab initio} $\mathbf{k}\cdot\mathbf{p}$ theory of spin-momentum locking: Application to topological surface states},
  author  = {Nechaev, I. A. and Krasovskii, E. E.},
  journal = {Phys. Rev. B},
  volume  = {102},
  number  = {11},
  pages   = {115437},
  year    = {2020},
  doi     = {10.1103/PhysRevB.102.115437}
}

@article{Lee2022,
  title   = {Chiral electronic excitations in the quasi-two-dimensional {R}ashba system {BiTeI}},
  author  = {Lee, A. C. and Peng, B. and Du, K. and Kung, H.-H. and Monserrat, B. and Cheong, S. W. and Won, C. J. and Blumberg, G.},
  journal = {Phys. Rev. B},
  volume  = {105},
  number  = {16},
  pages   = {L161105},
  year    = {2022},
  doi     = {10.1103/PhysRevB.105.L161105}
}

@article{Bordacs2019,
  title   = {Limits of validity of the {R}ashba model in {BiTeI}: High-field magneto-optical study},
  author  = {Bord{\'a}cs, S. and Orlita, M. and {\v{S}}ikula, M. and Murakawa, H. and Tokura, Y.},
  journal = {Phys. Rev. B},
  volume  = {100},
  number  = {15},
  pages   = {155203},
  year    = {2019},
  doi     = {10.1103/PhysRevB.100.155203}
}

@article{Fulop2018,
  title   = {Exfoliation of single layer {BiTeI} flakes},
  author  = {F{\"u}l{\"o}p, B{\'a}lint and Tajkov, Zolt{\'a}n and Pet{\H{o}}, J{\'a}nos and Kun, P{\'e}ter and Koltai, J{\'a}nos and Oroszl{\'a}ny, L{\'a}szl{\'o} and T{\'o}v{\'a}ri, Endre and Murakawa, Hiroshi and Tokura, Yoshinori and Bord{\'a}cs, S{\'a}ndor and Tapaszt{\'o}, Levente and Csonka, Szabolcs},
  journal = {2D Mater.},
  volume  = {5},
  number  = {3},
  pages   = {031013},
  year    = {2018},
  doi     = {10.1088/2053-1583/aac652}
}

@article{Bianca2022,
  title   = {Liquid-Phase Exfoliation of Bismuth Telluride Iodide ({BiTeI}): Structural and Optical Properties of Single-/Few-Layer Flakes},
  author  = {Bianca, Gabriele and Trovatello, Chiara and Zilli, Attilio and Zappia, Marilena Isabella and Bellani, Sebastiano and Curreli, Nicola and Conticello, Irene and Buha, Joka and Piccinni, Marco and Ghini, Michele and Celebrano, Michele and Finazzi, Marco and Kriegel, Ilka and Antonatos, Nikolas and Sofer, Zden{\v{e}}k and Bonaccorso, Francesco},
  journal = {ACS Appl. Mater. Interfaces},
  volume  = {14},
  number  = {30},
  pages   = {34963--34974},
  year    = {2022},
  doi     = {10.1021/acsami.2c07704}
}

@article{Ma2014,
  title   = {Emergence of electric polarity in {BiTeX} ({X} = {Br} and {I}) monolayers and the giant {R}ashba spin splitting},
  author  = {Ma, Yandong and Dai, Ying and Wei, Wei and Li, Xinru and Huang, Baibiao},
  journal = {Phys. Chem. Chem. Phys.},
  volume  = {16},
  number  = {33},
  pages   = {17603},
  year    = {2014},
  doi     = {10.1039/C4CP01975J}
}

@article{Luttinger1956,
  author  = {J. M. Luttinger},
  title   = {Quantum Theory of Cyclotron Resonance in Semiconductors: General Theory},
  journal = {Phys. Rev.},
  volume  = {102},
  number  = {4},
  pages   = {1030--1041},
  year    = {1956},
  doi     = {10.1103/PhysRev.102.1030}
}

@article{Chen2023,
  title   = {Hexagonal warping effect in the {J}anus group-{VIA} binary monolayers with large {R}ashba spin splitting and piezoelectricity},
  author  = {Chen, Shao-Bo and Guo, San-Dong and Yan, Wan-Jun and Zeng, Zhao-Yi and Xu, Mei and Chen, Xiang-Rong and Geng, Hua-Yun},
  journal = {Phys. Chem. Chem. Phys.},
  volume  = {25},
  number  = {15},
  pages   = {10827--10835},
  year    = {2023},
  doi     = {10.1039/D2CP05161C}
}

@article{Liang2026,
  title   = {Unexpected radial and out-of-plane spin texture in the giant {R}ashba semiconductor {BiTeI}},
  author  = {Liang, Bo and Pang, Jie and Cai, Neng and Zhu, Wenpei and Zhang, Cheng and Miyamoto, Koji and Okuda, Taichi and Shimada, Kenya and Wu, Shilong and Zhao, Lin and Shi, Youguo and Zhou, X. J. and Liu, Guodong},
  journal = {Chin. Phys. B},
  volume  = {35},
  number  = {9},
  pages   = {097902},
  year    = {2026},
  doi     = {10.1088/1674-1056/ae7260}
}

@article{Lowdin1950,
  author  = {P.-O. L{\"o}wdin},
  title   = {On the Non-Orthogonality Problem Connected with the Use of Atomic Wave Functions in the Theory of Molecules and Crystals},
  journal = {J. Chem. Phys.},
  volume  = {18},
  pages   = {365--375},
  year    = {1950},
  doi     = {10.1063/1.1747632}
}

@article{JanusBiXY2023,
  title   = {Intrinsic spin {Hall} resonance in {Bi}-based {Janus} monolayers},
  author  = {Sun, Lei and Ma, Xikui and Liu, Jian and Li, Yangyang and Zhao, Mingwen},
  journal = {Nano Res.},
  volume  = {16},
  number  = {11},
  pages   = {12626--12632},
  year    = {2023},
  doi     = {10.1007/s12274-023-5908-3}
}

@article{Nechaev2017,
  title   = {Quantum spin {Hall} insulators in centrosymmetric thin films composed from topologically trivial {BiTeI} trilayers},
  author  = {Nechaev, I. A. and Eremeev, S. V. and Krasovskii, E. E. and Echenique, P. M. and Chulkov, E. V.},
  journal = {Sci. Rep.},
  volume  = {7},
  pages   = {43666},
  year    = {2017},
  doi     = {10.1038/srep43666}
}

@article{Landolt2012,
  author  = {Landolt, Gabriel and Eremeev, Sergey V. and Koroteev, Yury M. and Slomski, Bartosz and Muff, Stefan and Neupert, Titus and Kobayashi, Masaki and Strocov, Vladimir N. and Schmitt, Thorsten and Aliev, Ziya S. and Babanly, Mahammad B. and Amiraslanov, Imamaddin R. and Chulkov, Evgueni V. and Osterwalder, J{\"u}rg and Dil, J. Hugo},
  title   = {Disentanglement of Surface and Bulk {R}ashba Spin Splittings in Noncentrosymmetric {BiTeI}},
  journal = {Phys. Rev. Lett.}, volume = {109}, pages = {116403}, year = {2012},
  doi     = {10.1103/PhysRevLett.109.116403}
}

@article{Bawden2015,
  author  = {Bawden, Lewis and Riley, Jonathan M. and Kim, Choong H. and Sankar, Raman and Monkman, Eric J. and Shai, Daniel E. and Wei, Haofei I. and Lochocki, Edward B. and Wells, Justin W. and Meevasana, Worawat and Kim, Timur K. and Hoesch, Moritz and Ohtsubo, Yoshiyuki and Le F{\`e}vre, Patrick and Fennie, Craig J. and Shen, Kyle M. and Chou, Fangcheng and King, Phil D. C.},
  title   = {Hierarchical spin-orbital polarization of a giant {R}ashba system},
  journal = {Sci. Adv.}, volume = {1}, pages = {e1500495}, year = {2015},
  doi     = {10.1126/sciadv.1500495}
}

@article{Maass2016,
  author  = {Maa{\ss}, Henriette and Bentmann, Hendrik and Seibel, Christoph and Tusche, Christian and Eremeev, Sergey V. and Peixoto, Thiago R. F. and Tereshchenko, Oleg E. and Kokh, Konstantin A. and Chulkov, Evgueni V. and Kirschner, J{\"u}rgen and Reinert, Friedrich},
  title   = {Spin-texture inversion in the giant {R}ashba semiconductor {BiTeI}},
  journal = {Nat. Commun.}, volume = {7}, pages = {11621}, year = {2016},
  doi     = {10.1038/ncomms11621}
}

@article{ZhangLiuZhang2013,
  author  = {Zhang, Haijun and Liu, Chao-Xing and Zhang, Shou-Cheng},
  title   = {Spin-Orbital Texture in Topological Insulators},
  journal = {Phys. Rev. Lett.}, volume = {111}, pages = {066801}, year = {2013},
  doi     = {10.1103/PhysRevLett.111.066801}
}

@article{Murakawa2013,
  author  = {Murakawa, H. and Bahramy, M. S. and Tokunaga, M. and Kohama, Y. and Bell, C. and Kaneko, Y. and Nagaosa, N. and Hwang, H. Y. and Tokura, Y.},
  title   = {Detection of {B}erry's Phase in a Bulk {R}ashba Semiconductor},
  journal = {Science}, volume = {342}, pages = {1490--1493}, year = {2013},
  doi     = {10.1126/science.1242247}
}

\end{document}


\title{Supplemental Material for ``Symmetry-based \texorpdfstring{$\protect\bm{k}\cdot\protect\bm{p}$}{k.p} theory of Rashba spin splitting and its field tunability in monolayer BiTeI''}

\author{Josep Mas i Garcia}
\email[Corresponding author: ]{josep.mas@uv.es}
\affiliation{Institute of Materials Science (ICMUV), University of Valencia, Catedr\'{a}tico Beltr\'{a}n 2, E-46980 Valencia, Spain}
\author{Jorge Cervantes-Villanueva}
\affiliation{Institute of Materials Science (ICMUV), University of Valencia, Catedr\'{a}tico Beltr\'{a}n 2, E-46980 Valencia, Spain}
\affiliation{Department of Materials Science and Metallurgy, University of Cambridge, 27 Charles Babbage Road, Cambridge CB3 0FS, United Kingdom}
\author{Alejandro Molina-S\'{a}nchez}
\affiliation{Institute of Materials Science (ICMUV), University of Valencia, Catedr\'{a}tico Beltr\'{a}n 2, E-46980 Valencia, Spain}
\author{Alberto Garc\'ia-Crist\'obal}
\affiliation{Institute of Materials Science (ICMUV), University of Valencia, Catedr\'{a}tico Beltr\'{a}n 2, E-46980 Valencia, Spain}

\date{\today}

\maketitle

\section{Six-multiplet effective Hamiltonian}
\label{app:G}

We consider an effective Hamiltonian describing the electronic structure near the $\Gamma$ point, retaining the in-plane wave vector $\bm{k}=(k_x,k_y)$. The relevant point group is $C_{3v}$, and the Hamiltonian is constructed with the Method of Invariants~\cite{BirPikus1974,Winkler2003}. In the single-group formulation, spin is initially treated as a formal axial vector $\bm{s}=(s_x,s_y,s_z)$. After constructing the symmetry-allowed invariants, this vector is replaced by the spin-1/2 operator $\bm{s}=\frac{\hbar}{2}\,\bm{\sigma}$, where $\bm{\sigma}$ denotes the vector of Pauli matrices. 

We choose real orbital basis functions for the $A_1$ singlets and the $E$ doublets. For each $E$ multiplet, the orbital subspace is two-dimensional. The two basis functions transform according to the Cartesian $E$ representation of $C_{3v}$, with the $xz$ plane chosen as one of the vertical mirror planes. All $2\times 2$ matrices below act in that $E$-orbital space, and their entries are operators in spin space.

Time-reversal symmetry and Hermiticity are imposed throughout. All phenomenological coefficients are taken to be real.

\subsection{Basis and block structure}

The six-multiplet basis is ordered as
\begin{equation}
  \mathcal{B}=\bigl\{ c_1(E),\ c(A_1),\ v(E),\ v_1(A_1),\ v_2(E), \  v_3(A_1)\bigr\},
\end{equation}
where $c_1(E)$, $v(E)$, and $v_2(E)$ are $E$ doublets and $c(A_1)$, $v_1(A_1)$, and $v_3(A_1)$ are singlets. Including spin, the resulting Hamiltonian is an $18\times18$ matrix, organized into the six-by-six block structure:
\begin{equation}
\label{eq:H5_block}
H=
\begin{pmatrix}
H^{(E)}_{c_1} & H^{(E A_1)}_{c_1\,c} & H^{(EE)}_{c_1\,v} & H^{(E A_1)}_{c_1\,v_1} & H^{(EE)}_{c_1\,v_2} & H^{(E A_1)}_{c_1\,v_3}\\
- & H^{(A_1)}_{c} & H^{(A_1E)}_{c\,v} & H^{(A_1A_1)}_{c\,v_1} & H^{(A_1 E)}_{c\,v_2} & H^{(A_1 A_1)}_{c\,v_3}\\
- & - & H^{(E)}_{v} & H^{(E A_1)}_{v\,v_1} & H^{(EE)}_{v\,v_2}  & H^{(E A_1)}_{v\,v_3}  \\
- & - & - & H^{(A_1)}_{v_1} & H^{(A_1 E)}_{v_1\,v_2} & H^{(A_1 A_1)}_{v_1\,v_3} \\
- &-& - & - & H^{(E)}_{v_2} & H^{(E A_1)}_{v_2\,v_3} \\
- &-& - & - & - & H^{(A_1)}_{v_3}
\end{pmatrix}.
\end{equation}

The Hamiltonian is organized into a $6 \times 6$ array of orbital-multiplet blocks, whose dimensions are determined by the corresponding irreducible representations. The explicit expressions of the various blocks are given in the following subsections.  

The adopted expansion includes all symmetry-allowed invariants of the types $k^0$, $k_i$, $s_i$, and $k_is_j$. In addition, we retain all spin-independent quadratic terms $k_ik_j$ within the diagonal orbital-multiplet blocks. These additional terms allow for effective-mass corrections and orbital anisotropies associated with the influence of remote bands, beyond the free-electron quadratic term appearing in the microscopic $\bm{k}\cdot\bm{p}$ Hamiltonian. Off-diagonal quadratic terms are not included in the adopted truncation.

For the Hamiltonian matrix in Eqs.~\eqref{eq:H5_block}--\eqref{eq:H_EA1}, the total number of independent real coefficients is 96: six diagonal scalar energies, six off-diagonal momentum-independent scalar couplings, 18 momentum-independent spin--orbit coupling (SOC) coefficients, 12 spin-independent linear-momentum coefficients, 45 spin-dependent linear-momentum coefficients, and nine diagonal quadratic coefficients.

The Hamiltonian was first generated symbolically using GTPack, a group-theory package for Mathematica \cite{Mathematica, gtpack1, gtpack2}, 
and subsequently implemented in a custom Python code.

\subsection{Diagonal blocks}

 The symbols $\mathbb I$ and $\varnothing$ denote the identity and zero operators in the spin space, respectively, and $k_\perp^2=k_x^2+k_y^2$.

\quad

 {Diagonal $A_1$ block ($n=c,v_1,v_3$).}
\begin{equation}
\label{eq:H_A1_diag}
H^{(A_1)}_{n}
=
\left( E^{(A_1)}_{n}+
\bar{c}^{(A_1)}_{n}\,k_\perp ^2\right)\;\mathbb{I}
+
\,\bar{\delta}^{(A_1)}_{n}\,\left(k_y s_x-k_x s_y\right) \: .
\end{equation}

 {Diagonal $E$ block ($n=c_1,v,v_2$).}
\begin{equation}
\begin{aligned}
\label{eq:H_E_diag}
H^{(E)}_{n}
&=
\left(  E^{(E)}_{n}+
 \bar{c}^{(E)}_{n,1}\,k_\perp ^2\right)\;\begin{pmatrix}
\mathbb{I} & \varnothing\\
\varnothing & \mathbb{I}
\end{pmatrix} 
+
\bar{c}^{(E)}_{n,2}\;\begin{pmatrix}
\left(k_x^2-k_y^2\right)\,\mathbb{I}  & 2\,k_x k_y\,\mathbb{I} \\
2\,k_x k_y\,\mathbb{I} & -\left(k_x^2-k_y^2\right)\,\mathbb{I}
\end{pmatrix} \\&+
 i\,\xi^{(E)}_{n}\;
\begin{pmatrix}
\varnothing & -s_z\\[4pt]
s_z & \varnothing
\end{pmatrix} 
 +
\bar{\delta}^{(E)}_{n,1}\;
\begin{pmatrix}
k_ys_x-k_xs_y & \varnothing\\
\varnothing & k_ys_x-k_xs_y
\end{pmatrix} 
\\&+
\bar{\delta}^{(E)}_{n,2}
\;\begin{pmatrix}
k_ys_z & k_xs_z\\[6pt]
k_xs_z & -k_ys_z
\end{pmatrix}
+
\bar{\delta}^{(E)}_{n,3} \;\begin{pmatrix}
\left(k_ys_x+k_xs_y\right)  & -k_xs_x+k_ys_y\\[8pt]
-k_xs_x+k_ys_y & -\left(k_ys_x+k_xs_y\right)  
\end{pmatrix} .
\end{aligned}
\end{equation}

\subsection{Off-diagonal blocks}

{$A_1$--$A_1$ block (\,$(n,m) \in\{(c,v_1),(c,v_3),(v_1,v_3)\}$\,).}
\begin{equation}
\label{eq:H_A1A1}
H^{(A_1A_1)}_{nm}
=E^{(A_1A_1)}_{nm}\,\mathbb I+
\bar{\delta}^{(A_1A_1)}_{nm}\;\left(k_ys_x-k_xs_y\right)
.
\end{equation}

 {$E$--$E$ block (\,$(n,m)\in\{(c_1,v),(c_1,v_2),(v,v_2)\}$\,).}
\begin{equation}
\begin{aligned}
\label{eq:H_EE}
H^{(EE)}_{nm}
&=
E^{(EE)}_{nm}\;\begin{pmatrix}
\mathbb{I} & \varnothing\\
\varnothing & \mathbb{I}
\end{pmatrix} 
+
i\,\xi^{(EE)}_{nm,1}\;
\begin{pmatrix}
\varnothing & -s_z\\[4pt]
s_z & \varnothing
\end{pmatrix} 
+
i\,\xi^{(EE)}_{nm,2}\;\;\begin{pmatrix}
s_y & s_x\\[6pt]
s_x & -s_y
\end{pmatrix}
+
i\,P^{(EE)}_{nm}\;
\begin{pmatrix}
-k_x\,\mathbb{I} & k_y\,\mathbb{I}\\[6pt]
k_y\,\mathbb{I} & k_x\,\mathbb{I}
\end{pmatrix}
\\[6pt]
& 
+
\bar{\delta}^{(EE)}_{nm,1}
\;
\begin{pmatrix}
k_ys_x-k_xs_y & \varnothing\\
\varnothing & k_ys_x-k_xs_y
\end{pmatrix} 
+
\bar{\delta}^{(EE)}_{nm,2}
\;\begin{pmatrix}
k_ys_z & k_xs_z\\[6pt]
k_xs_z & -k_ys_z
\end{pmatrix} 
\\[6pt]
&+\bar{\delta}^{(EE)}_{nm,3} \;\begin{pmatrix}
\left(k_ys_x+k_xs_y\right)  & -k_xs_x+k_ys_y\\[8pt]
-k_xs_x+k_ys_y & -\left(k_ys_x+k_xs_y\right)  
\end{pmatrix} 
+\bar{\delta}^{(EE)}_{nm,4} \;\begin{pmatrix}
\varnothing  & -\left(k_xs_x+k_ys_y\right)\\[8pt]
\left(k_xs_x+k_ys_y\right) & \varnothing  
\end{pmatrix}
.
\end{aligned}
\end{equation}

{$A_1$--$E$ block (\,$(n,m)\in\{(c,v),(c,v_2),(v_1,v_2)\}$\,).}
\begin{align}
\label{eq:H_A1E}
H^{(A_1E)}_{nm}
&=
i\,\xi^{(A_1E)}_{nm}\;
\begin{pmatrix}
- s_y & s_x
\end{pmatrix}
+
 i\,P^{(A_1E)}_{nm}\;\begin{pmatrix}
k_x\mathbb{I} & k_y\mathbb{I}
\end{pmatrix} 
\nonumber\\[4pt]
& 
+
\bar{\delta}^{(A_1E)}_{nm,1}\;
\begin{pmatrix}
-k_ys_z & k_xs_z
\end{pmatrix}
+
\bar{\delta}^{(A_1E)}_{nm,2}\;
\begin{pmatrix}
- k_ys_x-k_xs_y & -k_xs_x+k_ys_y
\end{pmatrix}
.
\end{align}

{$E$--$A_1$ block (\,$(n,m)\in\{(c_1,c),(c_1,v_1),(c_1,v_3),(v,v_1),(v,v_3),(v_2,v_3)\}$\,).}
\begin{align}
\label{eq:H_EA1}
H^{(EA_1)}_{nm}
&=
i\,\xi^{(EA_1)}_{nm}\;
\begin{pmatrix}
- s_y\\
s_x
\end{pmatrix} 
+
i\,P^{(EA_1)}_{nm}\;
\begin{pmatrix}
k_x\mathbb{I}\\
k_y\mathbb{I}
\end{pmatrix} 
\nonumber\\[4pt]
&+
\bar{\delta}^{(EA_1)}_{nm,1}\;
\begin{pmatrix}
-k_ys_z\\
k_xs_z
\end{pmatrix}
+
\bar{\delta}^{(EA_1)}_{nm,2}\;
\begin{pmatrix}
- k_ys_x-k_xs_y\\
-k_xs_x+k_ys_y
\end{pmatrix}
.
 \end{align}

\subsection{Hermiticity and time reversal}

The blocks in the lower triangular sector of the Hamiltonian matrix in Eq.~\eqref{eq:H5_block} are determined by Hermiticity, $H_{\beta\alpha}=H_{\alpha\beta}^{\dagger}$.

In the chosen real orbital basis, the time-reversal operator  reverses both momentum and spin and complex-conjugates the explicit factors of $i$. With real expansion coefficients in all the terms in Eqs.~\eqref{eq:H_A1_diag}--\eqref{eq:H_EA1}, the total Hamiltonian is indeed time-reversal invariant.  

\subsection{Analysis of the \texorpdfstring{$\bm{k}=\bm{0}$}{k=0} Hamiltonian}

The 30 independent momentum-independent coefficients of the parent Hamiltonian were determined from the density-functional theory (DFT) eigenvalues with SOC and the complex overlaps of the corresponding spinor eigenstates with the symmetry-adapted no-SOC basis. The projected spinors were symmetrically orthonormalized~\cite{Lowdin1950} to construct a Hermitian effective Hamiltonian preserving the selected SOC spectrum. The resulting matrix was then expanded in the basis of symmetry-allowed invariants. The numerical values of the coefficients are listed in Table~\ref{tab:parent_gamma_parameters}. The diagonal scalar energies and the momentum-independent scalar intermultiplet couplings incorporate the effects of remote bands, as well as changes in the spin-independent part of the microscopic Hamiltonian between the no-SOC and SOC calculations.

Among the 30 momentum-independent coefficients of the parent Hamiltonian, the three intermultiplet SOC coefficients \(d_{nm,2}^{(EE)}\) and the scalar coupling \(E_{v,v_2}^{(EE)}\) are found to be particularly small. Neglecting these four coefficients changes the energies at \(\Gamma\) by at most 0.104~meV, while leaving the composition of the eigenstates practically unchanged. They could therefore be set to zero in a subsequent parametrization of the momentum-dependent Hamiltonian, reducing the total number of retained coefficients from 96 to 92.

The remaining momentum-dependent coefficients are not determined in the present work. Their extraction would require a substantially more extensive analysis of the multiband dispersions.

\begin{table}[b]
\caption{
Parameters of the six-multiplet effective Hamiltonian at
$\Gamma$ for monolayer BiTeI, obtained from the DFT
energies including SOC and the complex overlaps between
the SOC spinors and the no-SOC basis states.
All coefficients are expressed in eV.
The SOC parameters are given in the energy convention
$d=(\hbar/2)\xi$, such that they multiply Pauli
matrices rather than spin operators.
For the off-diagonal $E$--$E$ blocks, the two SOC
columns correspond to $d_{nm,1}^{(EE)}$ and
$d_{nm,2}^{(EE)}$, respectively.
Dashes indicate symmetry-forbidden coefficients.
The energy zero is set at the DFT valence-band maximum
including SOC.
}
\label{tab:parent_gamma_parameters}
\begin{ruledtabular}
\begin{tabular}{lrrr}
Block $(n,m)$
& Scalar $E$
& SOC $d$ or $d_1$
& SOC $d_2$ \\
\hline
$(c_1,c_1)$ &  2.032859 &  0.696347 & --- \\
$(c,c)$   &  1.499150 & ---       & --- \\
$(v,v)$   & -0.509689 &  0.367431 & --- \\
$(v_1,v_1)$ & -0.646271 & ---       & --- \\
$(v_2,v_2)$ & -1.079192 &  0.473097 & --- \\
$(v_3,v_3)$ & -1.986436 & ---       & --- \\
\hline
$(c_1,c)$  & ---       & -0.577386 & --- \\
$(c_1,v)$  &  0.025642 &  0.146158 &  0.001147 \\
$(c_1,v_1)$ & ---       & -0.017916 & --- \\
$(c_1,v_2)$ &  0.057464 &  0.190720 & -0.000219 \\
$(c_1,v_3)$ & ---       & -0.121463 & --- \\
$(c,v)$   & ---       &  0.204635 & --- \\
$(c,v_1)$  & -0.009186 & ---       & --- \\
$(c,v_2)$  & ---       &  0.196182 & --- \\
$(c,v_3)$  &  0.011739 & ---       & --- \\
$(v,v_1)$  & ---       & -0.287134 & --- \\
$(v,v_2)$  &  0.000152 &  0.047701 & -0.000137 \\
$(v,v_3)$  & ---       &  0.011524 & --- \\
$(v_1,v_2)$ & ---       &  0.072823 & --- \\
$(v_1,v_3)$ & -0.042650 & ---       & --- \\
$(v_2,v_3)$ & ---       & -0.409746 & --- \\
\end{tabular}
\end{ruledtabular}
\end{table}

\section{Four-band valence model fitted over the whole path} \label{sec:val_wide}  The four-band valence model of the main text (Sec.~V\,C and Appendix~C) is fitted there within $|\bm k|\le0.12$~\AA$^{-1}$. Here we give the parameters of the same model fitted to the whole $M$--$\Gamma$--$K$ path of the DFT calculation ($|\bm k|$ up to 0.17~\AA$^{-1}$ along $\Gamma$--$M$ and 0.19~\AA$^{-1}$ along $\Gamma$--$K$) and to the spin on the whole dense two-dimensional grid. The renormalized spin operator, the weight $w_S=0.1$, the $k^0$ terms fixed by the DFT levels at $\Gamma$, and the fitting protocol (216 starts) are those of the main text; 13 starts reach the lowest minimum. The RMS deviations are 7.9~meV for the energies (11.0, 9.7, 2.4, and 5.4~meV from the lowest to the highest band) and $0.066\,\hbar$ for the spin. Within $|\bm k|\le0.12$~\AA$^{-1}$ they are 7.0~meV and $0.062\,\hbar$, twice those of the fit of the main text, and the linear splitting of the $\Gamma_4$ pair at $k\to0$ is 1.34~eV\,\AA{} (DFT: 1.87~eV\,\AA{} along $\Gamma$--$M$). The wider window thus extends the description toward the maxima of the Mexican hat at the cost of accuracy near $\Gamma$. The coefficients are listed in Table~\ref{tab:val_coef_wide}; as in the main text, those that depend on the relative phase of the $\Gamma_5$ and $\Gamma_6$ states correspond to the value of $\theta$ reached by the fit, $\theta=-1.992$.  \begin{table}[h] \caption{Coefficients of the four-band valence model of Appendix~C of the main text, fitted over the whole $M$--$\Gamma$--$K$ path. $E_{56}$ and $E_4$ are fixed by the DFT levels at $\Gamma$; the phases of the $\Gamma_5$ and $\Gamma_6$ states correspond to $\theta=-1.992$ (see text). Energies in eV, measured from the DFT valence-band maximum; $k$ in \AA$^{-1}$, so that a coefficient of a term of order $k^n$ is in eV\,\AA$^n$.} \label{tab:val_coef_wide} \begin{ruledtabular} \begin{tabular}{lrlr} \multicolumn{2}{c}{$\Gamma_5+\Gamma_6$ pair} & \multicolumn{2}{c}{$\Gamma_4$ pair}\\ \hline $E_{56}$ & $-0.150$ & $E_4$ & $-0.364$\\ $A_{56}$ & $-14.60$ & $A_4$ & $14.02$\\ $B_{56}$ & $200.6$ & $B_4$ & $-283.5$\\ $w_{56}$ & $-19.69$ & $w_4$ & $-21.69$\\ $d_1$ & $-14.97$ & $\alpha_4$ & $1.354$\\ $d_2$ & $-0.362$ & $\alpha_4'$ & $-33.79$\\ \hline \multicolumn{4}{c}{Coupling between the pairs}\\ \hline $f_1$ & $-0.182$ & $g_1$ & $1.202$\\ $f_2$ & $-3.413$ & $g_2$ & $2.205$\\ $f_3$ & $12.36$ & $g_3$ & $-5.995$\\ $f_4$ & $8.679$ & $g_4$ & $-60.90$\\ $f_5$ & $117.3$ & $g_5$ & $-3.430$\\ \end{tabular} \end{ruledtabular} \end{table}  \bibliography{references}